\pdfoutput=1
\documentclass[compsoc,journal]{IEEEtran}
\IEEEoverridecommandlockouts
\usepackage{cite}
\usepackage{amsmath,amssymb,amsfonts}
\usepackage{amsthm}
\usepackage{xfrac}

\usepackage{multicol}
\usepackage{multirow}

\usepackage[ruled,vlined,linesnumbered]{algorithm2e}

\SetCommentSty{mycommfont}

\usepackage{graphicx}
\usepackage{textcomp}
\usepackage{xcolor}
\usepackage{dsfont}
\def\BibTeX{{\rm B\kern-.05em{\sc i\kern-.025em b}\kern-.08em
    T\kern-.1667em\lower.7ex\hbox{E}\kern-.125emX}}

\usepackage[hyphens]{url}
\usepackage{subfigure}

\usepackage{float}

\newcommand{\Identity}{{\rm I\kern-.2em l}}

\newcommand{\Expectbracket}[1]{\mathbb{E}\left[ #1 \right]}
\newcommand{\Expectsubbracket}[2]{\mathbb{E}_{#1}\left[ #2 \right]}
\newcommand{\Expectcond}[2]{\mathbb{E}\left[\left. #1 \right| #2 \right]}

\theoremstyle{plain}
\newtheorem{theorem}{Theorem}

\newtheorem{lemma}{Lemma}
\newtheorem{corollary}{Corollary}
\theoremstyle{definition}
\newtheorem{definition}{Definition}
\newtheorem{assumption}{Assumption}
\theoremstyle{remark}
\newtheorem{remark}{Remark}

\allowdisplaybreaks

\usepackage{makecell}
\usepackage{boldline}

\makeatletter
\newcommand{\thickhline}{%
    \noalign {\ifnum 0=`}\fi \hrule height 1pt
    \futurelet \reserved@a \@xhline
}
\newcolumntype{"}{@{\hskip\tabcolsep\vrule width 1pt\hskip\tabcolsep}}
\makeatother

\newcommand{\rev}[1]{{\leavevmode\color{black}#1}} %

\usepackage[hyperfootnotes=false,bookmarksnumbered=true]{hyperref}
\hypersetup{pdftitle={Resource-Constrained LLM Inference in Edge Computing Systems with Provable Guarantees},pdfauthor={Shiqiang Wang, Jake B. Perazzone, Changchang Liu, Kevin Chan}}

\begin{document}

\title{Resource-Constrained LLM Inference in Edge Computing Systems with Provable Guarantees}

\author{Shiqiang Wang, Jake B. Perazzone, Changchang Liu, and Kevin Chan
\thanks{This is the author's version of the article, made available under the CC BY 4.0 license.\par\vspace{0.5em}\noindent This research was partly sponsored by the U.S. Army Research Laboratory under Agreement Number W911NF-16-3-0002. The views and conclusions contained in this document are those of the authors and should not be interpreted as representing the official policies, either expressed or implied, of the U.S. Army Research Laboratory or the U.S. Government. The U.S. Government is authorized to reproduce and distribute reprints for Government purposes notwithstanding any copyright notation hereon.\vspace{0.5em}}
\thanks{S. Wang is with the University of Exeter, EX4 4RN, UK (e-mail: shiqiang.wang@ieee.org). J. Perazzone was with DEVCOM Army Research
Laboratory, Adelphi, MD 20783, USA when he contributed to this work (e-mail: jake.perazzone@gmail.com). C. Liu is with IBM T. J. Watson Research Center, Yorktown Heights,
NY 10598, USA (e-mail: changchang.liu33@ibm.com). K. Chan is with DEVCOM Army Research
Laboratory, Adelphi, MD 20783, USA (e-mail: kevin.s.chan.civ@army.mil)}
}

\maketitle

\begin{abstract}
Large language models (LLMs) have become increasingly popular nowadays with a wide range of promising applications. However, a key challenge is that the resource consumption of such models can be high even at the inference stage. This problem becomes especially exacerbated in resource-constrained mobile edge computing systems. In this paper, we propose a novel approach for optimizing LLM inference on edge servers with resource budget constraints. By observing that similar input prompts usually generate similar LLM outputs in expressive LLM applications, our method caches representative input-output pairs. If a new input is close to a cached input prompt, the system directly returns the cached output without querying the LLM, thereby reducing the resource consumption while still being able to provide accurate results. We formulate a stochastic optimization problem to minimize the embedding distance between new and cached inputs subject to a given resource budget. The problem is solved using a novel way of integrating the Lyapunov drift-plus-penalty framework with resource cost estimation and caching. Our theoretical analysis shows provable upper bounds of both constraint satisfaction and optimality of the solution given by our proposed algorithm, while providing useful insights on the trade-off between them. In addition, our experiments with real datasets and models show an accuracy improvement of up to about $7$ percentage points (up to roughly $23\%$ relative) over the strongest fixed-rate similarity-caching baseline under the same resource budget.
\end{abstract}


\section{Introduction}
\label{sec:intro}

Large language models (LLMs) have become a cornerstone of modern natural language processing (NLP), enabling a wide range of applications such as text classification, generation, translation, etc.~\cite{chang2024survey}. These models exhibit remarkable performance and versatility, making them essential components in various emerging applications.

Most LLM inference services are hosted in the cloud nowadays. As LLM-based applications become more popular, it is foreseeable that more of such services will be provided at edge servers and end devices, to meet the users' needs for low-latency and robust access.
However, a significant challenge with deploying LLMs at the edge is their substantial resource consumption~\cite{moazeni2023chatgpt,adasci2023llmenergy}. Performing inference with these models requires substantial computational power and energy.
This issue is particularly pronounced where the LLMs are served in resource-constrained edge computing environments, where computation, storage, and energy supply are limited.
Therefore, we ask the following important question:

\begin{center}
\textit{How to maximize the inference performance of LLMs under a constrained resource budget in edge computing environments?
}
\end{center}

There are  challenges in addressing this question.
First, varying resource availability and unpredictability in user requests make optimizing real-time inference with LLMs a difficult task.
Second, ensuring high inference accuracy while adhering to strict resource constraints involves complex trade-offs that are not straightforward to manage, especially when LLM inference requires substantial computational power and energy.
To solve such a problem, we need an algorithm that is capable of making adaptive decisions while leveraging lightweight inference mechanisms.
The solution must optimize resource usage without compromising the inference accuracy.

To address these challenges, we formulate the problem in a stochastic optimization framework and propose a novel solution that integrates vector embeddings and similarity caching at edge servers to reduce the number of expensive LLM calls.
Although our method is general, in this work we focus on \textit{expressive LLM applications}, such as summarization, paraphrasing, and dialogue support, where descriptive quality instead of strict factual precision determines usefulness.
Our approach leverages the idea that certain user prompts seeking the same response can be worded differently, e.g., ``How can I track my credit card's delivery?'' versus ``Is there a way to track the card that was just sent to me?'', and may be asked repeatedly. In addition, in LLM-based applications with retrieval augmented generation (RAG)~\cite{lewis2020retrieval}, such as explaining concepts from a policy document or user manual, the retrieved context is usually very similar for questions expecting the same response.
For such repeating requests with different wording, a traditional cache would consider these to be completely different and result in a miss, whereas a similarity cache would recognize them as similar and return the expected response.
By equipping an NLP system with a similarity cache, needless calls to the LLM can be avoided, thus saving a significant amount of resources.

Our approach starts by converting the user input prompt (in the form of text) into dense vector representations, known as embeddings~\cite{mikolov2013efficient,devlin2018bert,cer2018universal}, which effectively capture the semantic similarity between inputs.
Then, equipped with a cache storing representative input-output pairs and a distance metric to measure similarity, our system can quickly retrieve and return cached outputs when new inputs are sufficiently similar to those already in the cache.
Naturally, in the event that a new input does not closely match any cached input, the LLM is queried.
This process provides a systematic way to limit the amount of requests to the LLM, while only inducing a slight degradation in response accuracy.

The decision to use either the cached output or the LLM is driven by a \textit{stochastic optimization problem} that seeks to minimize the embedding distance between the current user input and the input corresponding to the served output (possibly from the cache), while adhering to a predefined \textit{resource budget constraint}. This optimization ensures that resource consumption is efficiently managed without significantly reducing the accuracy of the outputs. We propose a novel way of integrating the Lyapunov drift-plus-penalty framework~\cite{neely2022stochastic} with resource cost estimation and caching to balance the resource-accuracy trade-off in real-time, guiding the system to make (near-)optimal decisions that maintain high inference accuracy under constrained resources.

Our problem has a \textit{unique challenge}  that the resource cost function is \textit{unknown} and must be learned \textit{online}. In addition, it also entails caching strategies in which the cache \textit{affects future system states} and evolves solely based on previous LLM requests and responses.
\textit{Due to these challenges, we cannot directly apply existing Lyapunov optimization techniques to our new problem.}
Leveraging the structure of our problem, we prove a finite upper bound on the length of the virtual queue, which captures the accumulated constraint violation. This upper bound does not grow in time, which improves the constraint satisfaction guarantee over existing Lyapunov optimization results. This improvement also makes it possible for us to prove a theoretical upper bound on the optimality gap in the presence of our problem's unique challenges. This gap decreases as the number of time steps grows, with a floor that shrinks as the cache size increases (for coverable inputs).
A control parameter $V$ effectively balances the trade-off between constraint satisfaction and optimality.

The main contributions in this paper are as follows.

\begin{enumerate}
    \item We formulate a stochastic optimization problem that decides whether to use cached outputs or query the LLM based on input embedding distance, subject to a constraint on the time-averaged resource cost, where we model the cache as an internal state that evolves according to admissible cache dynamics driven by the query and eviction decisions.
    \item  We solve the problem in an online manner, while incorporating key aspects of our problem including resource cost estimation and caching, to dynamically balance the trade-off between accuracy and resource consumption.
    \item We provide a thorough theoretical analysis, establishing finite upper bounds on the virtual queue length and demonstrating the trade-offs between constraint satisfaction and optimality, where the optimality gap is measured against an optimal offline policy that knows the entire input sequence in advance.
    \item We validate our approach through experiments with real datasets and models on actual hardware, confirming its effectiveness in reducing resource consumption while maintaining high accuracy.
\end{enumerate}

The remainder of this paper is organized as follows. We review the related work in Section~\ref{sec:related_work}. Section~\ref{sec:system_model} presents our system design along with its motivation, followed by the optimization problem formulation. Section~\ref{sec:online_algorithm} describes our online decision making algorithm. Next, the theoretical performance analysis on constraint satisfaction and optimality is presented in Section~\ref{sec:analysis}. Experimental results are presented in Section~\ref{sec:experiments}, and Section~\ref{sec:conclusion} draws conclusion.

\section{Related Work}
\label{sec:related_work}

Recent advances in NLP have established the concept of vector embedding \cite{mikolov2013efficient,devlin2018bert,cer2018universal} where the semantic meaning of data can be distilled into a real vector, in which nearby vectors have similar semantic meaning.
A few recent works have utilized vector embeddings to create caches for LLMs using the term ``semantic caching" \cite{bang2023gptcache,gill2024privacy,zhu2024towards}. Semantic caching of this kind is already implemented in deployed open-source systems, most notably GPTCache~\cite{bang2023gptcache}, and is increasingly combined with high-throughput LLM-serving engines~\cite{kwon2023vllm}.
Under the assumption that semantically similar queries can be served by the same response, previous query/response pairs stored in a cache can be used to serve future similar queries.
Comparing this to traditional caching where only exact repeated queries will be served, semantic caches can significantly save on computation and communication costs by avoiding expensive LLM calls.
In these works, a distance or similarity measure in the embedding space is used to quantify semantic similarity in the input query space.
Thus, when a new query comes in, it is compared with all items in the cache and if the nearest one is within a certain similarity threshold, the cached response is returned to the user.
Otherwise, the LLM is called, incurring additional cost.
Works such as \cite{finamore2022accelerating,bang2023gptcache,gill2024privacy} provide heuristic caching policies and empirical results while \cite{zhu2024efficient} proposes cache-specific fine-tuning of the embedding model to improve cached responses.
The only work that provides the theoretical analysis via regret bounds of their proposed caching policy is~\cite{zhu2024towards}, but their results only consider exact caching.

Caching, in general, is a wide-ranging topic that has received significant research interest over the years, with numerous applications \cite{podlipnig2003survey}.
In much of the work on caching, though, only exact matches from repeated requests are served by the cache.
As with LLMs, however, it is acceptable in some applications to return responses that are near the intended output, perhaps with some loss in utility.
The first works to generally consider such caching systems include \cite{falchi2008metric,chierichetti2009similarity,pandey2009nearest} which introduced the concept as ``similarity caching.''
These works also assume that there exists some distance metric that is able to quantify similarity in the input space such that inputs/queries that are close can be served by the same result.
Most of the works on this topic propose heuristic caching algorithms and perform empirical analysis \cite{falchi2008metric,pandey2009nearest,mazziane2022computing}, but some theoretical treatments of similarity caching also exist \cite{chierichetti2009similarity,neglia2021similarity,salem2022ascent}.
Although the theoretical works include competitive analysis, they do not consider resource constraints and make some strict assumptions for certain analyses, e.g., having a separate content retrieval process uncorrelated with the actual requests, a cache of size 1, or fixed retrieval cost.

Recently, in models with transformer architectures, which is the case for almost all the LLMs nowadays, key-value (KV) cache has been implemented to reduce the internal computations of the transformer during inference. Different exact~\cite{vaswani2017attention,xiao2024efficient,luohe2024keep} and approximate~\cite{bergman2025Leveraging,liu2025homogeneousattentionmemoryefficientllms,sun2025shadowkv} KV cache mechanisms have been developed. However, implementing new variants of KV cache requires low-level changes to the inference stack, which can be undesirable in practice. Meanwhile, such existing KV cache methods are usually based on heuristics that do not provide rigorous guarantees on optimality or constraint satisfaction.

Our work is also related to resource management and intelligence at the network edge, where learning-based methods have been applied to secure computation offloading~\cite{heidari2025iotoffloading}, autonomous pattern recognition in interconnected information systems~\cite{amiri2024autonomous}, and energy-efficient hardware for IoT devices~\cite{ahmadpour2025median}. The rapid adoption of LLM-based services~\cite{heidari2024chatgpt} makes resource-constrained LLM inference at the edge increasingly important. \rev{The training overhead at the edge has been reduced in other works, e.g., by FedLoDrop~\cite{xie2026fedlodrop}, which applies dropout to the low-rank adaptation matrices in the federated fine-tuning of LLMs. These methods require the model parameters, whereas our method treats the LLM as a black box and controls its inference cost, so the two approaches can be combined.}

In summary, none of the aforementioned works consider the \textit{optimal} caching for LLMs \textit{with a given resource budget constraint}.
Additionally, the threshold-based methods \cite{pandey2009nearest,bang2023gptcache,gill2024privacy,sabnis2022grades} empirically determine the best threshold after experimentation, which is complex to manage and can be impractical when the system conditions and input patterns change dynamically. In contrast, our decision process dynamically adapts depending on both the quality of the cached response and the resource consumption at a given point. Although we primarily consider the LLM as a ``black-box'' and focus on caching input-output pairs for expressive LLM applications in this work, our control algorithm can be extended to support KV caches by integrating our caching mechanism more tightly into LLM inference engines.

\section{System Model}
\label{sec:system_model}

\subsection{Motivation}
\label{sec:system_model:motivation}

To operate within the constrained resource budget while maintaining inference accuracy, we propose to reuse previous LLM outputs when the input prompts are similar. To quantify the similarity, we compute the distance over an embedding space derived from the original text, which is common practice in NLP~\cite{mikolov2013efficient,devlin2018bert,cer2018universal}. We motivate our solution based on experimental findings on the WMT14 English-German translation dataset~\cite{ott2019fairseq} in the following.

\begin{figure}[t]
    \centering
    \includegraphics{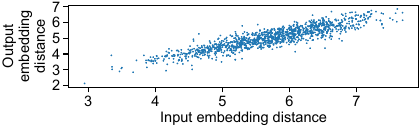}%
    \vspace{-12pt}
    \caption{Correlation between input and output embedding distances (for the first $50$ samples on WMT14 English-German dataset, corresponding to the $2{,}450$ ordered pairs of distinct samples). Pearson correlation: $r=0.90$.}
    \label{fig:input-output-embedding-distances}
    \vspace{-0.55\baselineskip}
\end{figure}

\textbf{Input and Output Similarities Are Correlated.}
For a given user input, our ultimate goal of caching is to produce an output that is similar to the actual LLM output but without having to process this input with the LLM. In this case, we can compute the embedding of the input prompt, which allows us to quantify the similarity between this new input and those in the cache, but the corresponding similarity in their outputs/responses is not known.
To investigate their dependency, we compute the similarities in both the input and output embedding spaces and plot them in Fig.~\ref{fig:input-output-embedding-distances}. The embeddings are computed using the paraphrase multilingual \mbox{MiniLM-L12-v2} model from Sentence-BERT~\cite{reimers-2019-sentence-bert,reimers-2020-multilingual-sentence-bert}, where each embedding is a vector of length $384$.
We observe a positive, approximately linear correlation between the two, indicating that similarity in the input space is a good proxy for similarity in the output space. Thus, we determine whether we can use a cached output instead of querying the LLM based on the distance between the new input embedding and cached input embeddings.

\begin{table}[t]
    \caption{Energy and running time of embedding computation vs.\ LLM inference, showing mean $\pm$ standard deviation}
    \label{tab:energy_time_comparison}\vspace{-0.85\baselineskip}
    \centering
    \small
    \setlength{\tabcolsep}{4pt}
    \begin{tabular}{ccc}
        \hline
        \textbf{Computation} & \textbf{Energy (Joules)} & \textbf{Running time (seconds)} \\
        \hline
        Embedding & $0.17 \pm 0.03$ & $6.2\times 10^{-3} \pm 0.2\times 10^{-3}$ \\
        LLM inference & $328.0 \pm 176.6$ & $1.3 \pm 0.7$ \\
        \hline
    \end{tabular}
    \vspace{-0.55\baselineskip}
\end{table}

\textbf{Embedding Computation Consumes Much Less Resources Than LLM Inference.}
In Table \ref{tab:energy_time_comparison}, we compare the energy consumption and running time of computing embeddings versus a full LLM inference.
For the LLM, we use a \mbox{Phi-3-mini} instruction-tuned model containing 3.8 billion parameters~\cite{abdin2024phi3technicalreporthighly}, and we keep the same embedding model as mentioned above. The models are run on a machine with Intel Core i9-10900X CPU @ 3.70GHz and NVIDIA RTX 3090 GPU representing an edge server where the energy and running time measurements are taken.
The results show that the energy and time cost of embedding computation are several orders of magnitude smaller.
Clearly, avoiding expensive LLM calls can greatly reduce resource consumption, justifying our proposed approach.

\subsection{System Model}

\begin{figure}[t]
    \centering
    \includegraphics[width=\columnwidth]{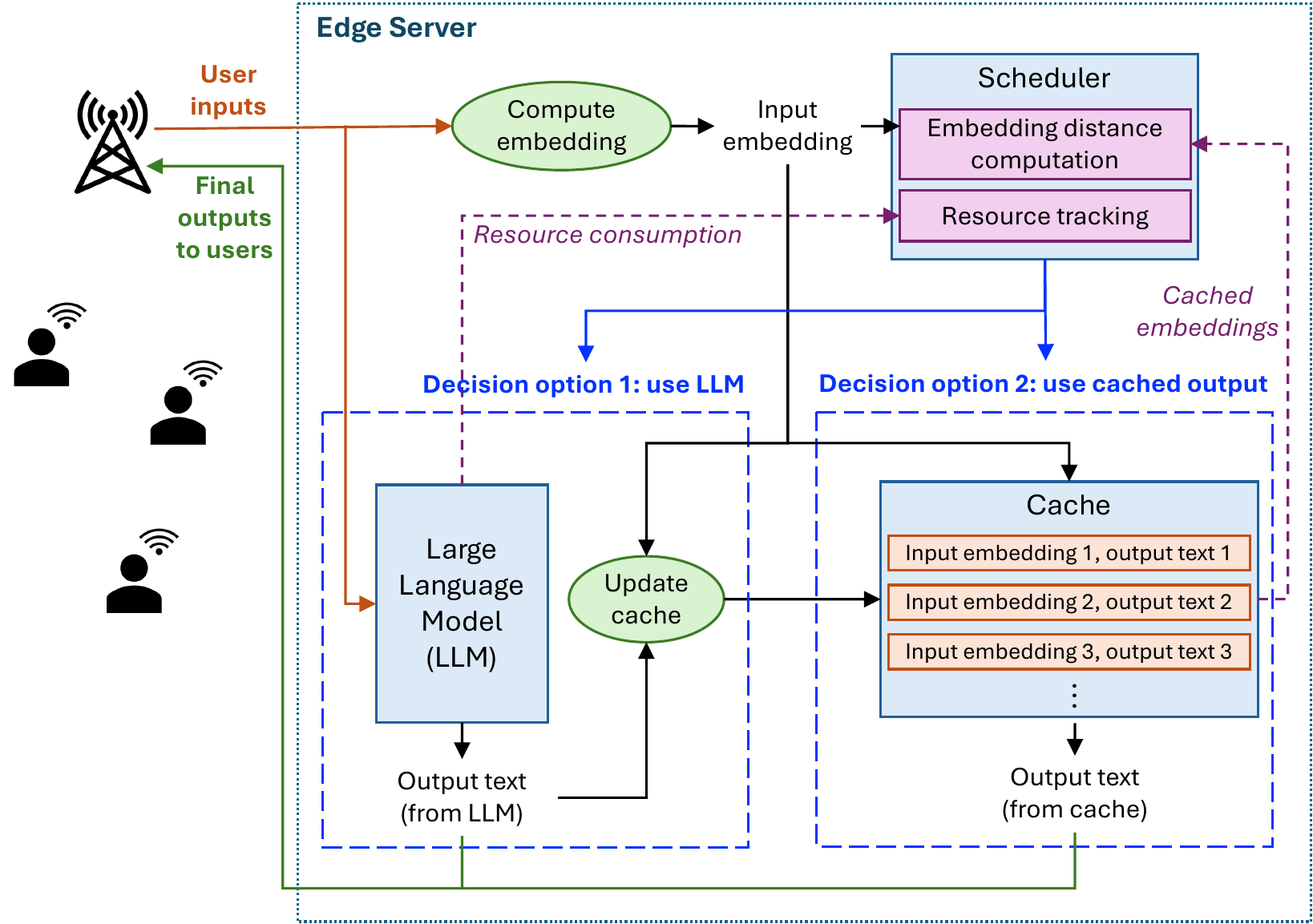}%
    \vspace{-12pt}
    \caption{System architecture.}
    \label{fig:system-architecture}
    \vspace{-0.55\baselineskip}
\end{figure}

Motivated by the aforementioned findings, we present our system model as depicted in Fig.~\ref{fig:system-architecture}. For the ease of presentation, we focus on a single edge server in this paper, while noting that multiple edge servers will have their individual caches and the procedure at each edge server will be the same. We assume that the user to edge server association is given, since how such associations are made is a separate research problem that has been studied in various existing works~\cite{ouyang2018follow,poularakis2019joint,salaht2020overview,farhadi2021service}.

A user requests the services of an LLM hosted at an edge server and submits a text prompt.
Its corresponding embedding is computed and then sent to a scheduler who has access to a cache containing a subset of previous requests' embeddings and their corresponding outputs.
Depending on the amount of consumed resources, overall resource budget, and proximity to the nearest item inside the cache, a decision is made whether to return a cached response or forward the input prompt to an LLM. In the latter case, more resources are consumed and the LLM returns a new output for the current user input, based on which the cached content can be updated.

\subsection{Problem Formulation}
\label{sec:system_model:formulation}

We assume a slotted system where,
at each time $t\in\{1,2,3,
\ldots,T\}$, a new input text $\mathbf{m}_t$ of length (number of characters) $\ell_t$ arrives at the edge server. The edge server then computes its associated embedding vector $\mathbf{p}_t \in \mathbb{R}^d$ with dimension $d$. We note that although $\ell_t$ is generally different for different $t$, the  dimension $d$ of the embedding computed from the embedding model remains the same.
We assume that we have a cache of size $K$ in which up to $K$ pairs of input embeddings and output text are stored. We assume $K \geq 1$.
More specifically, we denote the cache at time $t$ by $\mathcal{C}_t:=\{\mathbf{c}_t^i \in \mathbb{R}^d: i\in\{1,2,\ldots,K_t\}\}$, where ``$:=$'' means ``defined to be equal to,'' each $\mathbf{c}_t^i$ denotes an input embedding in the cache, and $K_t \leq K$ is the number of elements in the cache at time $t$. Note that we do not separately define the output text in the cache, because there is a direct mapping from the input embedding to it.
We also define a distance function\footnote{When the distance function is an $\ell^2$ norm and the vectors are normalized, minimizing the distance is equivalent to maximizing the cosine similarity. We use distance to represent the (negated) similarity for the ease of theoretical analysis in Section~\ref{sec:analysis}.} between vectors in the embedding space, denoted by $\rho(\mathbf{p}, \mathbf{c}_i)$, and $f(\mathbf{p}, \mathcal{C}):=\min_i \rho(\mathbf{p}, \mathbf{c}_i)$ is the nearest-neighbor distance of $\mathbf{p}$ with respect to all the cached input embeddings. We define $f(\mathbf{p},  \emptyset) = \infty$ and $0\cdot f(\mathbf{p},  \emptyset) = 0$.

Once an input is received, a decision is made whether to return a response from the cache or to query the LLM.
This decision is denoted by the identity function $\Identity_t$, which is $1$ when the LLM is queried and $0$ when the cache is used.

\textbf{Cache Evolution.} The cache is \emph{not} freely chosen in each slot. It starts empty, i.e., $\mathcal{C}_1 = \emptyset$, and it can only change when the LLM is queried, in which case the new input embedding $\mathbf{p}_t$ (together with the corresponding LLM output) may be added to the cache, possibly evicting an existing item. Formally, the cache evolves as
\begin{align}
    \mathcal{C}_{t+1} =
    \begin{cases}
        \mathcal{C}_t, & \textnormal{if } \Identity_t = 0,\\
        \left(\mathcal{C}_t \cup \{\mathbf{p}_t\}\right) \setminus \{e_t\}, & \textnormal{if } \Identity_t = 1,
    \end{cases}
    \label{eq:cache_dynamics}
\end{align}
where $|\cdot|$ denotes the cardinality of a set and $e_t \in \mathcal{C}_t \cup \{\mathbf{p}_t\} \cup \{\emptyset\}$ is the \emph{eviction decision}, i.e., the item that is removed ($e_t = \emptyset$ removes nothing), subject to $|\mathcal{C}_{t+1}| \leq K$. Common eviction policies, such as least recently used (LRU) and least frequently used (LFU), correspond to particular rules for choosing $e_t$ (see Section~\ref{sec:online_algorithm:steps:cache_update}). In this way, the cache $\mathcal{C}_t$ is an \emph{internal state} of the system that is induced by the past decisions $\{\Identity_\tau, e_\tau: \tau < t\}$ and past inputs, instead of a freely chosen quantity that can be arbitrarily reset in every slot.

Table~\ref{tab:notation} in Appendix~\ref{appendix:notations} summarizes the main notations used throughout the paper.

If the LLM is queried, a resource cost (e.g., amount of consumed energy) of $g(\ell_t)$ is incurred which depends on the length of the input ($\ell_t$).
The value of $g(\ell_t)$, however, is \textit{unknown} at decision time $t$ and is only revealed after the LLM is queried, because it is difficult to know a priori the exact resource consumption of processing an LLM inference request.
There is a time-averaged cost budget of $\overline{g}$ that is pre-specified by a system admin. In practice, this cost budget can be determined by the overall spending that is planned for running the system, the capacity of the energy supply, etc.

The overall goal of the scheduler is to provide the best responses for the user while staying within the given cost budget.
As a proxy for quality of response to the user, we minimize the distance between the user's input embedding and the input embedding corresponding to the response served to the user. This distance is zero when the LLM is used ($\Identity_t = 1$), and it is $f(\mathbf{p}_t, \mathcal{C}_t)$ when a cached output is used ($\Identity_t = 0$).
More specifically, the optimization problem is
\begin{subequations}
\begin{align}
    \!\!\textbf{P1:}\!\!&&\min_{\{\Identity_t\}, \{e_t\}}\!\! \quad& \frac{1}{T} \sum_{t=1}^T \Expectbracket{(1-\Identity_t) \cdot f(\mathbf{p}_t, \mathcal{C}_t)} \label{eq:problem:objective}\\
   && \textnormal{s.t.} \quad & \frac{1}{T} \sum_{t=1}^T \Expectbracket{\Identity_t \cdot g(\ell_t)} \leq \overline{g}  \label{eq:problem:constraint}\\
    && & \Identity_t \in \{0, 1\} \, ,%
\\
    && & \{\mathcal{C}_t\} \textnormal{ evolves based on } \eqref{eq:cache_dynamics} \textnormal{ with } \mathcal{C}_1 = \emptyset, \label{eq:problem:cache_constraint}
\end{align}%
\end{subequations}%
where the minimization is over \emph{causal policies} that choose $\Identity_t$ (and $e_t$ when applicable) based only on the observations up to time $t$, and the cache trajectory $\{\mathcal{C}_t\}$ is the state induced by these decisions through \eqref{eq:cache_dynamics}.

\textbf{Challenges.}
It is impractical to solve this problem directly over the entire time horizon of $T$ steps in an offline manner, because it is generally impossible to predict future input requests from users. Therefore, we need to devise solutions that make decisions in an \textit{online} manner at each time step $t$, based on observations up to the current time $t$.
The presence of both a time-averaged objective function and constraint lends itself nicely to an online stochastic optimization framework called Lyapunov optimization \cite{neely2022stochastic}. In essence, Lyapunov optimization captures the degree of constraint satisfaction in a virtual queue. It defines a per-slot objective that includes an upper bound of the Lyapunov drift of the virtual queue and a penalty term capturing the objective of the original problem. By minimizing the drift-plus-penalty objective for each slot $t$, the original problem with a time-averaged objective and constraint can be solved approximately, with provable guarantees of the time-averaged objective being nearly optimal and the time-averaged constraint being satisfied as the total time $T \rightarrow\infty$.
However, our problem~\textbf{P1} has the following \textit{unique challenges so that we cannot directly apply existing algorithms or results in Lyapunov optimization}:
\begin{enumerate}
    \item The exact function of $g(\ell_t)$ is unknown at time~$t$ before the decision is made and must be learned in an online fashion.
    \item The cache $\mathcal{C}_t$ is an internal state with memory. The per-slot action space is history-dependent, which violates an assumption made in the standard Lyapunov optimization framework~\cite{neely2022stochastic} that the action space does not depend on past actions.
\end{enumerate}

To address these challenges, we present a novel algorithm in Section~\ref{sec:online_algorithm} to (approximately) solve \textbf{P1}, followed by its analysis in Section~\ref{sec:analysis}.

\section{New Algorithm for Online Decisions}
\label{sec:online_algorithm}

In this section, we describe our proposed online decision making process. We start with explaining the main concepts in Section~\ref{sec:online_algorithm:concepts}, then present the key steps in Section~\ref{sec:online_algorithm:steps}.

\subsection{Main Concepts}
\label{sec:online_algorithm:concepts}

\subsubsection{Estimated Resource Cost}
\begin{figure}[t]
    \centering
    \includegraphics{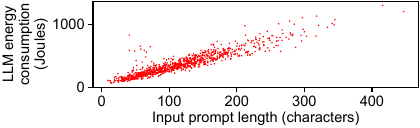}%
    \vspace{-12pt}
    \caption{Correlation between energy consumption and input length (for the first $1,000$ samples on WMT14 English-German dataset). Pearson correlation: $r=0.93$.}
    \label{fig:length_energy}
    \vspace{-0.55\baselineskip}
\end{figure}

The decision of whether to use the cached output or query the LLM depends on the cost $g(\ell_t)$, but its exact value is often unknown before a decision of querying the LLM is made, due to system dynamics of the edge server, such as concurrent workloads.
We need to have a way of estimating the cost so that the system can make a ``reasonably good'' decision. To do so, we first investigate how the energy consumption changes in the input length $\ell_t$.
In Fig.~\ref{fig:length_energy}, we plot the energy consumption of the LLM as a function of input length $\ell_t$, obtained in the same experimental setup as in Section~\ref{sec:system_model:motivation}.
We observe an approximately linear relationship between the two.

Motivated by this experimental observation, we use linear regression to approximate $g(\ell_t)$ in our decision algorithm.
In particular, we define the \textit{estimated cost} $\hat{g}(\ell_t, a_t, b_t) := a_t \ell_t + b_t$, where $a_t$ and $b_t$ are determined in an online manner throughout the decision making process, so that $\hat{g}(\ell_t, a_t, b_t)\approx g(\ell_t)$ for any $\ell_t$. This estimated cost is then used in determining $\Identity_t$ in each step $t$.

If $\Identity_t=1$, i.e., the LLM is queried, the system observes the true cost $g(\ell_t)$ by measuring the resource consumption during LLM inference \textit{after} the decision is made. Then, the algorithm updates the regression parameters to $a_{t+1}$ and $b_{t+1}$ for a better cost estimate in the next step.

\subsubsection{Virtual Queue}
As commonly done in Lyapunov optimization, we convert the time-averaged constraint \eqref{eq:problem:constraint} into a virtual queue. The virtual queue with length $Q_t$ evolves as
\begin{align}
    Q_{t+1} = \max\{0, Q_t + \Identity_t \cdot g(\ell_t) - \overline{g}\},
    \label{eq:queue_update}
\end{align}
where $Q_1 = 0$. The queue length $Q_t$ captures an upper bound of the aggregated (i.e., without time average) violation of constraint \eqref{eq:problem:constraint} before time $t$.

To capture the exact (instead of estimated) resource consumption for satisfying constraint \eqref{eq:problem:constraint}, we apply the queue update in \eqref{eq:queue_update} at the end of time slot $t$ \textit{after} observing the exact resource consumption of LLM inference if $\Identity_t = 1$. Therefore, in \eqref{eq:queue_update}, either the exact value of $g(\ell_t)$ is known when $\Identity_t = 1$, or $\Identity_t = 0$ and $\Identity_t \cdot g(\ell_t) = 0$, where in the latter case the value of $g(\ell_t)$ has no effect on the queue update.

\subsection{Key Steps}
\label{sec:online_algorithm:steps}

\subsubsection{Overall Procedure} The overall procedure is outlined in Algorithm~\ref{alg:mainAlg}.
Upon receiving a new input in every time step $t$, the algorithm first determines $\Identity_t$ (Line~\ref{alg:mainAlg:line_drift_plus_penalty}). If $\Identity_t=1$, the cost estimation parameters (Line~\ref{alg:mainAlg:line_regression_parameters}) and cached content (Line~\ref{alg:mainAlg:line_cache_update}) are updated. Finally, the virtual queue capturing the resource cost incurred over time gets updated (Line~\ref{alg:mainAlg:line_queue_update}). We provide details on some of the specific steps as follows.

\begin{algorithm}[tb]
\caption{Online decision making for resource-constrained LLM inference}
\label{alg:mainAlg}
\small
\SetKwInput{Parameters}{Parameters}

\Parameters{$V>0$, $\{\eta_t > 0\}$}
\KwOut{$\{\Identity_t\}, \{\mathcal{C}_t\}$}

Initialize $\mathcal{C}_1 \leftarrow\emptyset$, $Q_1\leftarrow 0$, and choose $a_1 \in [A_0, A_1]$, $b_1 \in [B_0, B_1]$;

Set $K_\mathrm{s} \leftarrow \lceil K/2\rceil$, $\Delta \leftarrow \lceil K_\mathrm{s}(G_1-G_0)/\overline{g}\rceil$, $s \leftarrow K_\mathrm{s}+\Delta$, $\delta \leftarrow \Delta$ (next sampling slot $s$ and gap $\delta$, realizing $\mathcal{T}_\mathrm{s}$ in \eqref{eq:sampling_schedule}); \label{alg:mainAlg:line_schedule_init}

\For{$t \leftarrow 1, \ldots, T$}{

    Receive new input text $\mathbf{m}_t$ of length $\ell_t$;

    Compute embedding $\mathbf{p}_t$ of $\mathbf{m}_t$;

    \eIf{$(t \leq K_\mathrm{s}$ {\rm or} $t = s)$ {\rm and} $f(\mathbf{p}_t, \mathcal{C}_t) > 0$}{
        $\Identity_t \leftarrow 1$ (sampling slot, $t \in \mathcal{T}_\mathrm{s}$); \label{alg:mainAlg:line_warmup}
    }{
        Compute $\Identity_t$ from \eqref{eq:obj_online_solution}; \label{alg:mainAlg:line_drift_plus_penalty}
    }

    \If{$\Identity_t=1$}{
        Receive true cost $g(\ell_t)$ and output from LLM;

        Compute $a_{t+1}$, $b_{t+1}$ from \eqref{eq:cost_estimate_gradient_descent}; \label{alg:mainAlg:line_regression_parameters}

        Compute $\mathcal{C}_{t+1}$ from policy in Section~\ref{sec:online_algorithm:steps:cache_update};    \label{alg:mainAlg:line_cache_update}
    }
    \If{$(t \leq K_\mathrm{s}$ {\rm or} $t = s)$ {\rm and} $\Identity_t=0$}{
        Move the matched item into the sample segment (Section~\ref{sec:online_algorithm:steps:cache_update}); \label{alg:mainAlg:line_relabel}
    }
    \If{$t = s$}{
        $\delta \leftarrow \delta + 1$,\quad $s \leftarrow s + \delta$ (advance to next sampling slot); \label{alg:mainAlg:line_schedule_advance}
    }

    Compute $Q_{t+1}$ from \eqref{eq:queue_update}; \label{alg:mainAlg:line_queue_update}

}

\end{algorithm}

\subsubsection{Minimizing Drift-Plus-Penalty to Determine \texorpdfstring{$\Identity_t$}{I\_t}}
\label{sec:online_algorithm:drift}
We define a control parameter $V > 0$ which controls the trade-off between optimality and constraint satisfaction.
For a given cache $\mathcal{C}_t$, the algorithm minimizes the following drift-plus-penalty objective for each slot $t$:
\begin{align}
    \!\!\!&\textbf{P2:} \nonumber \\*
    \!\!\!&\min_{\Identity_t\in \{0, 1\}} V(1-\Identity_t) \cdot f(\mathbf{p}_t, \mathcal{C}_t) + Q_t(\Identity_t\cdot\hat{g}(\ell_t, a_t, b_t) - \overline{g}).\!
    \label{eq:obj_online}
\end{align}

The notion of drift here refers to the Lyapunov drift, which is the conditional expectation in the difference of squared queue lengths in two adjacent time slots $t+1$ and~$t$~\cite{neely2022stochastic}. Specifically, defining the quadratic Lyapunov function $L(Q_t) := \frac{1}{2}Q_t^2$, the drift is $\Delta_t := \Expectcond{L(Q_{t+1}) - L(Q_t)}{Q_t}$. Squaring the queue dynamics \eqref{eq:queue_update} and using the boundedness of the cost (Assumption~\ref{assumption:bounded_quantities} in Section~\ref{sec:analysis}) shows that $\Delta_t$ is at most the constant $\frac{G_1^2}{2}$ plus the queue-dependent term $\Expectcond{Q_t \left(\Identity_t \cdot g(\ell_t) - \overline{g}\right)}{Q_t}$, where $G_1$ is the cost upper bound. The drift captures the occupancy of the \emph{virtual queue}, i.e., the accumulated violation of the resource budget. It does \emph{not} capture the cache occupancy. The cache $\mathcal{C}_t$ enters the decision through the penalty term instead, which encodes the quality of the served response via the nearest-neighbor embedding distance. In the original Lyapunov optimization framework, the second term in the objective~\eqref{eq:obj_online} of \textbf{P2} is this queue-dependent term of the drift upper bound. However, we have replaced the exact cost $g(\ell_t)$ in \eqref{eq:queue_update} with the estimated cost $\hat{g}(\ell_t, a_t, b_t)$ in \eqref{eq:obj_online}, because the exact cost is unknown at this step of Algorithm~\ref{alg:mainAlg}. We will see in Section~\ref{sec:analysis} that, although we have made this replacement, we can still obtain theoretical performance guarantees.

The penalty term is the first term in the objective~\eqref{eq:obj_online} of \textbf{P2}, which corresponds the per-slot objective in \textbf{P1} multiplied by the control parameter $V$.

It is easy to see that \textbf{P2} has a simple solution:
\begin{align}
    \Identity_t =
    \begin{cases}
        0, & \textnormal{if } V \cdot f(\mathbf{p}_t, \mathcal{C}_t) \leq Q_t \cdot\hat{g}(\ell_t, a_t, b_t)\\
        1, & \textnormal{otherwise}.
    \end{cases}
    \label{eq:obj_online_solution}
\end{align}
Equivalently, the rule uses the cache when $f(\mathbf{p}_t, \mathcal{C}_t) \leq Q_t\, \hat{g}(\ell_t, a_t, b_t)/V$, i.e., it applies an adaptive threshold on the embedding distance that automatically adjusts to the budget utilization (through $Q_t$) and the estimated query cost (through $\hat{g}$).
If there is no ambiguity, \textit{we use $\Identity_t$ to denote this optimal solution to \textbf{P2} hereafter}.

\subsubsection{Cost Estimation}
For estimating the resource cost of any given input length $\ell_t$, we define a squared error function:
\begin{align}
    \!\!\!h(\ell_t, a, b) := (\hat{g}(\ell_t, a, b) - g(\ell_t))^2 = (a\ell_t+b- g(\ell_t))^2 .
\end{align}
We further define constants $A_0, A_1, B_0, B_1$, so that $[a, b]$ remains within the convex set of $\Omega := \{a, b : A_0 \leq a \leq A_1$ and $B_0 \leq b \leq B_1\}$. This is useful for stabilizing the cost estimation procedure and guaranteeing convergence.

Our goal of resource cost estimation is to minimize the mean squared error:
\begin{subequations}
\begin{alignat}{2}
    \textbf{P3:}\quad & \min_{a, b}\quad & \Expectbracket{ h(\ell_t, a, b) }\label{eq:cost_estimation_problem_obj}\\*
    & \,\,\,\textnormal{s.t.}& [a, b]\in\Omega.
\end{alignat}%
\end{subequations}%
In \eqref{eq:cost_estimation_problem_obj}, the expectation is over the possible input lengths $\ell_t$ and their corresponding costs $g(\ell_t)$, for all $t$.

If all the samples of $\{[\ell_t, g(\ell_t)]\}$ were available, \textbf{P3} has a closed-form solution. However, in our scenario, the samples are revealed one-by-one, so the closed-form solution is not applicable here. Instead, we perform one step of projected gradient descent every time when we receive a sample of $[\ell_t, g(\ell_t)]$, which happens in every slot $t$ with $\Identity_t=1$. The projected gradient descent update step is as follows:
\begin{align}
    &\begin{bmatrix}
        a_{t+1}\\
        b_{t+1}
    \end{bmatrix}
    =
    \mathrm{Proj}_\Omega\left\{
    \begin{bmatrix}
        a_t\\
        b_t
    \end{bmatrix}
    - \eta_t\nabla_{a, b} h(\ell_t, a, b)\big|_{a=a_t, b=b_t}\right\} \nonumber \\
    &=
    \begin{bmatrix}
        \max\left\{A_0, \min\left\{A_1, a_t - 2\eta_t \ell_t (a_t\ell_t\!+\!b_t\!-\! g(\ell_t))\right\}\right\}\\
        \max\left\{B_0, \min\left\{B_1, b_t - 2\eta_t  (a_t\ell_t\!+\!b_t\!- \!g(\ell_t))\right\}\right\}
    \end{bmatrix}\!,\!
    \label{eq:cost_estimate_gradient_descent}
\end{align}
where $\eta_t > 0$ is the gradient descent step size at time $t$, and the last equality is from the projection onto convex set.

\subsubsection{Cache Update}
\label{sec:online_algorithm:steps:cache_update}
The cache of capacity $K$ is organized into two segments: a \emph{sample segment} of capacity $K_\mathrm{s} := \lceil K/2 \rceil$ and a \emph{main segment} of capacity $K - K_\mathrm{s}$.

The sample segment is maintained by querying the LLM at a deterministic schedule of \emph{sampling slots}
\begin{align}
    \mathcal{T}_\mathrm{s} := \{1, \ldots, K_\mathrm{s}\} \cup \{\tau_1 < \tau_2 < \cdots\},
    \label{eq:sampling_schedule}
\end{align}
consisting of a short \emph{warm-up} (the first $K_\mathrm{s}$ slots, which quickly fill the segment) followed by slots whose gaps are at least $\Delta := \lceil K_\mathrm{s}(G_1 - G_0)/\overline{g}\rceil$ and grow without bound. Algorithm~\ref{alg:mainAlg} uses the concrete choice $\tau_1 = K_\mathrm{s} + \Delta$ and $\tau_{j+1} - \tau_j = \Delta + j$, generated online in Lines~\ref{alg:mainAlg:line_schedule_init} and~\ref{alg:mainAlg:line_schedule_advance}. The schedule is fixed before any input is received and requires no knowledge of the horizon $T$. At every sampling slot, the LLM is queried (Line~\ref{alg:mainAlg:line_warmup}) and the new item (input embedding and LLM output) is inserted into the sample segment, which is refreshed first-in-first-out. The resulting invariant, used in the analysis, is that \emph{past the warm-up, the sample segment contains the embeddings of the inputs observed at the $K_\mathrm{s}$ most recent sampling slots}. Displaced items are moved to the main segment or evicted, and a sampling slot whose input is already cached ($f(\mathbf{p}_t, \mathcal{C}_t) = 0$) marks the matching cached item as the newest sample, so the invariant and the cache dynamics \eqref{eq:cache_dynamics} are preserved in every case (Appendix~\ref{appendix:schedule_details}). Because the gaps grow, the number of sampling slots up to time $T$, denoted $M_T := |\mathcal{T}_\mathrm{s} \cap \{1, \ldots, T\}|$, satisfies $M_T = o(T)$ while $M_T \to \infty$ as $T \to \infty$. The former shows that the sampling overhead is asymptotically negligible, and the latter ensures that \emph{every cached sample item that is not sampled again is finally evicted}, so that the cache adapts as the input stream evolves.

At every slot $t \notin \mathcal{T}_\mathrm{s}$ with $\Identity_t = 1$, the new item is inserted into the main segment. If the main segment is not full, the new item is always added. Otherwise, a cache eviction policy decides which element $e_t$ to remove, among the main-segment items and the new element, in accordance with the cache dynamics \eqref{eq:cache_dynamics}. The remaining elements are then kept in the cache $\mathcal{C}_{t+1}$ used in the next time step $t+1$. Common eviction policies such as least recently used (LRU) and least frequently used (LFU) can be used. They correspond to choosing $e_t$ as the least recently hit-or-inserted item and the least frequently hit item, respectively.

We include the sampling phase because the items admitted by the decision rule \eqref{eq:obj_online_solution} are \emph{biased} samples of the inputs. An item is admitted only when it is far from the current cache content, and which of the admitted items stay depends on the eviction policy. In contrast, the sampling slots in \eqref{eq:sampling_schedule} are fixed before any input is seen, where the sample-segment content is an \emph{unbiased} sample of the input stream under a random arrival order. This enables the cache-mismatch analysis (Lemma~\ref{lemma:bound_cache_error} in Section~\ref{sec:analysis:optimality_gap}) to hold for \emph{any} eviction policy applied to the main segment, including the LRU and LFU policies in our experiments.

\subsection{Comparison to Online Learning in Lyapunov Optimization}
\label{sec:online_algorithm:novelty}

We note that there exist works where Lyapunov optimization is extended to the online learning setting, with the penalty and constraints being revealed after the decision in each slot $t$ is made~\cite{yu2017online,yu2019learning}. The setup in these works is related to ours. However, our problem has some unique characteristics: 1)~The true resource cost $g(\ell_t)$ is only revealed when $\Identity_t=1$ and not revealed when $\Identity_t=0$. 2)~The caching decision in each time $t$ depends on decisions made in previous time steps and also affects the algorithm performance and decisions in subsequent steps. Due to these characteristics, existing approaches are not directly applicable to our problem.

\label{sec:online_algorithm:cache_state}%
In particular, the second characteristic above violates the standard framework's assumption that the decision in each slot is chosen from an action space that is not influenced by the history of actions. We handle this by a \emph{decomposition} that underlies both our algorithm and its analysis. The drift-plus-penalty minimization \textbf{P2} optimizes only the per-slot decision $\Identity_t$ for the given current state $(\mathcal{C}_t, Q_t)$, and the entire effect of the history-dependent cache is isolated into a single \emph{cache mismatch} term in the optimality analysis, which is bounded by directly analyzing the cache trajectory instead of by Lyapunov arguments, as detailed in Section~\ref{sec:analysis}.

\section{Performance Analysis}
\label{sec:analysis}

In this section, we analyze the performance of our proposed algorithm theoretically, with focus on constraint satisfaction and optimality. We consider an arbitrary $T$ in our analysis, which includes and generalizes the special case of $T\rightarrow\infty$ that is primarily considered in~\cite{neely2022stochastic}. The full proofs of all theorems, lemmas, and corollaries in this section are given in Appendix~\ref{appendix:proofs}.

We first introduce a boundedness assumption that is common in Lyapunov optimization literature.

\begin{assumption}
    \label{assumption:bounded_quantities}
    There exist finite constants $\ell_\mathrm{max}>0$, $D\geq 0$, $G_0 > 0$, and $G_1 \geq G_0$, such that $\ell_t \leq \ell_\mathrm{max}$, $f(\mathbf{p}_t, \mathcal{C}_t) \in [0, D]$ whenever $\mathcal{C}_t \neq \emptyset$, and $\hat{g}(\ell_t, a_t, b_t), g(\ell_t), \overline{g} \in [G_0, G_1]$.
\end{assumption}

Assumption~\ref{assumption:bounded_quantities} is naturally satisfied in our system. The input length is bounded because any deployed LLM truncates its input at the context-window limit. The embedding distance is bounded because embedding models output vectors in a bounded set. In particular, $D = 2$ for unit-normalized embeddings with the $\ell^2$ distance, while the embeddings in our experiments are not unit-normalized, in which case $D$ is the diameter of the embedding model's bounded output set. The bound on $f$ applies whenever the cache is nonempty, which under Algorithm~\ref{alg:mainAlg} holds for all $t \geq 2$, because slot $1$ is a forced sampling slot that inserts $\mathbf{p}_1$ into the cache. The true cost is bounded because any LLM inference consumes a non-zero minimum amount of resources ($G_0 > 0$), while the maximum cost is limited by the context window, the maximum generation length, and practical timeouts ($G_1$). Finally, the estimated cost satisfies $\hat{g} \in [G_0, G_1]$ by construction, provided that the projection set $\Omega$ defined in Section~\ref{sec:online_algorithm:steps} is chosen such that $A_0 \ell + B_0 \geq G_0$ for all valid $\ell$ and $A_1 \ell_\mathrm{max} + B_1 \leq G_1$.

\subsection{Bounded Constraint Violation}

We begin by analyzing the constraint violation bound.
For convenience, we define $\Phi := \frac{VD}{G_0} + G_1$ and $\Theta := \Phi + K(G_1 - G_0)$. We also let $M_T := |\mathcal{T}_\mathrm{s} \cap \{1, \ldots, T\}|$ denote the number of sampling slots up to time $T$, and $B := 2M_T + \left\lceil \frac{M_T(G_1 - G_0)}{\overline{g}} \right\rceil = \mathcal{O}(M_T)$. By construction, $M_T = o(T)$, and the schedule in Section~\ref{sec:online_algorithm:steps:cache_update} with gaps growing linearly gives $M_T = \mathcal{O}(\sqrt{T})$ for any fixed cache size $K$.

\begin{theorem}
    \label{thm:bounded_queue_length}
    Under Assumption~\ref{assumption:bounded_quantities}, for every input sequence, the following hold deterministically. 1)~$Q_t \leq \Theta = \frac{VD}{G_0} + G_1 + K(G_1-G_0)$ for all $t$. 2)~The number of slots with an elevated queue length satisfies $\left|\{t \in \{1, \ldots, T\}: Q_t > \Phi\}\right| \leq B$ for every $T$.
\end{theorem}
\emph{Proof sketch.} The queue length increases only on a query, by at most $G_1-G_0$ \eqref{eq:queue_update}, and the rule \eqref{eq:obj_online_solution} ensures $\Identity_t=0$ whenever $Q_t>\Phi$, so excess $\phi_t:=\max\{0,Q_t-\Phi\}$ increases only at the $M_T$-enforced sampling slots and decreases by $\overline{g}$ per slot otherwise. The growing sampling gaps give it time to decrease between samples, which gives the constant bound $\Theta$ and the count $B$ of elevated slots.\qed

Using the queue update relation \eqref{eq:queue_update}, we immediately have the following upper bound on constraint violation.
\begin{corollary}
    \label{cor:constraint_violation_bound}
    The time-averaged cost satisfies
    $    \frac{1}{T} \sum_{t=1}^T \Expectbracket{\Identity_t \cdot g(\ell_t)} \leq \overline{g} + \frac{\Expectbracket{Q_{T+1}}}{T} \leq \overline{g} + \frac{VD}{G_0 T} + \frac{G_1}{T} {}+ \frac{K(G_1 - G_0)}{T}$.
\end{corollary}

\textbf{Remark.}
Different from the result for generic Lyapunov optimization where the queue length upper bound grows in $T$, such as~\cite[Eq. (4.7)]{neely2022stochastic} and~\cite[Theorem 1]{yu2017online}, our Theorem~\ref{thm:bounded_queue_length} gives a finite upper bound that does not grow in $T$ for our problem. This is an improvement over existing results. We can obtain this result because of the unique structure of our problem, where for any slot $t$, either the objective \eqref{eq:problem:objective} is non-zero (when $\Identity_t=0$) or the constraint variable, i.e., the left-hand side of \eqref{eq:problem:constraint}, is non-zero (when $\Identity_t=1$).
Due to this improvement, our time-averaged constraint violation bound in Corollary~\ref{cor:constraint_violation_bound} improves $\mathcal{O}\left(\frac{V}{\sqrt{T}}\right)$ in~\cite{neely2022stochastic,yu2017online} to $\mathcal{O}\left(\frac{V{}+K}{T}\right)$.

The finite queue length upper bound also makes it possible to analyze the optimality gap despite the fact that the resource cost estimation parameters and the cache are updated only when $\Identity_t=1$. This is because $\Identity_t=1$ occurs ``frequently enough,'' as shown in the next subsection.

We also note that we only need Assumption~\ref{assumption:bounded_quantities} for Theorem~\ref{thm:bounded_queue_length} and Corollary~\ref{cor:constraint_violation_bound} to hold. Since the proof of Theorem~\ref{thm:bounded_queue_length} is a per-sample-path argument, the constraint satisfaction guarantees hold for arbitrary input sequences. This means that the constraint violation is bounded regardless of the resource cost estimation error. Although this result may appear surprising, it is true because the virtual queue capturing constraint violation is updated based on the actual cost $g(\ell_t)$ instead of the estimated cost, as stated in~\eqref{eq:queue_update}. As long as both the actual and estimated costs are bounded (Assumption~\ref{assumption:bounded_quantities}), the constraint violation is bounded and goes to zero as $T\rightarrow\infty$, as shown in Corollary~\ref{cor:constraint_violation_bound}.

\subsection{Bounded Optimality Gap}
\label{sec:analysis:optimality_gap}

We compare the result of Algorithm~\ref{alg:mainAlg}, which operates online without any knowledge of future inputs, against an \emph{optimal offline policy} that knows the entire input sequence $\{(\mathbf{p}_t, \ell_t, g(\ell_t))\}_{t=1}^T$ in advance, including the exact values of the resource costs, and makes optimal query and eviction decisions with this knowledge. The cache of an offline policy evolves along the input sequence through its own query and eviction decisions, subject to the same cache dynamics \eqref{eq:cache_dynamics} as our algorithm. The analysis in this subsection proceeds in three steps, namely a comparison result that holds for arbitrary input sequences (Theorem~\ref{thm:optimality_gap_intermediate}), followed by bounds on the resource cost estimation error (Lemma~\ref{lemma:bound_cost_estimation_error}, under Assumption~\ref{assumption:cost_model}) and on the cache mismatch (Lemma~\ref{lemma:bound_cache_error}, under Assumption~\ref{assumption:random_order}).

We now formally define the class of reference policies. For a given \emph{frame length} $W \in \{1, \ldots, T\}$, partition the time horizon into frames $\mathcal{F}_j := \{(j-1)W + 1, \ldots, \min\{jW, T\}\}$ for $j \in \{1, \ldots, \lceil T/W \rceil\}$.
\begin{definition}[Offline reference policies]
\label{def:benchmark_class}
For a frame length $W$, let $\Pi_W$ denote the set of policies $\pi^* = (\{\Identity_t^*\}, \{e_t^*\})$ that satisfy the following requirements: 1)~The decisions $\Identity_t^* \in \{0,1\}$ and $e_t^*$ may be arbitrary functions of the \emph{entire} input sequence $\{(\mathbf{p}_t, \ell_t, g(\ell_t))\}_{t=1}^T$, i.e., the policy is offline (non-causal). 2)~The reference cache $\mathcal{C}_t^*$ evolves according to the cache dynamics \eqref{eq:cache_dynamics} driven by $(\Identity_t^*, e_t^*)$, with $\mathcal{C}_1^* = \emptyset$. 3)~The resource budget is satisfied within every frame, i.e.,
\begin{align}
    \sum_{t \in \mathcal{F}_j} \Identity_t^* \cdot g(\ell_t) \leq |\mathcal{F}_j| \cdot \overline{g}, \quad \forall j \in \{1, \ldots, \lceil T/W\rceil\}.
    \label{eq:frame_budget}
\end{align}
The optimal offline value is defined as
\begin{align}
    y_W^* := \min_{\pi^* \in \Pi_W} \frac{1}{T}\sum_{t=1}^T \Expectbracket{(1 - \Identity_t^*)\cdot f(\mathbf{p}_t, \mathcal{C}_t^*)},
    \label{eq:benchmark_value}
\end{align}
and a policy attaining $y_W^*$ is called an \emph{optimal offline policy}.
\end{definition}

Requirement~2) is necessary for a meaningful comparison, because a reference with an arbitrarily resettable cache could pre-load each $\mathbf{p}_t$ and achieve zero objective at zero cost. The optimal offline policy is thus the analogue of B\'el\'ady's algorithm~\cite{belady1966study}, although B\'el\'ady's farthest-in-future rule~\cite{mattson1970evaluation} is not necessarily optimal under our graded distances and heterogeneous query costs, so we define the optimum directly as the minimizer in \eqref{eq:benchmark_value}. The class $\Pi_W$ contains every causal policy following the cache dynamics and per-frame budget, including LRU and LFU. Requirement~3) applies the budget over frames of $W$ slots instead of the whole horizon, as in lookahead benchmarks for universal scheduling~\cite{neely2010universal,neely2022stochastic}, since an offline policy that is bound horizon-wide could concentrate all its queries at one time. Replacing $W$ by a multiple of $W$ yields a stronger reference at the price of an $\mathcal{O}(W/V)$ term in the gap, so any $W = o(V)$ leaves the asymptotics unchanged.
\begin{theorem}
    \label{thm:optimality_gap_intermediate}
    Suppose Assumption~\ref{assumption:bounded_quantities} holds. Let $\pi^* = (\{\Identity_t^*\}, \{e_t^*\}) \in \Pi_W$ be an arbitrary reference policy from Definition~\ref{def:benchmark_class}, with cache trajectory $\{\mathcal{C}_t^*\}$ and objective value $y_{\pi^*} := \frac{1}{T}\sum_{t=1}^T \Expectbracket{(1-\Identity_t^*) f(\mathbf{p}_t, \mathcal{C}_t^*)}$. For any frame length $W$ and any $T$, we have
    \begin{align}
        &\frac{1}{T}\sum_{t=1}^T\Expectbracket{(1-\Identity_t) \cdot f(\mathbf{p}_t, \mathcal{C}_t)} \nonumber\\
        &\leq y_{\pi^*} \!+ \!\frac{G_1^2}{2V} {} + \frac{W G_1^2}{V} + E_T \nonumber\\
        &\quad+ \frac{2\Phi}{VT} \sum_{t=1}^{T}\Expectbracket{\Big.\mathds{1}\{0 < Q_t \leq \Phi\}\left|\hat{g}(\ell_t, a_t, b_t) - g(\ell_t) \right|} \nonumber\\
        &\quad+ \frac{1}{T}\sum_{t=1}^{T}\Expectbracket{\Big. \big(f(\mathbf{p}_t, \mathcal{C}_t) - f(\mathbf{p}_t, \mathcal{C}_{t}^*)\big)_+},
        \label{eq:thm2_bound}
    \end{align}%
    where $(x)_+ := \max\{0, x\}$, $\mathds{1}\{\cdot\}$ is the indicator function, $\Phi$, $\Theta$, and $B$ are defined before Theorem~\ref{thm:bounded_queue_length}, and $E_T := \frac{2\Theta (G_1 \!-\! G_0) B + 2 \Theta G_1 M_T + W^2 G_1^2}{VT}= \mathcal{O}\left(\frac{M_T}{T} + \frac{M_T^2 \!+\! W^2}{VT}\right)$ for $T \geq K_\mathrm{s}$ (so that $K \leq 2K_\mathrm{s} \leq 2M_T$)
collects the transient terms caused by the sampling phase and the frame boundaries. Note that $\frac{2\Phi}{VT} = 2\left(\frac{D}{G_0T} + \frac{G_1}{VT}\right)$. The last term in \eqref{eq:thm2_bound} is the \emph{cache mismatch} term, which captures the excess embedding distance incurred by serving from the algorithm's cache $\mathcal{C}_t$ instead of the reference policy's time-varying cache $\mathcal{C}_t^*$. We use the convention $(f(\mathbf{p}_t, \mathcal{C}_t) - f(\mathbf{p}_t, \mathcal{C}_t^*))_+ := 0$ when both caches are empty, which occurs only at $t = 1$.
\end{theorem}
\emph{Proof sketch.} The argument is pathwise. Since $\Identity_t$ minimizes \textbf{P2} on every sample path, the offline $\Identity_t^*$ can be substituted as a comparator, which introduces the cost-estimation term (as \textbf{P2} uses $\hat{g}$) and the cache-mismatch term (as the algorithm serves from $\mathcal{C}_t$), per the decomposition of Section~\ref{sec:online_algorithm:cache_state}. The forced-sampling and elevated-queue slots (at most $M_T$ and $B$, by Theorem~\ref{thm:bounded_queue_length}) give the transient $E_T$, and the cross-term $\sum_t Q_t (\Identity_t^* g(\ell_t) - \overline{g})$ is bounded by Abel summation over frames using the per-frame budget \eqref{eq:frame_budget}, yielding the $\frac{W G_1^2}{V}$ term.\qed

The first two terms in Theorem~\ref{thm:optimality_gap_intermediate} show an additive error of $\mathcal{O}\left(\frac{1}{V}\right)$, which is commonly observed in Lyapunov optimization~\cite{neely2022stochastic}. The term $\frac{WG_1^2}{V}$ is the price of comparing against an offline policy with frame length $W$, as discussed after Definition~\ref{def:benchmark_class}, and $E_T$ collects transient terms. Since \eqref{eq:thm2_bound} holds for every policy in $\Pi_W$, it holds in particular for an optimal offline policy, in which case $y_{\pi^*} = y_W^*$. The last two terms are related to the error in resource cost estimation and the embedding distance that depends on the cached content, which are unique to our problem.

Next, we bound the last two terms in Theorem~\ref{thm:optimality_gap_intermediate}. Since the resource cost estimation parameters are only updated when $\Identity_t=1$, we let $\psi(t) := |\{\tau \leq t: \Identity_\tau = 1\}|$ denote the number of updates performed up to slot $t$, which is at least $1$ for every $t$, because slot $1$ is a forced sampling slot with an empty cache. An auxiliary lemma (Lemma~\ref{lemma:non_update_interval}) shows that between consecutive updates, at most $\gamma + 1 = \mathcal{O}(V)$ slots have $0 < Q_t \leq \Phi$.

For the \textbf{cost-estimation error term}, since the resource cost $g(\ell_t)$ must be learned online from samples observed only when the LLM is queried, we first introduce the following assumption on the cost structure.

\begin{assumption}
    \label{assumption:cost_model}
    There exist $a^\circ \in [A_0, A_1]$ and $b^\circ \in [B_0, B_1]$ such that the following hold: 1)~The cost satisfies $g(\ell_t) = a^\circ \ell_t + b^\circ + \epsilon_t$ for all $t$, where the noise $\epsilon_t$ is bounded and forms a \emph{martingale-difference} sequence, i.e., $\Expectcond{\epsilon_t}{\mathcal{H}_t} = 0$, where $\mathcal{H}_t$ denotes the history up to and including the input at slot $t$, before $g(\ell_t)$ is revealed. 2)~\emph{(Persistent excitation~\cite{sastry1989adaptive})} There is a constant $\lambda > 0$ such that, for every $k$, the input $\mathbf{x}_{u_k} := [\ell_{u_k}, 1]^{\rm T}$ observed at the $k$-th update slot $u_k$ (i.e., the $k$-th slot with $\Identity_t = 1$) satisfies $\Expectcond{\mathbf{x}_{u_k}\mathbf{x}_{u_k}^{\rm T}}{\mathcal{G}_{k-1}} \succeq \lambda \mathbf{I}$, where $\mathcal{G}_{k-1}$ denotes the history up to the $(k-1)$-th update. If fewer than $k$ updates occur, $\mathbf{x}_{u_k}$ is an independent draw with the same distribution as $\mathbf{x}_{u_1}$, which is a convention only for the analysis. We define $h^* := \sup_t \Expectbracket{\epsilon_t^2}$, which coincides with the optimal value of \textbf{P3} when the noise is stationary.
\end{assumption}

Part~1) of Assumption~\ref{assumption:cost_model} states that the linear model is well-specified up to zero-mean noise, motivated by the strong linear correlation observed in practice (Fig.~\ref{fig:length_energy}, Pearson coefficient $r = 0.93$). The noise only needs zero mean given the past, so its distribution may drift over time, capturing system dynamics such as concurrent workloads. Part~2) is a \emph{persistent excitation} condition, which is standard in adaptive estimation~\cite{sastry1989adaptive}, meaning that the length observed at the next update slot retains some variability given the past, so that both parameters remain identifiable. Neither part assumes i.i.d.\ inputs, so the lengths $\{\ell_t\}$ may be correlated, non-stationary, and bursty, and the observed samples may be \emph{selected} by the algorithm's own rule \eqref{eq:obj_online_solution}.

\rev{Other cost factors, e.g., batching, can be added as features of the predictor if they are known at decision time, and Lemma~\ref{lemma:bound_cost_estimation_error} holds unchanged. Unknown factors, e.g., the output length, only enter the prediction error in \eqref{eq:thm2_bound}, and the budget guarantee holds as long as the predicted cost satisfies Assumption~\ref{assumption:bounded_quantities} (see Appendix~\ref{appendix:cost}).}

\begin{lemma}
    \label{lemma:bound_cost_estimation_error}
    Suppose Assumptions \ref{assumption:bounded_quantities} and \ref{assumption:cost_model} hold and $V \geq 1$. There exists a learning rate sequence $\{\eta_t\}$, so that
    \begin{align*}
        \frac{1}{T}\!\sum_{t=1}^{T} \!\Expectsubbracket{\!\!}{\Big.\mathds{1}\{0 \!<\! Q_t \!\leq\! \Phi\}\!\left|\hat{g}(\ell_t,\! a_t,\! b_t)\!-\! g(\ell_t)\right|} \!\leq  \!\mathcal{O}\left(\!\!\sqrt{h^*}\! +\!\frac{V}{\sqrt{T}}\!\right)\!,
    \end{align*}
    where the constant inside $\mathcal{O}(\cdot)$ depends only on $\ell_\mathrm{max}$, $G_0$, $G_1$, $D$, $\overline{g}$, the diameter of $\Omega$, and the constant $\lambda$ of Assumption~\ref{assumption:cost_model}.
\end{lemma}
\emph{Proof sketch.} Part 1) of Assumption~\ref{assumption:cost_model} makes every stochastic gradient of \eqref{eq:cost_estimate_gradient_descent} point, in conditional expectation, toward the common minimizer $(a^\circ, b^\circ)$, and Part 2) of Assumption~\ref{assumption:cost_model} makes the loss strongly convex. The standard projected-SGD analysis~\cite{rakhlin2012making} then bounds the expected squared parameter error after $k$ updates by $\mathcal{O}(1/k)$. Summing the resulting error bound over the $\mathcal{O}(V)$ slots per update interval with $0<Q_t\leq\Phi$ (Lemma~\ref{lemma:non_update_interval}) and over $k$, and dividing by $T$, gives the $\mathcal{O}(V/\sqrt{T})$ term. Elevated-queue slots are handled separately via $E_T$.\qed

For the \textbf{cache mismatch term} in Theorem~\ref{thm:optimality_gap_intermediate}, we first explain that \textit{no online policy can keep this term small under adversarially ordered inputs}, so our optimality analysis needs an assumption on the input order. Informally, suppose the embedding space contains $K+1$ points at the maximal pairwise distance $D$, and consider an adversary that always requests a point absent from the online cache. The online policy then has the largest possible mismatch $D$ in almost every slot, whereas an offline reference following B\'el\'ady's farthest-in-future rule~\cite{belady1966study,mattson1970evaluation} incurs non-zero distance in at most a $\frac{1}{K+1}$ fraction of slots.  For \emph{every} deterministic online policy whose cache evolves according to \eqref{eq:cache_dynamics}, there is an input sequence on which the time-averaged cache mismatch is at least $D(1 - \frac{1}{K+1} - \frac{K+1}{T})$, regardless of how the cache is managed, so no bound that is smaller than the trivial value $D$ can be established. If the budget additionally binds in the sense that $\overline{g} < G_0$, the same construction makes the optimality gap of every budget-feasible online policy at least $D(1 - \overline{g}/G_0) - DW/T$, so a vanishing gap is impossible for worst-case input orders. Thus, some restriction on the order is unavoidable, and it is not an artifact of our particular algorithm or proof. We adopt the standard restriction of \emph{random-order model}~\cite{gupta2021random}. It leaves the input \emph{contents} fully adversarial and randomizes only their arrival \emph{order}. Theorem~\ref{thm:mismatch_impossibility} formalizes this as a graded-distance analogue of the classical lower bound for online paging~\cite{sleator1985amortized}, and (Remark~\ref{remark:objective_gap}).
\begin{assumption}[Random arrival order]
    \label{assumption:random_order}
    There is an arbitrary multiset of input pairs $\mathcal{A} := \{(\tilde{\mathbf{p}}_i, \tilde{\ell}_i)\}_{i=1}^T$, which may be chosen adversarially, where $\tilde{\mathbf{p}}_i \in \mathbb{R}^d$ and $\tilde{\ell}_i$ denote the embedding and the length of the $i$-th input in $\mathcal{A}$. The inputs arrive in a uniformly random order, i.e., $(\mathbf{p}_t, \ell_t) = (\tilde{\mathbf{p}}_{\sigma(t)}, \tilde{\ell}_{\sigma(t)})$ for all $t$, where $\sigma$ is a uniformly random permutation of $\{1, \ldots, T\}$ drawn independently of the cost noise $\{\epsilon_t\}$.
\end{assumption}

Intuitively, Assumption~\ref{assumption:random_order} separates \emph{which} inputs are served over the horizon from the \emph{order} in which they arrive. The adversary chooses the multiset $\mathcal{A}$ of all $T$ input pairs, with arbitrary values, repetitions, popularity skew, and clustering, which are all unknown to the algorithm. Sequences of i.i.d.\ inputs are a special case, since an i.i.d.\ sequence is exchangeable. The uniformly random order removes only the adversary's ability to time each input against the algorithm's current cache content, which is exactly the ability used in the proof of Theorem~\ref{thm:mismatch_impossibility}. The assumption is a good approximation for an edge server that aggregates queries from many independent users, since the interleaving of queries from independent sources randomizes the timing of each individual source. Naturally occurring order correlations, e.g., bursts of semantically similar queries, tend to \emph{help} caching, because a query arriving within a burst is likely close to a recently cached query.

We measure the quality of the cached content against the \emph{empirical quantization error}~\cite{gersho1992vector} of the input multiset. For any real $m \geq 1$, define
\begin{align}
    \hat{q}(m) := \min_{\mathcal{S} \subset \mathbb{R}^d:\, |\mathcal{S}| \leq \lfloor m \rfloor}\ \frac{1}{T}\sum_{i=1}^{T} f(\tilde{\mathbf{p}}_i, \mathcal{S}),
    \label{eq:quantization_error}
\end{align}
i.e., the minimum average nearest-neighbor distance achievable for the actual input multiset by any fixed set of at most $\lfloor m \rfloor$ points. Building the floor into $\hat{q}(\cdot)$ makes $\hat{q}(\sqrt{K})$, the resolution used in our bounds, well-defined, while $\hat{q}(K')$ at an integer $K'$ is just the error at $K'$ points. The quantity $\hat{q}(m)$ is a sequence-dependent and distribution-free measure of how ``coverable'' the inputs are. It is \textit{non-increasing} in $m$ and equals zero once $\lfloor m\rfloor$ is at least the number of distinct embeddings in $\mathcal{A}$.

A covering argument also gives the closed-form worst-case bound $\hat{q}(m) = \mathcal{O}(D\,m^{-1/d})$ for every bounded input sequence, which degrades with the dimension $d$. The data-dependent $\hat{q}(\cdot)$ is far smaller for structured inputs, e.g., it is at most $r$ for inputs in $K_0$ clusters of radius $r$ (when $\lfloor m\rfloor \geq K_0$), and scales as $\mathcal{O}(m^{-1/d_0})$ for inputs near a manifold of intrinsic dimension $d_0 \ll d$. Because text embeddings are typically clustered and low-dimensional in this sense, we state our guarantees in terms of $\hat{q}(\cdot)$.

\begin{lemma}
    \label{lemma:bound_cache_error}
    Suppose Assumptions \ref{assumption:bounded_quantities} and \ref{assumption:random_order} hold, $\rho$ is a metric, and Algorithm~\ref{alg:mainAlg} uses an arbitrary eviction policy for the main cache segment. Then, for \emph{any} reference cache trajectory $\{\mathcal{C}_t^*\}$ (in particular, that of any policy in $\Pi_W$) and any $t > K_\mathrm{s}$, where $K_\mathrm{s} = \lceil K/2\rceil$ is the sample-segment capacity, we have %
    \begin{align}
        \Expectbracket{\Big. \left(f(\mathbf{p}_t, \mathcal{C}_t)  - f(\mathbf{p}_t, \mathcal{C}_{t}^*)\right)_+}
        {}\leq \mathcal{O}\!\left(\hat{q}(\sqrt{K}) + \frac{D}{\sqrt{K}}\right),
        \label{eq:lemma_cache_bound}
    \end{align}
    with the exact constants, and a more general bound $\mathcal{O}(\hat{q}(K') + DK'/K_\mathrm{s})$ for any analysis resolution $K' \in \{1, \ldots, K_\mathrm{s}\}$.
\end{lemma}

\emph{Proof sketch.} Since $f\geq 0$, the mismatch is at most $f(\mathbf{p}_t, \mathcal{C}_t)$, so no property of the reference cache is used (hence the bound holds for any $\{\mathcal{C}_t^*\}$). The sample segment holds the embeddings of the $K_\mathrm{s}$ most recent sampling slots, an unbiased sample of the multiset under Assumption~\ref{assumption:random_order}. Comparing with an optimal empirical quantizer $\mathcal{S}$ of $K'$ points: when a sampled arrival shares $\mathbf{p}_t$'s Voronoi cell, the triangle inequality bounds $f(\mathbf{p}_t, \mathcal{C}_t)$ by two terms averaging $\hat{q}(K')$, and the missed cells are an $\mathcal{O}(K'/K_\mathrm{s})$ fraction.\qed

The choice $K' = \lfloor\sqrt{K}\rfloor$ in the proof balances the quantization error, which falls in $K'$, against the chance that the size-$K_\mathrm{s}$ sample misses one of the $K'$ regions, which grows in $K'$. Both terms of the displayed bound vanish as $K$ grows for coverable inputs, in contrast to the $\Omega(D)$ lower bound under an adversarial order (Theorem~\ref{thm:mismatch_impossibility}), so the arrival order is exactly what separates the achievable regime from the impossible one. Any practical eviction policy, such as LRU or LFU, can manage the main segment and can further reduce the embedding distance beyond the guarantee, e.g., when the arrival order contains bursts of similar queries. Finally, classical caching theory states guarantees for LRU as a constant \emph{multiplicative} competitive ratio, whereas Theorem~\ref{thm:optimality_gap_final} below gives an \emph{additive} gap that vanishes as $V$, $K$, and $T$ grow, up to the floor $\sqrt{h^*}$ plus the cache-coverage error, which is zero for affine costs and coverable inputs. This is a stronger form of near-optimality.

We now state the \textbf{final bound} on the optimality gap.
\begin{theorem}
    \label{thm:optimality_gap_final}
    Under the conditions of Lemmas~\ref{lemma:bound_cost_estimation_error} and \ref{lemma:bound_cache_error}, for any frame length $W$ and any $V \geq 1$,
    \begin{align}
        &\frac{1}{T}\sum_{t=1}^T\Expectbracket{(1-\Identity_t) \cdot f(\mathbf{p}_t, \mathcal{C}_t)} \nonumber\\
        &\leq y_{W}^* + \mathcal{O}\left(\frac{1}{V} {}+ \frac{W}{V} +\sqrt{h^*} + \frac{V}{\sqrt{T}} + \frac{M_T}{T} {}+ \frac{M_T^2 \!+\! W^2}{VT}\right) \nonumber\\
        &\quad {}+ \mathcal{O}\!\left(\hat{q}(\sqrt{K}) + \frac{D}{\sqrt{K}}\right),
        \label{eq:optimality_gap_final}
    \end{align}
    where $y_W^*$ is the optimal offline value in \eqref{eq:benchmark_value}.
\end{theorem}
\emph{Proof sketch.} Plug the cost-estimation bound (Lemma~\ref{lemma:bound_cost_estimation_error}) and the cache-mismatch bound (Lemma~\ref{lemma:bound_cache_error}, applied for $t>K_\mathrm{s}$, the first $K_\mathrm{s}$ slots being absorbed into the $\mathcal{O}(M_T/T)$ transient) into the comparison bound of Theorem~\ref{thm:optimality_gap_intermediate}, taking $\pi^*$ to be an optimal offline policy so that $y_{\pi^*}=y_W^*$.\qed

In \eqref{eq:optimality_gap_final}, $\mathcal{O}(\frac{W}{V})$ is the price of the offline comparison, $\sqrt{h^*}$ and $\mathcal{O}(\frac{V}{\sqrt{T}})$ come from the online cost estimation, the terms containing $M_T$ are sampling-phase transients, and the last term bounds the cache mismatch. All constants hidden in the $\mathcal{O}(\cdot)$ notation are derived in the appendices and depend only on $D$, $G_0$, $G_1$, $\overline{g}$, $\ell_\mathrm{max}$, the diameter of $\Omega$, and $\lambda$ (Assumption~\ref{assumption:cost_model}). Corollary~\ref{cor:asymptotic_optimality} makes the asymptotics precise.

\begin{corollary}[Vanishing optimality gap]
\label{cor:asymptotic_optimality}
Under the conditions of Theorem~\ref{thm:optimality_gap_final}, fix any cache size $K$. Set $V = T^{\sfrac{1}{4}}$ and $W = o(T^{\sfrac{1}{4}})$, with the sampling schedule of Section~\ref{sec:online_algorithm:steps:cache_update}. Then
\begin{align}
    &\frac{1}{T}\sum_{t=1}^T \Expectbracket{(1-\Identity_t) f(\mathbf{p}_t, \mathcal{C}_t)} \nonumber\\
    &\quad \leq y_W^* + \mathcal{O}\!\left(\frac{1+W}{T^{\sfrac{1}{4}}}\right) + \mathcal{O}\!\left(\sqrt{h^*} + \hat{q}(\sqrt{K}) + \frac{D}{\sqrt{K}}\right).
    \label{eq:asymptotic_gap}
\end{align}
\end{corollary}
The objective thus approaches $y_W^*$ plus a horizon-independent floor at rate $\mathcal{O}(T^{-\sfrac{1}{4}})$. The floor, $\sqrt{h^*}$ plus the cache-coverage error $\mathcal{O}(\hat{q}(\sqrt{K}) + D/\sqrt{K})$, vanishes as the cache grows (for asymptotically coverable inputs) and as $h^* \to 0$ (affine cost). Thus $K$ is a finite design parameter that need not grow with $T$. A version of the gap with no data-dependent quantity, with the floor $\hat{q}(\sqrt{K})$ replaced by the closed-form covering bound $\mathcal{O}(D\,K^{-1/(2d)})$, is given as Corollary~\ref{cor:closed_form_gap} in Appendix~\ref{appendix:closed_form}.

\begin{table*}[t]
    \caption{Inference accuracy metric (BLEU-1 for WMT14, ROUGE-1 for SAMSum, classification accuracy for Banking77) and per-input energy, showing mean $\pm$ standard deviation}
    \label{tab:main_results}\vspace{-0.75\baselineskip}
    \centering
    \renewcommand{\arraystretch}{1.0}
    \setlength{\tabcolsep}{5pt}
    \begin{tabular}{c|c|c|c|c|c|c|c|c|c}
        \thickhline
        \multirow{2}{*}{\textbf{Dataset}} & \textbf{Method} & \multicolumn{2}{c|}{\textbf{Proposed}} & \multicolumn{2}{c|}{\!\!\!\textbf{Similarity caching}~{\tiny\cite{finamore2022accelerating,falchi2008metric,mazziane2022computing,chierichetti2009similarity,neglia2021similarity,salem2022ascent}}\!\!\!\!} & \multicolumn{2}{c|}{\textbf{Exact caching}~{\tiny\cite{zhu2024towards,podlipnig2003survey}}} & \multicolumn{2}{c}{\textbf{No caching}} \\
        \cline{2-10}
        & \!\!\textbf{Budget} (J)\!\! & \!\!\!Perf. metric (\%)\!\!\! & Energy (J) & \!\!\!Perf. metric (\%)\!\!\! & Energy (J) & \!\!\!Perf. metric (\%)\!\!\! & Energy (J) & \!\!\!Perf. metric (\%)\!\!\! & Energy (J) \\
        \thickhline
        \multirow{4}{*}{WMT14} & $\overline{g} = 50$  & \!$\mathbf{23.3}${\scriptsize $\pm 0.6$}\! & \!$51.3${\scriptsize $\pm 0.1$}\! & \!$19.2${\scriptsize $\pm 0.4$}\! & \!$50.4${\scriptsize $\pm 2.5$}\! & \!$10.1${\scriptsize $\pm 0.5$}\! & \!$47.1${\scriptsize $\pm 3.1$}\! & \!$6.8${\scriptsize $\pm 0.4$}\! & \!$54.0${\scriptsize $\pm 1.9$}\! \\
        & $\overline{g} = 100$  & \!$\mathbf{29.7}${\scriptsize $\pm 0.5$}\! & \!$101.1${\scriptsize $\pm 0.1$}\! & \!$24.2${\scriptsize $\pm 0.4$}\! & \!$101.7${\scriptsize $\pm 5.1$}\! & \!$16.4${\scriptsize $\pm 0.5$}\! & \!$98.3${\scriptsize $\pm 6.5$}\! & \!$13.0${\scriptsize $\pm 0.4$}\! & \!$103.2${\scriptsize $\pm 2.7$}\! \\
        & $\overline{g} = 200$  & \!$\mathbf{38.9}${\scriptsize $\pm 0.5$}\! & \!$200.6${\scriptsize $\pm 0.2$}\! & \!$32.0${\scriptsize $\pm 0.9$}\! & \!$193.7${\scriptsize $\pm 4.9$}\! & \!$27.5${\scriptsize $\pm 1.0$}\! & \!$196.3${\scriptsize $\pm 5.9$}\! & \!$25.0${\scriptsize $\pm 0.5$}\! & \!$195.7${\scriptsize $\pm 4.8$}\! \\
        & $\overline{g} = 300$  & \!$\mathbf{44.9}${\scriptsize $\pm 0.7$}\! & \!$288.5${\scriptsize $\pm 2.2$}\! & \!$40.6${\scriptsize $\pm 1.0$}\! & \!$294.3${\scriptsize $\pm 4.6$}\! & \!$39.1${\scriptsize $\pm 1.1$}\! & \!$298.1${\scriptsize $\pm 4.1$}\! & \!$37.3${\scriptsize $\pm 0.8$}\! & \!$290.3${\scriptsize $\pm 5.9$}\! \\
        \thickhline
        \multirow{4}{*}{\!\!SAMSum\!\!} & $\overline{g} = 50$  & \!$\mathbf{22.1}${\scriptsize $\pm 0.4$}\! & \!$50.9${\scriptsize $\pm 0.1$}\! & \!$19.1${\scriptsize $\pm 0.6$}\! & \!$52.8${\scriptsize $\pm 3.6$}\! & \!$8.9${\scriptsize $\pm 0.6$}\! & \!$48.1${\scriptsize $\pm 2.8$}\! & \!$6.3${\scriptsize $\pm 0.2$}\! & \!$54.6${\scriptsize $\pm 1.4$}\! \\
        & $\overline{g} = 100$  & \!$\mathbf{26.6}${\scriptsize $\pm 0.1$}\! & \!$100.7${\scriptsize $\pm 0.1$}\! & \!$23.3${\scriptsize $\pm 0.4$}\! & \!$104.6${\scriptsize $\pm 3.8$}\! & \!$14.9${\scriptsize $\pm 0.4$}\! & \!$101.8${\scriptsize $\pm 4.8$}\! & \!$12.3${\scriptsize $\pm 0.2$}\! & \!$105.7${\scriptsize $\pm 2.4$}\! \\
        & $\overline{g} = 200$  & \!$\mathbf{34.0}${\scriptsize $\pm 0.2$}\! & \!$200.4${\scriptsize $\pm 0.1$}\! & \!$29.8${\scriptsize $\pm 0.3$}\! & \!$197.1${\scriptsize $\pm 3.8$}\! & \!$25.1${\scriptsize $\pm 0.8$}\! & \!$198.1${\scriptsize $\pm 6.1$}\! & \!$23.1${\scriptsize $\pm 0.4$}\! & \!$195.5${\scriptsize $\pm 2.4$}\! \\
        & $\overline{g} = 300$  & \!$\mathbf{38.4}${\scriptsize $\pm 0.2$}\! & \!$278.1${\scriptsize $\pm 4.5$}\! & \!$36.7${\scriptsize $\pm 0.3$}\! & \!$299.6${\scriptsize $\pm 3.6$}\! & \!$35.7${\scriptsize $\pm 0.7$}\! & \!$301.8${\scriptsize $\pm 6.3$}\! & \!$35.2${\scriptsize $\pm 0.3$}\! & \!$299.6${\scriptsize $\pm 3.7$}\! \\
        \thickhline
        \multirow{4}{*}{\!\!\!\!Banking77\!\!\!\!} & $\overline{g} = 25$  & \!$\mathbf{42.4}${\scriptsize $\pm 1.4$}\! & \!$25.9${\scriptsize $\pm 0.1$}\! & \!$37.2${\scriptsize $\pm 1.3$}\! & \!$25.7${\scriptsize $\pm 1.0$}\! & \!$12.8${\scriptsize $\pm 0.8$}\! & \!$24.2${\scriptsize $\pm 0.8$}\! & \!$11.2${\scriptsize $\pm 0.3$}\! & \!$26.2${\scriptsize $\pm 0.9$}\! \\
        & $\overline{g} = 50$  & \!$\mathbf{48.5}${\scriptsize $\pm 1.3$}\! & \!$50.9${\scriptsize $\pm 0.1$}\! & \!$42.8${\scriptsize $\pm 1.3$}\! & \!$51.1${\scriptsize $\pm 1.1$}\! & \!$23.3${\scriptsize $\pm 0.9$}\! & \!$50.0${\scriptsize $\pm 1.9$}\! & \!$21.9${\scriptsize $\pm 0.3$}\! & \!$51.7${\scriptsize $\pm 1.8$}\! \\
        & $\overline{g} = 100$  & \!$\mathbf{57.2}${\scriptsize $\pm 1.3$}\! & \!$100.7${\scriptsize $\pm 0.1$}\! & \!$51.4${\scriptsize $\pm 1.2$}\! & \!$98.1${\scriptsize $\pm 0.7$}\! & \!$43.3${\scriptsize $\pm 1.9$}\! & \!$99.7${\scriptsize $\pm 2.0$}\! & \!$41.2${\scriptsize $\pm 1.6$}\! & \!$97.9${\scriptsize $\pm 0.8$}\! \\
        & $\overline{g} = 150$  & \!$\mathbf{59.2}${\scriptsize $\pm 1.6$}\! & \!$131.1${\scriptsize $\pm 0.8$}\! & \!$\mathbf{59.3}${\scriptsize $\pm 1.8$}\! & \!$140.4${\scriptsize $\pm 0.9$}\! & \!$\mathbf{59.3}${\scriptsize $\pm 1.8$}\! & \!$140.4${\scriptsize $\pm 0.9$}\! & \!$\mathbf{59.3}${\scriptsize $\pm 1.8$}\! & \!$140.4${\scriptsize $\pm 0.9$}\! \\
        \thickhline
    \end{tabular}
\end{table*}

\subsection{Further Discussion}
\label{sec:analysis:discussion}
Comparing Corollary~\ref{cor:constraint_violation_bound} and Theorem~\ref{thm:optimality_gap_final}, the control parameter $V$ trades off constraint satisfaction against optimality. A smaller $V$ improves the former and worsens the latter. With $V=T^{\frac{1}{4}}$ and a fixed cache size $K$, the constraint violation vanishes at rate $\mathcal{O}(T^{-\frac34})$ (including the $\mathcal{O}(K/T)$ sampling-phase term) and the optimality gap converges to the floor $\mathcal{O}(\sqrt{h^*} + \hat{q}(\sqrt{K}) + D/\sqrt{K})$ at rate $\mathcal{O}(T^{-\sfrac14})$, as made precise in Corollary~\ref{cor:asymptotic_optimality}. Notably, the constraint violation vanishes regardless of $h^*$, by design of the virtual-queue update. In summary, \textit{Algorithm~\ref{alg:mainAlg} is asymptotically near-optimal relative to the reference of Definition~\ref{def:benchmark_class}}. It satisfies the constraint and has an additive optimality gap set by the resource-cost predictor quality and the input coverability, which is zero when the cost is perfectly predictable and the inputs are perfectly coverable. The optimal offline policy of Definition~\ref{def:benchmark_class} knows the entire input sequence and the exact future costs, whereas Algorithm~\ref{alg:mainAlg} requires no prior knowledge of the inputs, their statistics, or the cost function.

\rev{\textbf{Finite Horizons.} For $T \geq K_\mathrm{s}$, the number of sampling slots satisfies $M_T \leq K_\mathrm{s} + \min\{\lfloor (T - K_\mathrm{s})/\Delta \rfloor, 1 + \sqrt{2(T - K_\mathrm{s})}\}$, and their cost enters the bounds through $\frac{K(G_1 - G_0)}{T}$ in Corollary~\ref{cor:constraint_violation_bound} and through $E_T$. A short horizon thus requires a cache size $K$ whose warm-up cost $K_\mathrm{s} G_1$ is small compared with $T\overline{g}$ (see Appendix~\ref{appendix:short}).}

\section{Experiments}
\label{sec:experiments}

\subsection{Setup}
\label{subsec:experiment_setup}
We use the \mbox{Phi-3-mini} instruction-tuned model~\cite{abdin2024phi3technicalreporthighly} as a general-purpose LLM running on an edge server (Intel Core i9-10900X CPU, NVIDIA RTX 3090 GPU), and take the measured per-request energy as the resource cost. Input embeddings are computed with the paraphrase multilingual \mbox{MiniLM-L12-v2} model from Sentence-BERT~\cite{reimers-2019-sentence-bert,reimers-2020-multilingual-sentence-bert}. We evaluate on three exemplar tasks for \textit{expressive LLM applications}: \textit{WMT14} English-German translation~\cite{ott2019fairseq}, \textit{SAMSum} dialogue summarization~\cite{gliwa-etal-2019-samsum}, and \textit{Banking77} intent classification~\cite{Casanueva2020}, with \textit{BLEU-1}~\cite{papineni2002bleu}, \textit{ROUGE-1}~\cite{lin2004rouge}, and \textit{classification accuracy} as the respective quality metrics on the test splits, processing $T=1{,}500$ inputs for WMT14 and SAMSum and $T=3{,}000$ for Banking77. Since these benchmarks contain few naturally recurring near-duplicate queries, we construct the recurring similar-query workload that semantic caching targets by duplicating each item and, for WMT14 and SAMSum, adding a rephrased version. This construction is \emph{conservative} for our method, as exact duplicates benefit the exact-caching baseline most while only rephrased queries help similarity caching (results without the synthetic duplication are in Appendix~\ref{appendix:unmodified}).

We compare against three budget-matched baselines, \textit{similarity caching}~\cite{finamore2022accelerating,falchi2008metric,mazziane2022computing,chierichetti2009similarity,neglia2021similarity,salem2022ascent}, \textit{exact caching}~\cite{zhu2024towards,podlipnig2003survey}, and \textit{no caching}, each matched to the budget by querying the LLM with a budget-dependent probability, and, later, a fixed \textit{thresholding} policy~\cite{pandey2009nearest,bang2023gptcache,gill2024privacy,sabnis2022grades} and a budget-aware \textit{adaptive-threshold} heuristic. Unless stated otherwise, we run Algorithm~\ref{alg:mainAlg} with cache size $K=100$, control parameter $V=10^5$, and the two-segment cache of Section~\ref{sec:online_algorithm:steps:cache_update} with an LRU main segment. Each experiment uses $5$ random seeds, reported as mean $\pm$ standard deviation. Although we use energy as the resource, the method applies to any resource that is additive over time (e.g., processing time or monetary cost). Full details of the energy measurement, dataset construction, and all hyperparameters are given in Appendix~\ref{appendix:setup}. \rev{The constants of the analysis and results with the theory-prescribed parameters are given in Appendix~\ref{appendix:alignment}.}

\subsection{Results}

\textbf{Main Findings.}\label{sec:exp_main} Table~\ref{tab:main_results} shows the results across datasets and budgets. All methods approximately meet the budget, while our proposed method achieves better accuracy, especially when the budget is limited, by up to about $7$ percentage points (up to roughly $23\%$ relative) over the strongest fixed-rate similarity-caching baseline, and far more over exact and no caching, more than doubling the accuracy at the tightest budgets. This confirms that \textit{our method makes better use of the available energy}. At very high budgets, all methods perform similarly while using energy well below the budget (last row of Table~\ref{tab:main_results}).

\textbf{Cache Eviction Policies.}\label{sec:exp_cache_eviction} Table~\ref{tab:caching_policies} compares different cache eviction policies for our proposed method and the cache-enabled baselines. For each method, \textit{the performances when using different cache eviction policies are very similar}, consistent with the fact that the guarantees in Section~\ref{sec:analysis:optimality_gap} hold for any eviction policy applied to the main cache segment.

\begin{table}[t]
    \caption{Classification accuracy for different caching policies, on Banking77 with budget of $\overline{g}=100$~J}\vspace{-0.85\baselineskip}
    \centering
    \renewcommand{\arraystretch}{1.0}
    \begin{tabular}{c|c|c}
        \thickhline
        \textbf{Method} & \textbf{Cache eviction policy} & \textbf{Accuracy} (\%)  \\
        \thickhline
        \multirow{2}{*}{Proposed} & LRU  & \!$57.2${\scriptsize $\pm 1.3$}\! \\
        & LFU  & \!$57.3${\scriptsize $\pm 1.3$}\! \\
        \thickhline
        \multirow{2}{*}{Similarity cache} & LRU  & \!$51.4${\scriptsize $\pm 1.2$}\! \\
        & LFU  & \!$50.9${\scriptsize $\pm 1.8$}\! \\
        \thickhline
        \multirow{2}{*}{Exact cache} & LRU  & \!$43.3${\scriptsize $\pm 1.9$}\! \\
        & LFU  & \!$43.0${\scriptsize $\pm 1.8$}\! \\
        \thickhline
    \end{tabular}
    \label{tab:caching_policies}\vspace{-0.75\baselineskip}
    \vspace{-0.55\baselineskip}
\end{table}

\begin{figure}[t]
    \centering
    \includegraphics{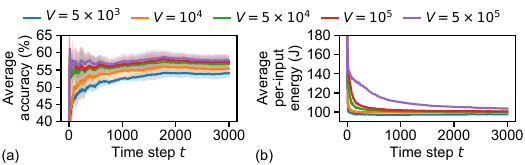}%
    \vspace{-12pt}
    \caption{Results of our proposed method with different control parameters $V$, on Banking77 dataset with time-averaged per-input energy budget of $\overline{g}=100$~J, showing (a) average accuracy until time step $t$ and (b) average per-input energy until time step $t$.}
    \label{fig:different_v}
    \vspace{-0.55\baselineskip}
\end{figure}

\textbf{Control Parameter $V$.}\label{sec:exp_control_param} As suggested by the theoretical analysis in Section~\ref{sec:analysis}, a larger $V$ reduces the input embedding distance, which leads to better inference accuracy, but may also cause larger violation in the resource constraint for a finite $T$. This is validated by Fig.~\ref{fig:different_v}, which confirms that \textit{$V$ controls the optimality and constraint satisfaction trade-off}. In practice, $V$ can be chosen based on how strict the energy budget requirement is, and all results in Table~\ref{tab:main_results} use the same $V$, which indicates that there is generally no need to fine tune $V$.

\begin{figure}[t]
    \centering
    \includegraphics{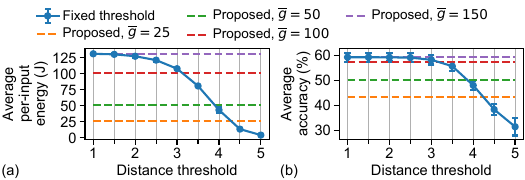}%
    \vspace{-12pt}
    \caption{Fixed distance threshold policy compared to the proposed method, on Banking77 dataset, showing (a) average per-input energy for a given distance threshold and (b) average accuracy for a given distance threshold. The blue curves show the mean results from the fixed threshold policy, with error bars showing the standard deviation. The dashed horizontal lines are mean values from the proposed method from Table~\ref{tab:main_results}, for different budgets $\overline{g}$ (in J).}
    \label{fig:different_distance_threshold}
    \vspace{-0.55\baselineskip}
\end{figure}

\textbf{Comparison with a Thresholding Policy on Embedding Distance.}\label{sec:exp_thresh} We compare %
to a decision policy based on a fixed distance threshold, which always queries the LLM when the embedding distance exceeds the given threshold and uses the cached output otherwise, as in existing works~\cite{pandey2009nearest,bang2023gptcache,gill2024privacy,sabnis2022grades}.
Fig.~\ref{fig:different_distance_threshold} shows that if one collects embedding-distance statistics over a long period and computes a threshold matching the energy budget (Fig.~\ref{fig:different_distance_threshold}a), the resulting accuracy is similar to our method's (Fig.~\ref{fig:different_distance_threshold}b). For example, a threshold of $3.8$ matches $\overline{g}=50$~J and gives about $50\%$ accuracy, which our method also attains at the same budget (green dashed lines).
The advantage of our method is that it \textit{does not} require any prior knowledge of energy or distance statistics, nor historical data, to guarantee budget satisfaction, whereas the thresholding policy needs such knowledge to tune the threshold. Thus \textit{our method performs closely to an optimally tuned threshold-based algorithm, without the prior knowledge that tuning would require}.

\begin{figure}[t]
    \centering
    \includegraphics{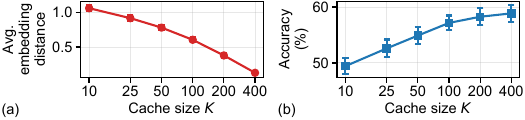}%
    \vspace{-12pt}
    \caption{Effect of the cache size $K$ on Banking77 with $\overline{g}=100$~J, showing (a) average embedding distance (the objective of \textbf{P1}, which the optimality gap bounds) and (b) inference accuracy. Both improve as $K$ grows, as predicted by Theorem~\ref{thm:optimality_gap_final}.}
    \label{fig:ksweep}
    \vspace{-0.55\baselineskip}
\end{figure}

\textbf{Effect of the Cache Size $K$.}\label{sec:exp_cache_size} Our optimality analysis predicts that the cache-mismatch term, and hence the optimality gap, decreases as the cache size $K$ grows (Theorem~\ref{thm:optimality_gap_final}, where the bound scales as $\mathcal{O}(\hat{q}(\sqrt{K}) + D/\sqrt{K})$). To validate this, we vary $K \in \{10, 25, 50, 100, 200, 400\}$ on Banking77 with $\overline{g} = 100$~J. Fig.~\ref{fig:ksweep} shows that, as $K$ increases, the average embedding distance, i.e., the objective of \textbf{P1} that the theory bounds, decreases monotonically and the inference accuracy correspondingly increases, all while the energy stays within the budget. The accuracy gains diminish beyond $K \approx 100$ to $200$ for this workload, indicating where enlarging the cache stops paying off. \textit{This confirms the $K$-dependence of the optimality gap as predicted by our theory.}

\textbf{Comparison with a Budget-Aware Adaptive Baseline.}\label{sec:exp_adaptive} The baselines above query at a fixed rate. We now compare against a stronger budget-aware heuristic that serves from the cache when the nearest-neighbor distance is below an \emph{adaptive} threshold and queries the LLM otherwise, where the threshold is raised or lowered online in proportion to the running budget surplus or deficit (an integral-control / token-bucket rule). It thereby targets the average budget without prior knowledge of the cost or distance statistics, but, unlike our method, it uses no virtual queue and provides no formal guarantee. Its full update rule and hyperparameters are given in Appendix~\ref{appendix:adaptive}. Table~\ref{tab:adaptive} reports the comparison. On the generative tasks our method attains higher accuracy at every binding budget, with the accuracy gap exceeding the standard deviation. On the easier Banking77 task, and at the highest budget of each dataset, the two methods are within about one standard deviation (at most $0.5$ percentage points) of each other. Thus, \textit{our method performs at least as well as a well-tuned budget-aware heuristic at every binding budget, while additionally providing the guarantees of Section~\ref{sec:analysis} and requiring no controller tuning}.

\begin{table}[t]
    \caption{Proposed method vs. the budget-aware adaptive-threshold baseline}
    \label{tab:adaptive}\vspace{-0.85\baselineskip}
    \centering
    \footnotesize
    \setlength{\tabcolsep}{2.5pt}
    \renewcommand{\arraystretch}{1.0}
    \begin{tabular}{c|c|c|c|c|c}
        \thickhline
        \multirow{2}{*}{\textbf{Data}} & \textbf{Budget} & \multicolumn{2}{c|}{\textbf{Proposed}} & \multicolumn{2}{c}{\textbf{Adaptive baseline}} \\
        \cline{3-6}
        & (J) & Acc.\ (\%) & En.\ (J) & Acc.\ (\%) & En.\ (J) \\
        \thickhline
        \multirow{4}{*}{\!\!WMT14\!\!} & $50$ & $\mathbf{23.3}${\scriptsize $\pm 0.6$} & $51.3${\scriptsize $\pm 0.1$} & $21.1${\scriptsize $\pm 0.5$} & $48.6${\scriptsize $\pm 1.9$} \\
        & $100$ & $\mathbf{29.7}${\scriptsize $\pm 0.5$} & $101.1${\scriptsize $\pm 0.1$} & $27.0${\scriptsize $\pm 0.5$} & $100.7${\scriptsize $\pm 3.9$} \\
        & $200$ & $\mathbf{38.9}${\scriptsize $\pm 0.5$} & $200.6${\scriptsize $\pm 0.2$} & $36.7${\scriptsize $\pm 0.9$} & $199.5${\scriptsize $\pm 6.4$} \\
        & $300$ & $44.9${\scriptsize $\pm 0.7$} & $288.5${\scriptsize $\pm 2.2$} & $\mathbf{45.3}${\scriptsize $\pm 0.7$} & $301.3${\scriptsize $\pm 2.5$} \\
        \thickhline
        \multirow{4}{*}{\!\!SAMSum\!\!} & $50$ & $\mathbf{22.1}${\scriptsize $\pm 0.4$} & $50.9${\scriptsize $\pm 0.1$} & $20.7${\scriptsize $\pm 0.2$} & $53.3${\scriptsize $\pm 1.1$} \\
        & $100$ & $\mathbf{26.6}${\scriptsize $\pm 0.1$} & $100.7${\scriptsize $\pm 0.1$} & $24.8${\scriptsize $\pm 0.7$} & $101.5${\scriptsize $\pm 1.6$} \\
        & $200$ & $\mathbf{34.0}${\scriptsize $\pm 0.2$} & $200.4${\scriptsize $\pm 0.1$} & $33.1${\scriptsize $\pm 0.5$} & $201.8${\scriptsize $\pm 1.5$} \\
        & $300$ & $38.4${\scriptsize $\pm 0.2$} & $278.1${\scriptsize $\pm 4.5$} & $\mathbf{38.8}${\scriptsize $\pm 0.3$} & $286.6${\scriptsize $\pm 3.0$} \\
        \thickhline
        \multirow{4}{*}{\!\!Bank.77\!\!} & $25$ & $\mathbf{42.4}${\scriptsize $\pm 1.4$} & $25.9${\scriptsize $\pm 0.1$} & $42.1${\scriptsize $\pm 1.2$} & $24.5${\scriptsize $\pm 0.6$} \\
        & $50$ & $\mathbf{48.5}${\scriptsize $\pm 1.3$} & $50.9${\scriptsize $\pm 0.1$} & $48.0${\scriptsize $\pm 2.0$} & $49.0${\scriptsize $\pm 1.5$} \\
        & $100$ & $\mathbf{57.2}${\scriptsize $\pm 1.3$} & $100.7${\scriptsize $\pm 0.1$} & $56.7${\scriptsize $\pm 1.7$} & $99.6${\scriptsize $\pm 1.3$} \\
        & $150$ & $59.2${\scriptsize $\pm 1.6$} & $131.1${\scriptsize $\pm 0.8$} & $\mathbf{59.3}${\scriptsize $\pm 1.6$} & $131.5${\scriptsize $\pm 1.4$} \\
        \thickhline
    \end{tabular}
    \vspace{-0.55\baselineskip}
\end{table}

\rev{\textbf{Systematic Variation of the Arrival Pattern.}\label{sec:exp_patterns} We evaluate the effect of the arrival pattern on Banking77 (see Appendix~\ref{appendix:patterns}). The varied parameters are the share $\phi$ and the length $L$ of single-topic bursts, the Zipf exponent $s$ of the topic popularity, and the drift strength $\delta$. The shuffled control takes the default values $\phi=\delta=0$, $L=16$, and $s=0$, where $s=0$ is the uniform topic popularity of Banking77. The accuracy, the objective of \textbf{P1}, and the average distance $f(\mathbf{p}_t, \mathcal{C}_t)$ to the cache are reported in Table~\ref{tab:patterns}. The table also contains the gap to an offline reference policy, whose objective upper-bounds $y_T^*$. \emph{We find that bursts and popularity skew decrease the objective of our method. The gap of our method to this offline policy then exceeds that under the control by at most about a standard deviation. Drift, which violates Assumption~\ref{assumption:random_order}, increases the gap. At the same budget, our method attains the highest accuracy for a weak drift with $\delta=0.1$, and the adaptive baseline attains a higher accuracy for $\delta \geq 0.2$.} The lower accuracy under drift results from the sample segment, which keeps stale warm-up inputs when $\Delta > T$. A sample segment that is refreshed over time can avoid stale inputs. The analysis of such a segment needs a model of non-stationary arrivals in place of Assumption~\ref{assumption:random_order} and is left for future work.}

\begin{table}[t]
    \caption{\rev{Results under different arrival patterns on Banking77 ($\overline{g}=50$~J), showing mean $\pm$ standard deviation}}
    \label{tab:patterns}\vspace{-0.85\baselineskip}
    \centering
    \footnotesize
    \setlength{\tabcolsep}{1.5pt}
    \renewcommand{\arraystretch}{1.0}
    \begin{tabular}{l|c|c|c|c|c}
        \thickhline
        \multirow{2}{*}{\textbf{Pattern}} & \multicolumn{2}{c|}{\textbf{Accuracy} (\%)} & \multicolumn{3}{c}{\textbf{Proposed}} \\
        \cline{2-6}
         & Proposed & Adaptive & Objective & \!Cache dist.\! & Gap \\
        \thickhline
        Shuffled & $\mathbf{48.4}${\scriptsize $\pm 1.9$} & $47.7${\scriptsize $\pm 1.7$} & $1.87${\scriptsize $\pm 0.04$} & $3.44${\scriptsize $\pm 0.03$} & $0.67${\scriptsize $\pm 0.04$} \\
        \hline
        $\phi=0.5$ & $\mathbf{52.8}${\scriptsize $\pm 1.9$} & $51.9${\scriptsize $\pm 3.2$} & $1.60${\scriptsize $\pm 0.04$} & $3.11${\scriptsize $\pm 0.03$} & $0.69${\scriptsize $\pm 0.04$} \\
        $\phi=1$ & $\mathbf{56.3}${\scriptsize $\pm 1.6$} & $53.9${\scriptsize $\pm 2.3$} & $1.25${\scriptsize $\pm 0.03$} & $2.70${\scriptsize $\pm 0.03$} & $0.53${\scriptsize $\pm 0.04$} \\
        $\phi=0.5$, $L=32$ & $\mathbf{53.7}${\scriptsize $\pm 2.2$} & $51.3${\scriptsize $\pm 2.6$} & $1.47${\scriptsize $\pm 0.10$} & $2.94${\scriptsize $\pm 0.13$} & $0.72${\scriptsize $\pm 0.10$} \\
        \hline
        $s=1$ & $\mathbf{55.3}${\scriptsize $\pm 8.7$} & $53.9${\scriptsize $\pm 9.3$} & $1.29${\scriptsize $\pm 0.11$} & $2.73${\scriptsize $\pm 0.07$} & $0.77${\scriptsize $\pm 0.11$} \\
        $s=1$, $\phi=0.5$ & $\mathbf{56.7}${\scriptsize $\pm 8.8$} & $56.0${\scriptsize $\pm 8.6$} & $1.04${\scriptsize $\pm 0.18$} & $2.41${\scriptsize $\pm 0.13$} & $0.85${\scriptsize $\pm 0.18$} \\
        \hline
        $\delta=0.1$ & $\mathbf{48.5}${\scriptsize $\pm 2.1$} & $48.1${\scriptsize $\pm 1.4$} & $1.89${\scriptsize $\pm 0.04$} & $3.47${\scriptsize $\pm 0.02$} & $0.68${\scriptsize $\pm 0.04$} \\
        $\delta=0.5$ & $48.5${\scriptsize $\pm 2.1$} & $\mathbf{51.8}${\scriptsize $\pm 2.0$} & $1.85${\scriptsize $\pm 0.05$} & $3.42${\scriptsize $\pm 0.04$} & $0.86${\scriptsize $\pm 0.05$} \\
        $\delta=1$ & $57.2${\scriptsize $\pm 1.6$} & $\mathbf{58.2}${\scriptsize $\pm 1.6$} & $1.26${\scriptsize $\pm 0.05$} & $2.67${\scriptsize $\pm 0.07$} & $0.97${\scriptsize $\pm 0.05$} \\
        \thickhline
    \end{tabular}
    \vspace{-0.55\baselineskip}
\end{table}

\begin{figure}[t]
    \centering
    \includegraphics{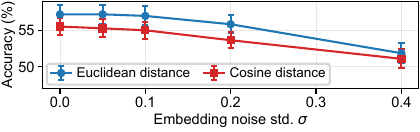}%
    \vspace{-12pt}
    \caption{Robustness of the proposed method on Banking77 ($\overline{g}=100$~J), showing inference accuracy under increasing Gaussian embedding noise of standard deviation $\sigma$, for both the Euclidean ($\ell^2$) and cosine distance. Error bars denote the standard deviation over $5$ seeds.}
    \label{fig:ablation}
    \vspace{-0.55\baselineskip}
\end{figure}

\textbf{Robustness to the Distance Metric and Embedding Noise.}\label{sec:exp_robustness} We check robustness of the similarity computation (Banking77, $\overline{g}=100$~J). Figure~\ref{fig:ablation} reports the results for both the $\ell^2$ (Euclidean) and cosine distance under increasing embedding noise. The Euclidean default yields consistently higher accuracy than cosine distance, and injecting i.i.d.\ Gaussian noise with standard deviation $\sigma$ into every embedding degrades accuracy only slightly for both metrics. Thus, \textit{our method is effective with either distance metric, with the default Euclidean distance performing best. It also tolerates substantial embedding noise}.

\section{Practical Considerations}
\label{sec:practical}

\textbf{Storage Cost.}\label{sec:storage} Our method trades a small amount of storage for large compute and energy savings. The cache holds at most $K$ entries. Each entry is an embedding ($d = 384$ floats, about $1.5$~KB) with the LLM output (a few KB). For $K = 100$, the footprint is much below $1$~MB, which is about four orders of magnitude smaller than $7.6$~GB of \mbox{Phi-3-mini} weights. Storage scales linearly in $K$ and is negligible relative to the model. If storage is constrained, $K$ can be set from the storage limit, and the framework can also be extended to a per-item storage budget via a second virtual queue similar to $Q_t$.

\textbf{Cache Freshness and Self-Update.}\label{sec:freshness} The cache is kept fresh by the following mechanisms. First, the sample segment's growing-gap schedule guarantees that every sample-segment item that is not sampled again is eventually evicted and replaced by a newly sampled one (Section~\ref{sec:online_algorithm:steps:cache_update}), while the main segment's LRU/LFU eviction continually turns over entries that are no longer hit, so the cache tracks distribution drift. Second, the control rule is self-correcting, since a small $Q_t$ (under budget) makes the rule \eqref{eq:obj_online_solution} more likely to query the LLM, refreshing content during budget slack. If output quality can be monitored (e.g., via user feedback or a lightweight verifier), a stale entry can be invalidated and re-queried. Such re-queries are additional forced queries, so the budget guarantee extends to them only if they are as infrequent as the sampling slots.

\textbf{Computational and Memory Overhead.}\label{sec:overhead} Beyond the LLM call, the per-request overhead is an embedding computation and a nearest-neighbor search over at most $K$ vectors. Table~\ref{tab:energy_time_comparison} shows that computing an embedding costs several orders of magnitude less energy and time than an LLM inference. The search is $\mathcal{O}(Kd)$ per request (can be accelerated with approximate vector indexes for large $K$), and the remaining state ($Q_t$ and $(a_t, b_t)$) is negligible. Hence, every avoided LLM call also reduces inference latency.

\rev{\textbf{Edge Deployment Categories.}\label{sec:edge_categories} Our method only requires a resource that is additive over requests and bounded. The method thus applies to deployments ranging from user devices and on-premise servers to network-operator servers and edge-cloud setups, which differ in the meaning of $g$ and $\overline{g}$. Scaling all costs and $\overline{g}$ by $c > 0$ and $V$ by $c^2$ leaves every decision unchanged. Our results therefore carry over to other hardware if $\overline{g}$ is set relative to the mean query cost (see Appendix~\ref{appendix:edge}).}

\textbf{Deployment Considerations.}\label{sec:deployment} Our experiments already run on edge-server hardware (Section~\ref{sec:experiments}). In a concurrent deployment, the decision \eqref{eq:obj_online_solution} is a constant-time computation with the shared state ($\mathcal{C}_t$, $Q_t$, and the cost-model parameters), so that requests can be served in parallel with lightweight synchronization. The cache can be local or shared through a common vector store (e.g., a Redis-backed semantic cache) across servers, where the budget is enforced per server with a local queue. Consistency then becomes standard cache-coherence handling. Output staleness is resolved by the sample segment's eventual-eviction guarantee and the main segment's LRU/LFU turnover, and the staleness of any entry can be bounded with a time-to-live. Finally, since the cache stores embeddings and outputs reused across requests, privacy-sensitive deployments should limit to caches per user or tenant and may store only protected representations, which is compatible with our algorithm.

\section{Conclusion}
\label{sec:conclusion}

We have studied the problem of optimizing LLM inference in resource-constrained environments. Our problem has some unique challenges that make standard results of Lyapunov optimization not readily applicable, including that the LLM inference cost is unknown before the inference request is completed and that the effect of caching decisions is coupled across multiple time steps. Addressing these challenges, we have proposed a new online decision making algorithm, which is inspired by the Lyapunov optimization framework but extends beyond the known results. Our theoretical analysis leveraging a unique structure of our problem provides new insights on the trade-off between inference accuracy and resource consumption in this challenging problem setup.
Extensive experiments using real datasets, model, and hardware have confirmed our algorithm's effectiveness in improving the inference accuracy while conforming to the resource cost budget.
Future work can consider extending our control algorithm to support other caching mechanisms for LLMs, such as KV cache.
More broadly, our resource-constrained similarity caching is complementary to other techniques for efficient edge LLM inference. One can add it to retrieval-augmented generation and pair it with model compression where a small on-device model can handle cache misses.
Our novel analytical methodology can be adapted to other stochastic optimization problems that involve a prediction step as well.

\bibliographystyle{IEEEtran}
\bibliography{refs.bib}

\clearpage
\flushbottom
\setcounter{dbltopnumber}{2}
\renewcommand{\dbltopfraction}{0.95}
\twocolumn[{\centering\sffamily\Huge Appendices\par\vspace{2em}}]

\appendices
\makeatletter
\@addtoreset{equation}{section}
\@addtoreset{table}{section}
\@addtoreset{figure}{section}
\@addtoreset{theorem}{section}
\@addtoreset{lemma}{section}
\@addtoreset{corollary}{section}
\@addtoreset{remark}{section}
\makeatother
\renewcommand{\theequation}{\thesection.\arabic{equation}}
\renewcommand{\thetable}{\thesection.\arabic{table}}
\renewcommand{\thefigure}{\thesection.\arabic{figure}}
\renewcommand{\thetheorem}{\thesection.\arabic{theorem}}
\renewcommand{\thelemma}{\thesection.\arabic{lemma}}
\renewcommand{\thecorollary}{\thesection.\arabic{corollary}}
\renewcommand{\theremark}{\thesection.\arabic{remark}}

\section{Main Notations}
\label{appendix:notations}

For convenience, the main notations used throughout the paper and the proofs below are summarized in Table~\ref{tab:notation}.

\begin{table}[H]
    \caption{Summary of main notation.}
    \label{tab:notation}
    \centering
    \footnotesize
    \begin{tabular}{@{}c @{\quad} p{0.7\columnwidth}@{}}
        \hline
        \textbf{Symbol} & \textbf{Meaning} \\
        \hline
        \multicolumn{2}{@{}l}{\textit{Inputs and system}}\\
        $t$,\, $T$ & Time slot index and time horizon \\
        $d$ & Embedding dimension, i.e., the dimension of $\mathbf{p}_t$ \\
        $\mathbf{p}_t$ & Input embedding at slot $t$, $\mathbf{p}_t \in \mathbb{R}^d$ \\
        $\ell_t$ & Input length at slot $t$ \\
        $g(\ell_t)$ & True resource cost of an LLM query at slot $t$ \\
        $\overline{g}$ & Time-averaged resource budget \\
        $f(\mathbf{p}_t, \mathcal{C}_t)$ & Per-slot objective, i.e., the nearest-neighbor embedding distance from $\mathbf{p}_t$ to the cache \\
        $\mathcal{A}$ & Input multiset of the random-order model (Assumption~\ref{assumption:random_order}) \\
        \hline
        \multicolumn{2}{@{}l}{\textit{Algorithm and cache}}\\
        $\Identity_t$ & Query decision at slot $t$ ($1=$ query the LLM) \\
        $e_t$ & Eviction decision at slot $t$ \\
        $\mathcal{C}_t$ & Cache content at slot $t$ \\
        $\mathcal{C}_t^*$ & Reference (offline) cache trajectory \\
        $K$ & Cache size \\
        $K_\mathrm{s}$ & Sample-segment capacity, $K_\mathrm{s} = \lceil K/2 \rceil$ \\
        $\mathcal{T}_\mathrm{s}$ & Set of sampling slots for forced queries in \eqref{eq:sampling_schedule} \\
        $M_T$ & Number of sampling slots up to $T$ ($M_T = \mathcal{O}(\sqrt{T})$ for the concrete schedule) \\
        \hline
        \multicolumn{2}{@{}l}{\textit{Virtual queue and control}}\\
        $Q_t$ & Virtual queue of accumulated constraint violation \\
        $V$ & Control parameter balancing optimality and constraint satisfaction \\
        $L(Q_t)$,\, $\Delta_t$ & Lyapunov function $\tfrac{1}{2}Q_t^2$ and its drift \\
        \hline
        \multicolumn{2}{@{}l}{\textit{Cost estimation (Assumption~\ref{assumption:cost_model})}}\\
        $a_t$,\, $b_t$ & Slope and intercept of the linear cost model at slot $t$ \\
        $a^\circ$,\, $b^\circ$ & True cost-model parameters \\
        $\hat{g}(\ell_t, a_t, b_t)$ & Estimated resource cost \\
        $\mathbf{x}_t$,\, $\boldsymbol{\theta}$ & Feature vector $[\ell_t, 1]^{\rm T}$ and parameters $[a, b]^{\rm T}$ \\
        $\epsilon_t$ & Martingale-difference cost measurement noise \\
        $h^*$ & Optimal (irreducible) expected squared estimation error \\
        $\Omega$ & Convex projection set for $(a, b)$ \\
        $\eta_t$ & Gradient-descent step size \\
        $\lambda$ & Persistent-excitation constant \\
        $\psi(t)$ & Number of LLM queries (i.e., updates) up to $t$ \\
        \hline
        \multicolumn{2}{@{}l}{\textit{Optimality gap analysis}}\\
        $W$ & Frame length of the offline reference \\
        $\Pi_W$ & Class of offline reference policies (Definition~\ref{def:benchmark_class}) \\
        $y_W^*$ & Optimal offline objective value \\
        $\hat{q}(K')$ & Empirical quantization error \eqref{eq:quantization_error} with $K'$ reference points \\
        $K'$ & Analysis-only resolution parameter \\
        \hline
        \multicolumn{2}{@{}l}{\textit{Bounding constants (Assumption~\ref{assumption:bounded_quantities})}}\\
        $\ell_\mathrm{max}$,\, $D$ & Maximum input length and maximum per-slot objective \\
        $G_0$,\, $G_1$ & Minimum and maximum resource cost \\
        $\Phi$,\, $\Theta$ & $\Phi = VD/G_0 + G_1$ and $\Theta = \Phi + K(G_1 - G_0)$ \\
        $B$ & $2M_T + \lceil M_T(G_1 - G_0)/\overline{g} \rceil$ \\
        $\gamma$ & $\lceil VD/(G_0\overline{g}) + G_1/\overline{g} \rceil$ \\
        \hline
    \end{tabular}
\end{table}

\section{Details of the Sampling Schedule and Cache Update}
\label{appendix:schedule_details}
This appendix completes the description of the two-segment cache update in Section~\ref{sec:online_algorithm:steps:cache_update}. Algorithm~\ref{alg:mainAlg} generates the sampling schedule \eqref{eq:sampling_schedule} online with a running pointer $s$ to the next sampling slot. The pointer is initialized to $K_\mathrm{s} + \Delta$ (Line~\ref{alg:mainAlg:line_schedule_init}) and, each time a sampling slot $t = s$ occurs, is advanced by the increasing gap $\delta = \Delta, \Delta+1, \Delta+2, \ldots$ (Line~\ref{alg:mainAlg:line_schedule_advance}).

At every sampling slot $t \in \mathcal{T}_\mathrm{s}$ with $f(\mathbf{p}_t, \mathcal{C}_t) > 0$, the LLM is queried ($\Identity_t = 1$ in Line~\ref{alg:mainAlg:line_warmup}) and the new item is inserted into the sample segment. Once the segment is full, its oldest item is removed (first-in-first-out) and is either moved into the main segment (if the main segment has room) or evicted from the cache, with $e_t$ chosen accordingly in \eqref{eq:cache_dynamics}. At every sampling slot with $f(\mathbf{p}_t, \mathcal{C}_t) = 0$, the matching cached item becomes the newest sample-segment item (Line~\ref{alg:mainAlg:line_relabel}) in two possible ways. If the matching item is already in the sample segment, it is marked as the newest sample. If it is in the main segment, it enters the sample segment as the newest sample, and if the sample segment then exceeds its capacity, its oldest item moves to the main segment. In both cases the cache content is unchanged, which is consistent with $\Identity_t = 0$ and \eqref{eq:cache_dynamics}. Past the warm-up, the sample segment therefore contains the embeddings of the inputs observed at the $K_\mathrm{s}$ most recent sampling slots in both cases, which is the invariant used in the analysis. The warm-up also fills the cache quickly at the start, and it is consistent with the decision rule \eqref{eq:obj_online_solution}, which would in any case query the LLM when $\mathcal{C}_t = \emptyset$, since $f(\mathbf{p}_t, \emptyset) = \infty$.

\section{Proofs of the Theorems and Lemmas}
\label{appendix:proofs}
This appendix contains the full proofs of all theorems, lemmas, and corollaries, together with the formal statement of the impossibility result.

\subsection{Proof of Theorem~\ref{thm:bounded_queue_length}}
\label{appendix:proof_thm:bounded_queue_length}
We first collect four elementary facts about the queue dynamics \eqref{eq:queue_update}. Each fact holds for every slot $t$ on every input sequence. Throughout, note that slot $1$ is a forced sampling slot (since $K_\mathrm{s} \geq 1$ and $f(\mathbf{p}_1, \emptyset) = \infty > 0$) that inserts $\mathbf{p}_1$. In addition, \eqref{eq:cache_dynamics} never removes an item without inserting an item, so $\mathcal{C}_t \neq \emptyset$ and hence $f(\mathbf{p}_t, \mathcal{C}_t) \leq D$ (Assumption~\ref{assumption:bounded_quantities}) at every slot $t \geq 2$, which includes every slot whose decision is computed from \eqref{eq:obj_online_solution}.

\emph{Fact 1 (changes of the queue).} If $\Identity_t = 0$, then $Q_{t+1} = \max\{0, Q_t - \overline{g}\} \leq Q_t$, i.e., the queue decreases by exactly $\min\{Q_t, \overline{g}\}$. If $\Identity_t = 1$, then $Q_{t+1} = \max\{0,\, Q_t + g(\ell_t) - \overline{g}\} \leq \max\{0,\, Q_t + G_1 - G_0\} = Q_t + G_1 - G_0$, where the inequality uses $g(\ell_t) \leq G_1$ and $\overline{g} \geq G_0$ from Assumption~\ref{assumption:bounded_quantities}, and the last equality uses $Q_t \geq 0$ and $G_1 \geq G_0$. Hence the queue can increase only in a slot with $\Identity_t = 1$, and each increase is at most $G_1 - G_0$.

\emph{Fact 2 (a rule-based query starts from a low queue).} Suppose that the decision at slot $t$ is computed from \eqref{eq:obj_online_solution} and $\Identity_t = 1$. Then $V f(\mathbf{p}_t, \mathcal{C}_t) > Q_t\, \hat{g}(\ell_t, a_t, b_t) \geq Q_t G_0$, where the second inequality uses $\hat{g}(\ell_t, a_t, b_t) \geq G_0$ from Assumption~\ref{assumption:bounded_quantities}. Together with $f(\mathbf{p}_t, \mathcal{C}_t) \leq D$, this gives $Q_t < \frac{VD}{G_0}$, and then Fact~1 gives $Q_{t+1} < \frac{VD}{G_0} + G_1 - G_0 < \frac{VD}{G_0} + G_1 = \Phi$.

\emph{Fact 3 (a high queue forces $\Identity_t = 0$ at rule-based slots).} Suppose that the decision at slot $t$ is computed from \eqref{eq:obj_online_solution} and $Q_t > \Phi$. Since $\Phi \geq \frac{VD}{G_0}$, we get $Q_t\, \hat{g}(\ell_t, a_t, b_t) \geq Q_t G_0 > \Phi G_0 \geq VD \geq V f(\mathbf{p}_t, \mathcal{C}_t)$, so the first case of \eqref{eq:obj_online_solution} applies and $\Identity_t = 0$. Moreover, $Q_t > \Phi \geq G_1 \geq \overline{g}$, so the maximum in \eqref{eq:queue_update} is not binding and $Q_{t+1} = Q_t - \overline{g}$ exactly.

\emph{Fact 4 (only sampling slots force a query).} By Algorithm~\ref{alg:mainAlg}, $\Identity_t = 1$ is forced (Line~\ref{alg:mainAlg:line_warmup}) only at sampling slots $t \in \mathcal{T}_\mathrm{s}$ with $f(\mathbf{p}_t, \mathcal{C}_t) > 0$. At every other slot, including a sampling slot with $f(\mathbf{p}_t, \mathcal{C}_t) = 0$, the decision is computed from \eqref{eq:obj_online_solution}, and in the case $f(\mathbf{p}_t, \mathcal{C}_t) = 0$ the rule returns $\Identity_t = 0$, because its first case $V \cdot 0 \leq Q_t\, \hat{g}(\ell_t, a_t, b_t)$ always holds.

Define the excess potential $\phi_t := \max\{0, Q_t - \Phi\}$. Facts 1 to 4 imply the following behavior of $\phi_t$.

\emph{Step 1 ($\phi$ increases only at forced sampling slots and is non-increasing otherwise).} At a slot whose decision comes from \eqref{eq:obj_online_solution}, either $\Identity_t = 0$, and then $Q_{t+1} \leq Q_t$ gives $\phi_{t+1} \leq \phi_t$, or $\Identity_t = 1$, and then $Q_{t+1} < \Phi$ by Fact~2 gives $\phi_{t+1} = 0$. At a forced sampling slot, $\phi_{t+1} \leq \phi_t + (G_1 - G_0)$ by Fact~1. In addition, if $\phi_t > 0$ (i.e., $Q_t > \Phi$) and slot $t$ is not a forced sampling slot, then Fact~3 gives $Q_{t+1} = Q_t - \overline{g}$, i.e., $\phi_{t+1} = \max\{0, \phi_t - \overline{g}\}$.

\emph{Step 2 (warm-up).} Consider the warm-up slots $t \in \{1, \ldots, K_\mathrm{s}\}$. By Fact~4, every query in the warm-up is a forced query, so the queue increases at most $K_\mathrm{s}$ times, each time by at most $G_1 - G_0$ (Fact~1). Starting from $Q_1 = 0$, this gives $Q_t \leq K_\mathrm{s}(G_1 - G_0)$ for all $t \leq K_\mathrm{s} + 1$, and hence
\begin{align}
    \phi_t \leq \max\{0,\, K_\mathrm{s}(G_1 - G_0) - \Phi\}, \quad \forall t \leq K_\mathrm{s} + 1.
    \label{eq:proof_thm1_warmup}
\end{align}

If $G_1 = G_0$, every increase of the queue is $0$ (Fact~1), so $Q_t = 0$ for all $t$ and both claims hold trivially. We therefore assume that $G_1 > G_0$ in the rest of the proof, which gives $\Delta \geq 1$.

\emph{Step 3 (the potential is zero at every scheduled sampling slot).} We show by induction that $\phi_{\tau_j} = 0$ for every post-warm-up sampling slot $\tau_j$. For the base case $j = 1$, recall that $\tau_1 = K_\mathrm{s} + \Delta$, so the slots $K_\mathrm{s}+1, \ldots, \tau_1 - 1$ are $\Delta - 1$ slots that contain no sampling slot. By Step~1, over these slots $\phi$ cannot increase, and it decreases by $\overline{g}$ in each slot in which it is at least $\overline{g}$. Hence, using \eqref{eq:proof_thm1_warmup},
\begin{align*}
    \phi_{\tau_1} \leq \max\{0,\, K_\mathrm{s}(G_1 - G_0) - \Phi - (\Delta - 1)\overline{g}\}.
\end{align*}
By the definition $\Delta = \lceil K_\mathrm{s}(G_1 - G_0)/\overline{g}\rceil$, we have $\Delta \overline{g} \geq K_\mathrm{s}(G_1 - G_0)$, and $\Phi \geq G_1 \geq \overline{g}$, so
\begin{align*}
    K_\mathrm{s}(G_1 \!-\! G_0) - \Phi - (\Delta \!-\! 1)\overline{g} &\leq \Delta\overline{g} - \Phi - (\Delta \!-\! 1)\overline{g} \\
    &= \overline{g} - \Phi \leq 0,
\end{align*}
which gives $\phi_{\tau_1} = 0$. For the induction step, assume that $\phi_{\tau_j} = 0$. At slot $\tau_j$, either a forced query occurs and Step~1 gives $\phi_{\tau_j+1} \leq \phi_{\tau_j} + (G_1 - G_0) = G_1 - G_0$, or the decision is computed from \eqref{eq:obj_online_solution} (Fact~4) and Step~1 gives $\phi_{\tau_j+1} = 0$. In both cases $\phi_{\tau_j+1} \leq G_1 - G_0$. The next sampling slot is $\tau_{j+1} = \tau_j + \Delta + j$, so there are $\Delta + j - 1 \geq \Delta$ slots strictly between them, over which $\phi$ cannot increase and decreases by $\overline{g}$ per slot while it is at least $\overline{g}$. Since $\Delta\overline{g} \geq K_\mathrm{s}(G_1 - G_0) \geq G_1 - G_0$ (using $K_\mathrm{s} \geq 1$), the potential reaches $0$ before $\tau_{j+1}$, i.e., $\phi_{\tau_{j+1}} \leq \max\{0,\, (G_1 - G_0) - \Delta\overline{g}\} = 0$, which completes the induction.

\emph{Step 4 (conclusion of claim~1).} By Step~2, $\phi_t \leq K_\mathrm{s}(G_1 - G_0)$ during the warm-up. Between the warm-up and $\tau_1$ there is no sampling slot, so by Step~1 the potential cannot increase, and $\phi_t \leq \phi_{K_\mathrm{s}+1} \leq K_\mathrm{s}(G_1 - G_0)$ for all $K_\mathrm{s}+1 \leq t \leq \tau_1$. After the warm-up, by Step~3, the potential is $0$ at every scheduled sampling slot, increases to at most $G_1 - G_0$ right after it, and is non-increasing until the next sampling slot, so $\phi_t \leq G_1 - G_0 \leq K_\mathrm{s}(G_1 - G_0)$ there. Hence, for all $t$,
\begin{align*}
    Q_t \leq \Phi + K_\mathrm{s}(G_1 - G_0) \leq \Phi + K(G_1 - G_0) = \Theta,
\end{align*}
using $K_\mathrm{s} = \lceil K/2 \rceil \leq K$, which is claim~1).

\emph{Step 5 (claim~2 by counting the elevated slots).} A slot $t$ is \emph{elevated} if $Q_t > \Phi$, i.e., $\phi_t > 0$. By Step~1, the potential $\phi$ increases only at the at most $M_T$ sampling slots up to time $T$, and by at most $G_1 - G_0$ at each such slot, so its total increase over the horizon is at most $M_T(G_1 - G_0)$. The elevated slots $t \leq T$ are of three types, namely 1)~sampling slots, 2)~non-sampling slots with $\phi_t \geq \overline{g}$, and 3)~non-sampling slots with $0 < \phi_t < \overline{g}$. There are at most $M_T$ slots of type~1). By Step~1, the potential decreases by exactly $\overline{g}$ during a slot of type~2), and, since $\phi_1 = 0$ and $\phi_t \geq 0$ for all $t$, the total decrease cannot exceed the total increase $M_T(G_1 - G_0)$, so there are at most $\lceil M_T(G_1 - G_0)/\overline{g}\rceil$ such slots. For a slot $t$ of type~3), Step~1 gives $\phi_{t+1} = 0$, so slot $t$ is the last slot of a \emph{maximal elevated period}, i.e., a maximal run of consecutive elevated slots. Hence each period contains at most a single slot of type~3). The first slot $t'$ of each period satisfies $\phi_{t'} > 0$ and $\phi_{t'-1} = 0$ (note that $\phi_1 = 0$ since $Q_1 = 0$), so by Step~1 the potential increased during slot $t' - 1$, which must be a forced sampling slot. Distinct periods correspond to distinct sampling slots in this way, so there are at most $M_T$ periods and hence at most $M_T$ slots of type~3). Summing the three bounds,
\begin{align*}
    \left|\{t \leq T: Q_t > \Phi\}\right| \leq 2M_T + \left\lceil \frac{M_T(G_1 - G_0)}{\overline{g}} \right\rceil = B,
\end{align*}
which is claim~2).
\qed

\subsection{Proof of Corollary~\ref{cor:constraint_violation_bound}}
\label{appendix:proof_cor:constraint_violation_bound}
From \eqref{eq:queue_update}, dropping the maximum with $0$ gives, for all $t$,
\begin{align*}
    Q_{t+1} = \max\{0,\, Q_t + \Identity_t g(\ell_t) - \overline{g}\} \geq Q_t + \Identity_t g(\ell_t) - \overline{g}.
\end{align*}
Rearranging yields $\Identity_t g(\ell_t) \leq \overline{g} + Q_{t+1} - Q_t$. Summing this inequality over $t \in \{1, \ldots, T\}$ telescopes the queue terms:
\begin{align*}
    \sum_{t=1}^T \Identity_t g(\ell_t) \leq T\overline{g} + Q_{T+1} - Q_1 = T\overline{g} + Q_{T+1},
\end{align*}
using $Q_1 = 0$. Taking the total expectation and dividing both sides by $T$ gives the first inequality of the corollary. The second inequality follows by substituting $Q_{T+1} \leq \Theta = \frac{VD}{G_0} + G_1 + K(G_1 - G_0)$, which holds on every sample path by Theorem~\ref{thm:bounded_queue_length} and hence also in expectation.
\qed

\subsection{An Auxiliary Lemma for the Cost-Estimation Bound}
\label{appendix:proof_lemma:non_update_interval}
The following deterministic lemma, which is used in the proof of Lemma~\ref{lemma:bound_cost_estimation_error}, relates the slots where the cost-estimation error matters to the number of updates $\psi(t)$.
\begin{lemma}
\label{lemma:non_update_interval}
Let $\gamma := \left\lceil\frac{VD}{G_0 \overline{g}} + \frac{G_1}{\overline{g}}\right\rceil = \left\lceil\frac{\Phi}{\overline{g}}\right\rceil$, and let $z_k$ denote the number of slots $t$ with $\psi(t) = k$ and $Q_t > \Phi$. For every input sequence and every $k \geq 1$, the number of slots $t$ with $\psi(t) = k$ and $0 < Q_t \leq \Phi$ is at most $\gamma + 1$. Hence, the total number of slots with $Q_t > 0$ and $\psi(t) = k$ is at most $\gamma + 1 + z_k$, where, under Assumption~\ref{assumption:bounded_quantities}, $\sum_k z_k \leq B$ by Theorem~\ref{thm:bounded_queue_length}.
\end{lemma}
\begin{proof}
Let $u_k$ denote the $k$-th update slot, i.e., the $k$-th slot with $\Identity_t = 1$. The slots $t$ with $\psi(t) = k$ form the interval $\{u_k, u_k + 1, \ldots, u_{k+1} - 1\}$, where $u_{k+1} - 1$ is interpreted as $T$ if there is no $(k+1)$-th update. For every slot $t$ in this interval with $t > u_k$, we have $\Identity_t = 0$ (otherwise $t$ would be the $(k+1)$-th update slot), so by \eqref{eq:queue_update} the queue decreases by exactly $\min\{Q_t, \overline{g}\}$ in each such slot and never increases. In particular, once the queue reaches $0$ inside the interval, it stays at $0$ for the rest of the interval, so the slots of the interval with $Q_t > 0$ form a prefix of the interval.

Now consider the slots $t > u_k$ of the interval with $0 < Q_t \leq \Phi$. Since the queue is non-increasing over the interval, these slots form a consecutive run. Let $t_0$ be the first slot of this run. As long as the queue stays positive, it decreases by exactly $\overline{g}$ per slot, so the $m$-th slot of the run (counting from $m = 0$ at $t_0$) has $Q_{t_0 + m} = Q_{t_0} - m\overline{g}$. Positivity requires $m\overline{g} < Q_{t_0} \leq \Phi$, i.e., $m \leq \lceil \Phi/\overline{g}\rceil - 1 = \gamma - 1$, so the run contains at most $\gamma$ slots. Adding the slot $u_k$ itself, which may also satisfy $0 < Q_{u_k} \leq \Phi$, gives at most $\gamma + 1$ slots with $0 < Q_t \leq \Phi$ in the interval, which is the first claim.

For the second claim, every slot $t$ with $Q_t > \Phi$ has $\psi(t) \geq 1$, because the queue stays at $Q_t = 0$ until the first update slot. Hence $\sum_{k \geq 1} z_k$ is the number of slots with $Q_t > \Phi$, which is at most $B$ by claim~2) of Theorem~\ref{thm:bounded_queue_length}.
\end{proof}

\subsection{Proof of Theorem~\ref{thm:optimality_gap_intermediate}}
\label{appendix:proof_thm:optimality_gap_intermediate}
    Throughout the proof, we fix an arbitrary reference policy $\pi^* \in \Pi_W$ with decisions $\{\Identity_t^*\}$ and cache trajectory $\{\mathcal{C}_t^*\}$, and use the shorthand notations $\hat{g}_t := \hat{g}(\ell_t, a_t, b_t)$, $g_t := g(\ell_t)$, and $\zeta_t := \Identity_t^* g_t - \overline{g}$. All inequalities below hold \emph{pathwise}, i.e., for every realization of the input sequence and every realization of all decisions. The expectation is taken only at the end. If $\pi^*$ sets $\Identity_t^* = 0$ at a slot with $\mathcal{C}_t^* = \emptyset$, then $y_{\pi^*} = \infty$ and \eqref{eq:thm2_bound} holds trivially, so we assume that $\Identity_t^* = 1$ whenever $\mathcal{C}_t^* = \emptyset$. Let $\mathcal{W}_\mathrm{f}$ denote the set of sampling slots with a forced query, i.e., slots $t \in \mathcal{T}_\mathrm{s}$ with $\Identity_t = 1$ (Line~\ref{alg:mainAlg:line_warmup} of Algorithm~\ref{alg:mainAlg}). We have $|\mathcal{W}_\mathrm{f}| \leq |\mathcal{T}_\mathrm{s} \cap \{1, \ldots, T\}| = M_T$ by construction of the sampling phase \eqref{eq:sampling_schedule}.

    \emph{Step 1 (per-slot inequality).} Since $Q_{t+1} = \max\{0, Q_t + \Identity_t g_t - \overline{g}\}$ by \eqref{eq:queue_update} and squaring removes the maximum with $0$ only in the favorable direction, i.e., $(\max\{0, x\})^2 \leq x^2$ for every real $x$, expanding the square gives
    \begin{align*}
        Q_{t+1}^2 &\leq (Q_t + \Identity_t g_t - \overline{g})^2 \\
        &= Q_t^2 + 2Q_t(\Identity_t g_t - \overline{g}) + (\Identity_t g_t - \overline{g})^2.
    \end{align*}
    The last term satisfies $(\Identity_t g_t - \overline{g})^2 \leq G_1^2$, because $\Identity_t g_t - \overline{g} \in [-\overline{g},\, G_1 - \overline{g}]$ and both $\overline{g} \leq G_1$ and $G_1 - \overline{g} \leq G_1$ hold under Assumption~\ref{assumption:bounded_quantities}. Subtracting $Q_t^2$ and dividing by $2$,
    \begin{align*}
        \frac{1}{2}\left(Q_{t+1}^2 - Q_t^2\right) \leq Q_t (\Identity_t g_t - \overline{g}) + \frac{G_1^2}{2}.
    \end{align*}
    Adding $V(1-\Identity_t)f(\mathbf{p}_t, \mathcal{C}_t)$ to both sides and splitting the first term on the right as $Q_t(\Identity_t g_t - \overline{g}) = Q_t \Identity_t (g_t - \hat{g}_t) + Q_t(\Identity_t \hat{g}_t - \overline{g})$ (adding and subtracting $Q_t\Identity_t\hat{g}_t$),
    \begin{align}
        &\frac{1}{2}\left(Q_{t+1}^2 - Q_t^2\right) + V(1-\Identity_t)f(\mathbf{p}_t, \mathcal{C}_t) \nonumber\\
        &\leq \frac{G_1^2}{2} + Q_t \Identity_t (g_t - \hat{g}_t) + \Lambda_t,
        \label{eq:proof_thm2_perslot}
    \end{align}
    where $\Lambda_t := V(1-\Identity_t)f(\mathbf{p}_t, \mathcal{C}_t) + Q_t(\Identity_t \hat{g}_t - \overline{g})$ is the value of the objective of \textbf{P2} attained by $\Identity_t$.

    \emph{Step 2 (pathwise comparison with the reference decision).} Define $\Lambda_t^* := V(1-\Identity_t^*)f(\mathbf{p}_t, \mathcal{C}_t) + Q_t(\Identity_t^* \hat{g}_t - \overline{g})$, i.e., the objective of \textbf{P2} evaluated at the comparator decision $\Identity_t^*$ but with the \emph{algorithm's} cache $\mathcal{C}_t$. For every slot $t \notin \mathcal{W}_\mathrm{f}$, the decision $\Identity_t$ minimizes the objective of \textbf{P2} over $\{0,1\}$ pathwise, so $\Lambda_t \leq \Lambda_t^*$. This holds no matter how $\Identity_t^*$ is generated, in particular for the offline $\Identity_t^*$. Indeed, for slots whose decision is computed from \eqref{eq:obj_online_solution}, this inequality holds by definition. At sampling slots with $f(\mathbf{p}_t, \mathcal{C}_t) = 0$ (where Algorithm~\ref{alg:mainAlg} assigns $\Identity_t = 0$), the objective of \textbf{P2} equals $-Q_t\overline{g}$ at $\Identity_t = 0$ and $Q_t(\hat{g}_t - \overline{g}) \geq -Q_t\overline{g}$ at $\Identity_t = 1$, so $\Identity_t = 0$ is also a pathwise minimizer. For slots $t \in \mathcal{W}_\mathrm{f}$, $\Identity_t = 1$ gives $\Lambda_t = Q_t(\hat{g}_t - \overline{g}) \leq \Theta(G_1 - G_0)$, while $\Lambda_t^* \geq -Q_t\overline{g} \geq -\Theta G_1$ (using $Q_t \leq \Theta$ from Theorem~\ref{thm:bounded_queue_length} and $f \geq 0$). Hence, for all $t$,
    \begin{align*}
        \Lambda_t \leq \Lambda_t^* + 2\Theta G_1 \cdot \mathds{1}\{t \in \mathcal{W}_\mathrm{f}\}.
    \end{align*}

    \emph{Step 3 (expanding the comparator).} For $t = 1$, both caches are empty and $\Identity_1 = \Identity_1^* = 1$, so every $f$-term in \eqref{eq:proof_thm2_perslot} and in $\Lambda_1^*$ is multiplied by zero and \eqref{eq:proof_thm2_combined} holds directly with the convention stated after \eqref{eq:thm2_bound}. We therefore consider $t \geq 2$, where the cache of Algorithm~\ref{alg:mainAlg} is nonempty. If $\mathcal{C}_t^* = \emptyset$, a reference with a finite objective has $\Identity_t^* = 1$, and we use $(x - \infty)_+ = 0$ for finite $x$, so that the steps below hold with all remaining $f$-values finite. Starting from the definition of $\Lambda_t^*$, we insert $f(\mathbf{p}_t, \mathcal{C}_t) = f(\mathbf{p}_t, \mathcal{C}_t^*) + \left(f(\mathbf{p}_t, \mathcal{C}_t) - f(\mathbf{p}_t, \mathcal{C}_t^*)\right)$ into the first term and $\hat{g}_t = g_t + (\hat{g}_t - g_t)$ into the second term, which gives the exact decomposition in the first equality below. We then bound each piece. The relations $1 - \Identity_t^* \in \{0,1\}$ and $x \leq (x)_+$ for every real $x$ give $V(1-\Identity_t^*)(f(\mathbf{p}_t, \mathcal{C}_t) - f(\mathbf{p}_t, \mathcal{C}_t^*)) \leq V(f(\mathbf{p}_t, \mathcal{C}_t) - f(\mathbf{p}_t, \mathcal{C}_t^*))_+$, and $\Identity_t^* \in \{0,1\}$ with $Q_t \geq 0$ gives $Q_t\Identity_t^*(\hat{g}_t - g_t) \leq Q_t|\hat{g}_t - g_t|$. Hence
    \begin{align*}
        \Lambda_t^* &= V(1\!-\!\Identity_t^*)f(\mathbf{p}_t, \mathcal{C}_t^*) \!+\! V(1\!-\!\Identity_t^*)\!\left(f(\mathbf{p}_t, \mathcal{C}_t) \!-\! f(\mathbf{p}_t, \mathcal{C}_t^*)\right) \\
        &\quad + Q_t \Identity_t^* (\hat{g}_t - g_t) + Q_t \zeta_t \\
        &\leq V(1-\Identity_t^*)f(\mathbf{p}_t, \mathcal{C}_t^*) + V\big(f(\mathbf{p}_t, \mathcal{C}_t) - f(\mathbf{p}_t, \mathcal{C}_t^*)\big)_+ \\
        &\quad + Q_t|\hat{g}_t - g_t| + Q_t \zeta_t .
    \end{align*}
    Combining with Step 2 and $Q_t \Identity_t(g_t - \hat{g}_t) \leq Q_t |\hat{g}_t - g_t|$ in \eqref{eq:proof_thm2_perslot},
    \begin{align}
        &\frac{1}{2}\left(Q_{t+1}^2 \!-\! Q_t^2\right) \!+\! V(1\!-\!\Identity_t)f(\mathbf{p}_t, \mathcal{C}_t) \nonumber\\
        &\leq \frac{G_1^2}{2} \!+\! 2 Q_t|\hat{g}_t \!-\! g_t| \!+\! V(1\!-\!\Identity_t^*)f(\mathbf{p}_t, \mathcal{C}_t^*) \nonumber\\
        &\quad + V\big(f(\mathbf{p}_t, \mathcal{C}_t) - f(\mathbf{p}_t, \mathcal{C}_t^*)\big)_+ \nonumber\\
        &\quad + Q_t \zeta_t + 2\Theta G_1 \mathds{1}\{t \in \mathcal{W}_\mathrm{f}\}.
        \label{eq:proof_thm2_combined}
    \end{align}

    \emph{Step 4 (queue-weighted estimation error).} We split the slots by whether $Q_t \leq \Phi$. For slots with $Q_t \leq \Phi$ we bound $Q_t \leq \Phi$ (the term vanishes when $Q_t = 0$), and for the at most $B$ slots with $Q_t > \Phi$ (Theorem~\ref{thm:bounded_queue_length}) we bound $Q_t \leq \Theta$ and $|\hat{g}_t - g_t| \leq G_1 - G_0$. Hence
    \begin{align*}
        \sum_{t=1}^T 2Q_t|\hat{g}_t - g_t| &\leq 2\Phi \sum_{t=1}^T \mathds{1}\{0 < Q_t \leq \Phi\}\,|\hat{g}_t - g_t| \\&\quad + 2\Theta(G_1-G_0)B.
    \end{align*}
    Restricting to $0 < Q_t \leq \Phi$ here is what makes Lemma~\ref{lemma:bound_cost_estimation_error} a standard stochastic-gradient-descent bound. The elevated slots are charged once, to the $B$ term above, instead of also being charged to the estimation error.

    \emph{Step 5 (frame-based Abel summation).} Let $s_j$ denote the first slot of frame $\mathcal{F}_j$. Adding and subtracting $Q_{s_j}$ in each summand decomposes the frame sum as
    \begin{align*}
        \sum_{t \in \mathcal{F}_j} Q_t \zeta_t = Q_{s_j} \sum_{t \in \mathcal{F}_j} \zeta_t + \sum_{t \in \mathcal{F}_j} (Q_t - Q_{s_j}) \zeta_t .
    \end{align*}
    The first term is non-positive, because $Q_{s_j} \geq 0$ and $\sum_{t\in\mathcal{F}_j} \zeta_t = \sum_{t \in \mathcal{F}_j} \Identity_t^* g_t - |\mathcal{F}_j|\,\overline{g} \leq 0$ by the per-frame budget \eqref{eq:frame_budget} of $\pi^*$. For the second term, the queue changes by at most $\max\{\overline{g},\, G_1 - G_0\} \leq G_1$ per slot (it decreases by at most $\overline{g}$ and increases by at most $G_1 - G_0$, see Fact~1 in Appendix~\ref{appendix:proof_thm:bounded_queue_length}). Hence $|Q_t - Q_{s_j}| \leq (W-1)G_1$ for every $t \in \mathcal{F}_j$, and $|\zeta_t| = |\Identity_t^* g_t - \overline{g}| \leq G_1$ as in Step~1. Since the frame has $|\mathcal{F}_j| \leq W$ slots,
    \begin{align*}
        \sum_{t \in \mathcal{F}_j} (Q_t - Q_{s_j}) \zeta_t \leq W \cdot (W-1)G_1 \cdot G_1 \leq W^2 G_1^2 .
    \end{align*}
    Summing over the at most $\lceil T/W \rceil \leq T/W + 1$ frames,
    \begin{align*}
        \sum_{t=1}^T Q_t \zeta_t \leq \left(\frac{T}{W} + 1\right) W^2 G_1^2 = T W G_1^2 + W^2 G_1^2 .
    \end{align*}

    \emph{Step 6 (summation and telescoping).} Summing \eqref{eq:proof_thm2_combined} over $t \in \{1, \ldots, T\}$, the drift terms on the left telescope to $\sum_{t=1}^T \frac{1}{2}(Q_{t+1}^2 - Q_t^2) = \frac{1}{2}(Q_{T+1}^2 - Q_1^2) \geq 0$ (recall that $Q_1 = 0$), so dropping them can only decrease the left-hand side. On the right-hand side, the term $\frac{G_1^2}{2}$ appears $T$ times, and the queue-weighted estimation error is bounded by Step~4. The sum of $Q_t \zeta_t$ is bounded by Step~5, and the forced-slot correction contributes $2\Theta G_1 |\mathcal{W}_\mathrm{f}| \leq 2\Theta G_1 M_T$. Taking the total expectation of the resulting pathwise inequality (every term is bounded, so the expectations exist) and dividing both sides by $VT$, we obtain
    \begin{align*}
        &\frac{1}{T}\sum_{t=1}^T\Expectbracket{(1-\Identity_t) f(\mathbf{p}_t, \mathcal{C}_t)}
        \leq y_{\pi^*} + \frac{G_1^2}{2V} + \frac{W G_1^2}{V} \\
        &\,\,+ \frac{2\Phi}{VT}\sum_{t=1}^T \Expectbracket{\mathds{1}\{0 < Q_t\!\leq\!\Phi\}|\hat{g}_t - g_t|} \\
        &\,\,+ \frac{1}{T}\sum_{t=1}^T \Expectbracket{\big(f(\mathbf{p}_t, \mathcal{C}_t) - f(\mathbf{p}_t, \mathcal{C}_t^*)\big)_+} \\
        &\,\,+ \frac{2\Theta(G_1\!-\!G_0)B + 2\Theta G_1 M_T + W^2G_1^2}{VT},
    \end{align*}
    which is the claimed bound.
\qed

\subsection{Proof of Lemma~\ref{lemma:bound_cost_estimation_error}}
\label{appendix:proof_lemma:bound_cost_estimation_error}
    Throughout the proof, we use the shorthand notations $\boldsymbol{\theta}_t := [a_t, b_t]^{\rm T}$, $\boldsymbol{\theta}^\circ := [a^\circ, b^\circ]^{\rm T}$, and $\mathbf{x}_t := [\ell_t, 1]^{\rm T}$, so that $\hat{g}(\ell_t, a_t, b_t) = \boldsymbol{\theta}_t^{\rm T}\mathbf{x}_t$ and, under part~1) of Assumption~\ref{assumption:cost_model}, $g(\ell_t) = (\boldsymbol{\theta}^\circ)^{\rm T}\mathbf{x}_t + \epsilon_t$ with $\Expectcond{\epsilon_t}{\mathcal{H}_t} = 0$. We define the constants $X := \sqrt{1 + \ell_\mathrm{max}^2}$, so that $\|\mathbf{x}_t\| \leq X$ for all $t$, and $d_\Omega := \mathrm{diam}(\Omega)$. The noise bound $\bar{\epsilon} := G_1 - G_0$ satisfies $|\epsilon_t| = |g(\ell_t) - (\boldsymbol{\theta}^\circ)^{\rm T}\mathbf{x}_t| \leq \bar{\epsilon}$, because $g(\ell_t) \in [G_0, G_1]$ by Assumption~\ref{assumption:bounded_quantities} and $(\boldsymbol{\theta}^\circ)^{\rm T}\mathbf{x}_t = \Expectcond{g(\ell_t)}{\mathcal{H}_t} \in [G_0, G_1]$ as the conditional mean of a quantity in $[G_0, G_1]$. Finally, let $M_\nabla := 2X(Xd_\Omega + \bar{\epsilon})$. Let $u_k$ denote the $k$-th update slot, i.e., the $k$-th slot with $\Identity_t = 1$, and let $\boldsymbol{\theta}^{(k)}$ denote the parameter vector after the $k$-th update, with $\boldsymbol{\theta}^{(0)} := [a_1, b_1]^{\rm T}$. Since the update at a slot is performed after the prediction is made (Algorithm~\ref{alg:mainAlg}), the parameter used at slot $t$ is $\boldsymbol{\theta}_t = \boldsymbol{\theta}^{(\psi(t-1))}$, where $\psi(0) := 0$. We define $\mathbf{d}_k := \boldsymbol{\theta}^{(k)} - \boldsymbol{\theta}^\circ$ and let $\mathcal{G}_{k-1}$ denote the history up to the $(k-1)$-th update, as in part~2) of Assumption~\ref{assumption:cost_model}. We choose the learning rate $\eta_{u_k} := \frac{1}{2\lambda k}$ at the $k$-th update slot.

    \emph{Step 0 (all iterates are well-defined).} The quantities indexed by $k$ above are defined on the event that at least $k$ updates occur within the horizon. To make them defined for every $k \geq 1$, we extend the update sequence beyond the horizon. For $k > \psi(T)$, we append fictitious update slots at which the input vector $\mathbf{x}_{u_k}$ is an independent draw with the same distribution as $\mathbf{x}_{u_1}$ and the noise is zero, and the update \eqref{eq:cost_estimate_gradient_descent} is applied as usual. The distribution of $\mathbf{x}_{u_1}$ is always well-defined, because the cache is empty at slot $1$, so slot $1$ is a sampling slot with $f(\mathbf{p}_1, \emptyset) = \infty > 0$ and thus $u_1 = 1$. By part~2) of Assumption~\ref{assumption:cost_model} with $k = 1$ and the law of total expectation, $\Expectbracket{\mathbf{x}_{u_1}\mathbf{x}_{u_1}^{\rm T}} = \Expectbracket{\Expectcond{\mathbf{x}_{u_1}\mathbf{x}_{u_1}^{\rm T}}{\mathcal{G}_0}} \succeq \lambda \mathbf{I}$, and the fictitious draws are independent of the past and carry zero noise. Part~2) of Assumption~\ref{assumption:cost_model} applies verbatim to this extended update sequence by the convention stated there, with the same constant $\lambda$. The extension is an analysis device only. The final bound in Step~4 below sums over the realized indices $k \leq \psi(T)$, whose iterates are exactly those computed by the algorithm.

    \emph{Step 1 (each update is a strongly convex SGD step).}
    The $k$-th update is $\boldsymbol{\theta}^{(k)} = \mathrm{Proj}_\Omega\{\boldsymbol{\theta}^{(k-1)} - \eta_{u_k}\nabla_k\}$ with the stochastic gradient (with the shorthand $t = u_k$ in this step)
    \begin{align*}
        \nabla_k = 2\big(\boldsymbol{\theta}_t^{\rm T}\mathbf{x}_t - g(\ell_t)\big)\mathbf{x}_t = 2\big(\mathbf{d}_{k-1}^{\rm T}\mathbf{x}_t - \epsilon_t\big)\mathbf{x}_t,
    \end{align*}
    where the second equality substitutes $g(\ell_t) = (\boldsymbol{\theta}^\circ)^{\rm T}\mathbf{x}_t + \epsilon_t$ from part~1) of Assumption~\ref{assumption:cost_model} and $\boldsymbol{\theta}_t = \boldsymbol{\theta}^{(k-1)}$. The norm of $\nabla_k$ satisfies $\|\nabla_k\| \leq 2\left(\|\mathbf{d}_{k-1}\|\,\|\mathbf{x}_t\| + |\epsilon_t|\right)\|\mathbf{x}_t\| \leq 2X(Xd_\Omega + \bar{\epsilon}) = M_\nabla$ by the Cauchy-Schwarz inequality together with $\|\mathbf{x}_t\| \leq X$, $\|\mathbf{d}_{k-1}\| \leq d_\Omega$ (since $\boldsymbol{\theta}^{(k-1)}, \boldsymbol{\theta}^\circ \in \Omega$), and $|\epsilon_t| \leq \bar{\epsilon}$. The projection onto the convex box $\Omega$ is non-expansive, since it clips each coordinate to an interval, and for $z$ in an interval $[l, u]$ and any real $y$, $|\max\{l, \min\{u, y\}\} - z| \leq |y - z|$. Applying this inequality coordinatewise with $\boldsymbol{\theta}^\circ \in \Omega$ (Assumption~\ref{assumption:cost_model}) gives $\|\mathrm{Proj}_\Omega\{\mathbf{y}\} - \boldsymbol{\theta}^\circ\| \leq \|\mathbf{y} - \boldsymbol{\theta}^\circ\|$, so expanding the squared norm gives
    \begin{align}
        \|\mathbf{d}_k\|^2 &\leq \big\|\mathbf{d}_{k-1} - \eta_{u_k}\nabla_k\big\|^2 \nonumber\\
        &= \|\mathbf{d}_{k-1}\|^2 - 4\eta_{u_k}(\mathbf{x}_t^{\rm T}\mathbf{d}_{k-1})^2 \nonumber\\
        &\quad + 4\eta_{u_k}\epsilon_t(\mathbf{x}_t^{\rm T}\mathbf{d}_{k-1}) + \eta_{u_k}^2\|\nabla_k\|^2,
        \label{eq:appendix_b_per_update}
    \end{align}
    where the equality uses $\nabla_k^{\rm T}\mathbf{d}_{k-1} = 2(\mathbf{x}_t^{\rm T}\mathbf{d}_{k-1})^2 - 2\epsilon_t(\mathbf{x}_t^{\rm T}\mathbf{d}_{k-1})$, which is obtained by taking the inner product of the expression for $\nabla_k$ above with $\mathbf{d}_{k-1}$.

    We now take the total expectation of \eqref{eq:appendix_b_per_update} term by term. For the cross term, we decompose over the value of $u_k$. For every slot $t'$, the event $\{u_k = t'\}$ is determined by the decisions and observations up to the decision at slot $t'$, which is made before the cost $g(\ell_{t'})$, and hence the noise $\epsilon_{t'}$, is observed. Thus $\mathds{1}\{u_k = t'\}$, $\mathbf{x}_{t'}$, and $\mathbf{d}_{k-1}$ are all $\mathcal{H}_{t'}$-measurable, and the tower rule with $\Expectcond{\epsilon_{t'}}{\mathcal{H}_{t'}} = 0$ from part~1) of Assumption~\ref{assumption:cost_model} gives
    \begin{align*}
        &\Expectbracket{\epsilon_{u_k}(\mathbf{x}_{u_k}^{\rm T}\mathbf{d}_{k-1})} \\
        &\quad = \sum_{t'} \Expectbracket{\mathds{1}\{u_k = t'\}\,(\mathbf{x}_{t'}^{\rm T}\mathbf{d}_{k-1})\,\Expectcond{\epsilon_{t'}}{\mathcal{H}_{t'}}} = 0,
    \end{align*}
    where the sum runs over all real and fictitious slots. This is where the well-specification in part~1) of Assumption~\ref{assumption:cost_model} is used. Every stochastic gradient points, in conditional expectation, toward the \emph{common} minimizer $\boldsymbol{\theta}^\circ$ of the per-slot quadratic $\boldsymbol{\theta} \mapsto ((\boldsymbol{\theta} - \boldsymbol{\theta}^\circ)^{\rm T}\mathbf{x}_t)^2$, regardless of how the update slots were selected, which replaces the i.i.d.\ sampling assumption of standard analyses~\cite{rakhlin2012making}. For the contraction term, $\mathbf{d}_{k-1}$ is $\mathcal{G}_{k-1}$-measurable, so the persistent excitation in part~2) of Assumption~\ref{assumption:cost_model} and the tower rule give
    \begin{align*}
        \Expectbracket{(\mathbf{x}_{u_k}^{\rm T}\mathbf{d}_{k-1})^2} &= \Expectbracket{\mathbf{d}_{k-1}^{\rm T}\,\Expectcond{\mathbf{x}_{u_k}\mathbf{x}_{u_k}^{\rm T}}{\mathcal{G}_{k-1}}\,\mathbf{d}_{k-1}} \\
        &\geq \lambda\Expectbracket{\|\mathbf{d}_{k-1}\|^2}.
    \end{align*}
    Defining $\beta_k := \Expectbracket{\|\mathbf{d}_k\|^2}$ and substituting these two facts, together with $\|\nabla_k\|^2 \leq M_\nabla^2$ and $\eta_{u_k} = \frac{1}{2\lambda k}$, into the expectation of \eqref{eq:appendix_b_per_update} yields
    \begin{align}
        \beta_k \leq \beta_{k-1} - \frac{4\lambda}{2\lambda k} \beta_{k-1} + \frac{M_\nabla^2}{4\lambda^2 k^2} = \Big(1 - \frac{2}{k}\Big)\beta_{k-1} + \frac{M_\nabla^2}{4\lambda^2 k^2}.
        \label{eq:appendix_b_recursion}
    \end{align}

    \emph{Step 2 (standard $\mathcal{O}(1/k)$ rate).}
    We show by induction that $\beta_k \leq \frac{C}{k}$ for all $k \geq 1$, where $C := \max\big\{d_\Omega^2,\, \frac{M_\nabla^2}{4\lambda^2}\big\}$. For $k = 1$, \eqref{eq:appendix_b_recursion} gives $\beta_1 \leq (1 - 2)\beta_0 + \frac{M_\nabla^2}{4\lambda^2} \leq \frac{M_\nabla^2}{4\lambda^2} \leq C$, using $\beta_0 \geq 0$. Assume that $\beta_{k-1} \leq \frac{C}{k-1}$ for some $k \geq 2$. Then, using $\frac{M_\nabla^2}{4\lambda^2} \leq C$,
    \begin{align*}
        \beta_k \leq \Big(1 - \frac{2}{k}\Big)\frac{C}{k-1} + \frac{C}{k^2} = C\Big(\frac{k-2}{k(k-1)} + \frac{1}{k^2}\Big) \leq \frac{C}{k},
    \end{align*}
    where the final inequality, after multiplying both sides by $k^2(k-1) > 0$, is equivalent to $k(k-2) + (k-1) \leq k(k-1)$, i.e., $-1 \leq 0$. This is the standard convergence rate of projected stochastic gradient descent on a strongly convex objective~\cite{rakhlin2012making}. By the extension in Step~0, the bound $\beta_k \leq \frac{C}{k}$ holds for every $k \geq 1$, and for $k \leq \psi(T)$ the iterate $\mathbf{d}_k$ is computed by the algorithm.

    \emph{Step 3 (pathwise prediction error).}
    For any slot $t$, substituting $\hat{g}_t = \boldsymbol{\theta}_t^{\rm T}\mathbf{x}_t$ and $g_t = (\boldsymbol{\theta}^\circ)^{\rm T}\mathbf{x}_t + \epsilon_t$, then applying the triangle and Cauchy-Schwarz inequalities with $\|\mathbf{x}_t\| \leq X$,
    \begin{align*}
        |\hat{g}_t - g_t| = \left|(\boldsymbol{\theta}_t - \boldsymbol{\theta}^\circ)^{\rm T}\mathbf{x}_t - \epsilon_t\right| \leq X\left\|\boldsymbol{\theta}_t - \boldsymbol{\theta}^\circ\right\| + |\epsilon_t|,
    \end{align*}
    and $\Expectbracket{|\epsilon_t|} \leq \sqrt{\Expectbracket{\epsilon_t^2}} \leq \sqrt{h^*}$ by Jensen's inequality and the definition of $h^*$ in Assumption~\ref{assumption:cost_model}.

    \emph{Step 4 (counting).}
    We bound $\sum_{t=1}^T \mathds{1}\{0 < Q_t \leq \Phi\}\|\boldsymbol{\theta}_t - \boldsymbol{\theta}^\circ\|$ with $\boldsymbol{\theta}_t = \boldsymbol{\theta}^{(\psi(t-1))}$. The slots with $\psi(t-1) = 0$ are $t \in \{1, \ldots, u_1\}$. Since the queue can only increase at update slots and $Q_1 = 0$, we have $Q_t = 0$ for all such $t$, so they contribute nothing. For $k \geq 1$, the slots with $\psi(t-1) = k$ are $t \in \{u_k + 1, \ldots, u_{k+1}\}$ (where $u_{\psi(T)+1}$ is interpreted as $T$). The slots in $\{u_k+1, \ldots, u_{k+1}-1\}$ satisfy $\psi(t) = k$, so by Lemma~\ref{lemma:non_update_interval} at most $\gamma + 1$ of these slots have $0 < Q_t \leq \Phi$. Including the slot $u_{k+1}$ gives at most $\gamma + 2$ such slots. Note that the elevated slots ($Q_t > \Phi$) do \emph{not} appear here, as they are charged separately to the term $E_T$ in Theorem~\ref{thm:optimality_gap_intermediate} (Step~4 of the proof of Theorem~\ref{thm:optimality_gap_intermediate} above). This choice keeps the present bound a standard stochastic-gradient-descent estimate. Hence, pathwise,
    \begin{align*}
        \sum_{t=1}^T \mathds{1}\{0 < Q_t \leq \Phi\}\big\|\boldsymbol{\theta}_t - \boldsymbol{\theta}^\circ\big\| \leq (\gamma+2)\sum_{k=1}^{\psi(T)} \|\mathbf{d}_k\|.
    \end{align*}
    Since the summands are non-negative and $\psi(T) \leq T$ (there is at most a single update per slot), the sum can be extended pathwise to $\sum_{k=1}^{\psi(T)} \|\mathbf{d}_k\| \leq \sum_{k=1}^{T} \|\mathbf{d}_k\|$, where every term is defined by Step~0. Taking the expectation and using $\Expectbracket{\|\mathbf{d}_k\|} \leq \sqrt{\beta_k} \leq \sqrt{C/k}$ (Jensen's inequality and Step~2), together with $\sum_{k=1}^T \frac{1}{\sqrt{k}} \leq \int_0^T \frac{du}{\sqrt{u}} = 2\sqrt{T}$,
    \begin{align*}
        \Expectbracket{\sum_{k=1}^{\psi(T)}\|\mathbf{d}_k\|} \leq \sum_{k=1}^{T}\sqrt{\frac{C}{k}} \leq 2\sqrt{C\, T}.
    \end{align*}
    Combining with Step~3,
    \begin{align*}
        &\sum_{t=1}^T \Expectbracket{\mathds{1}\{0 < Q_t \leq \Phi\}\,|\hat{g}_t - g_t|} \\
        &\leq T\sqrt{h^*} + 2X(\gamma+2)\sqrt{C\, T}.
    \end{align*}
    Dividing by $T$ and using $\gamma + 2 \leq V\left(\frac{D}{G_0\overline{g}} + \frac{G_1}{\overline{g}} + 3\right) = \mathcal{O}(V)$ for $V \geq 1$ gives the claimed bound $\mathcal{O}(\sqrt{h^*} + V/\sqrt{T})$. The constant inside $\mathcal{O}(\cdot)$ depends only on the constants of Assumption~\ref{assumption:bounded_quantities}, the budget $\overline{g}$, and the quantities $d_\Omega$ and $\lambda$.
\qed

\subsection{Proof of Lemma~\ref{lemma:bound_cache_error}}
\label{appendix:proof_lemma:bound_cache_error}
    Since $f(\cdot, \cdot) \geq 0$, we have, for any $t$ and any reference cache trajectory,
    \begin{align*}
        \left(f(\mathbf{p}_t, \mathcal{C}_t) - f(\mathbf{p}_t, \mathcal{C}_t^*)\right)_+ \leq f(\mathbf{p}_t, \mathcal{C}_t),
    \end{align*}
    so it suffices to upper bound $\Expectbracket{f(\mathbf{p}_t, \mathcal{C}_t)}$. No property of the reference cache is used in the remainder of the proof.

    Fix a slot $t$ past the warm-up, where $K_\mathrm{s} = \lceil K/2 \rceil$ is the sample-segment capacity. Let $\mathcal{J}_t$ be the set of the $K_\mathrm{s}$ most recent sampling slots before $t$ (which exist once the segment is full). Since the schedule \eqref{eq:sampling_schedule} is fixed before the algorithm runs, $\mathcal{J}_t$ is a deterministic set of $K_\mathrm{s}$ slots. Let $\mathcal{S}_t := \{\mathbf{p}_\tau : \tau \in \mathcal{J}_t\}$ denote the corresponding set of (distinct) embeddings. If a sampling slot had $f(\mathbf{p}_\tau, \mathcal{C}_\tau) = 0$, the segment holds an item $\mathbf{c}$ with $\rho(\mathbf{p}_\tau, \mathbf{c}) = 0$ instead of $\mathbf{p}_\tau$. Every bound below on $f(\mathbf{p}_t, \mathcal{S}_t)$ then holds with an additional application of the triangle inequality, since $\rho(\mathbf{p}_t, \mathbf{c}) \leq \rho(\mathbf{p}_t, \mathbf{p}_\tau) + \rho(\mathbf{p}_\tau, \mathbf{c}) = \rho(\mathbf{p}_t, \mathbf{p}_\tau)$. For a metric $\rho$, the item $\mathbf{c}$ equals $\mathbf{p}_\tau$. By the sample-segment invariant established in Section~\ref{sec:online_algorithm:steps:cache_update}, whose implementation details are given in Appendix~\ref{appendix:schedule_details}, $\mathcal{S}_t \subseteq \mathcal{C}_t$ regardless of the eviction policy used for the main segment, and hence $f(\mathbf{p}_t, \mathcal{C}_t) \leq f(\mathbf{p}_t, \mathcal{S}_t)$. The sampling phase is essential here. The slots in $\mathcal{J}_t$ are fixed in advance. Under Assumption~\ref{assumption:random_order}, the arrivals at these slots therefore form a uniform without-replacement sample of the input multiset that is not selected based on the decision rule \eqref{eq:obj_online_solution} or on the realized inputs.

    If the infimum in \eqref{eq:quantization_error} is not attained, the argument below applies verbatim to any $\mathcal{S}$ with $|\mathcal{S}| \leq K'$ whose objective is within $\varepsilon > 0$ of the infimum, and letting $\varepsilon \to 0$ at the end gives the same bound. To simplify the notation, let $\mathcal{S}$ denote a minimizer. We assign every item $i \in \{1, \ldots, T\}$ of the multiset $\mathcal{A}$ to a nearest point of $\mathcal{S}$ (breaking ties arbitrarily), which partitions $\mathcal{A}$ into at most $K'$ \emph{cells}. For cell $j$ with $n_j$ items, let $m_j$ denote the average of $f(\tilde{\mathbf{p}}_i, \mathcal{S})$ over the items $i$ in cell $j$. Summing the per-item distances cell by cell recovers the definition of $\hat{q}(K')$:
    \begin{align*}
        \sum_j \frac{n_j}{T}\, m_j &= \frac{1}{T}\sum_j \sum_{i \in \mathrm{cell}\, j} f(\tilde{\mathbf{p}}_i, \mathcal{S}) \\
        &= \frac{1}{T}\sum_{i=1}^T f(\tilde{\mathbf{p}}_i, \mathcal{S}) = \hat{q}(K').
    \end{align*}

    Condition on $\sigma(t) = i$ with $i$ in cell $j$, whose nearest point of $\mathcal{S}$ is $\mathbf{s}_j$. Under Assumption~\ref{assumption:random_order}, the slots in $\mathcal{J}_t$ then contain a uniform without-replacement sample of size $K_\mathrm{s}$ from the remaining $T - 1$ items. We distinguish two cases and bound $\Expectbracket{f(\mathbf{p}_t, \mathcal{C}_t)}$ via $f(\mathbf{p}_t, \mathcal{C}_t) \leq f(\mathbf{p}_t, \mathcal{S}_t)$ in Case~1 and via $f(\mathbf{p}_t, \mathcal{C}_t) \leq D$ (Assumption~\ref{assumption:bounded_quantities}) in Case~2. All expectations in the two cases are conditional on $\sigma(t) = i$ and on the case under consideration. \emph{Case 1 (some other item of cell $j$ appears among the sampled arrivals $\{\mathbf{p}_\tau : \tau \in \mathcal{J}_t\}$).} Let $\mathbf{z}$ be an item of this kind chosen uniformly at random. By the triangle inequality and $\mathbf{z} \in \mathcal{S}_t$,
    \begin{align*}
        f(\mathbf{p}_t, \mathcal{S}_t) &\leq \rho(\mathbf{p}_t, \mathbf{z}) \leq \rho(\mathbf{p}_t, \mathbf{s}_j) + \rho(\mathbf{s}_j, \mathbf{z}) \\&= f(\mathbf{p}_t, \mathcal{S}) + f(\mathbf{z}, \mathcal{S}),
    \end{align*}
    where the last equality uses that $\mathbf{s}_j$ is the nearest point of $\mathcal{S}$ to every item of cell $j$, so that $\rho(\mathbf{p}_t, \mathbf{s}_j) = f(\tilde{\mathbf{p}}_i, \mathcal{S})$ and $\rho(\mathbf{s}_j, \mathbf{z}) = f(\mathbf{z}, \mathcal{S})$. We claim that, conditioned on this case, $\mathbf{z}$ is a uniformly random item of cell $j$ other than $i$. Indeed, given that the sample contains exactly $m \geq 1$ items of cell $j$ other than $i$, the exchangeability of the uniformly random permutation $\sigma$ implies that this size-$m$ subset is uniform over all $m$-element subsets of cell $j$ excluding $i$. A uniform pick from a uniformly random $m$-element subset is uniform over the whole ground set. Averaging over $m$ preserves this uniformity, which proves the claim. Hence
    \begin{align*}
        \Expectbracket{f(\mathbf{z}, \mathcal{S})} &= \frac{1}{n_j \!-\! 1}\sum_{\substack{i' \in \mathrm{cell}\, j:\, i' \neq i}} f(\tilde{\mathbf{p}}_{i'}, \mathcal{S}) \\
        &= \frac{n_j m_j - f(\tilde{\mathbf{p}}_i, \mathcal{S})}{n_j - 1},
    \end{align*}
    where the second equality uses $\sum_{i' \in \mathrm{cell}\, j} f(\tilde{\mathbf{p}}_{i'}, \mathcal{S}) = n_j m_j$ by the definition of $m_j$. \emph{Case 2 (no other item of cell $j$ appears among the sampled arrivals).} Then we use $f(\mathbf{p}_t, \mathcal{C}_t) \leq D$ (Assumption~\ref{assumption:bounded_quantities}). To bound the probability of this case, consider drawing the $K_\mathrm{s}$ sampled items sequentially without replacement. Before the $(r+1)$-th draw, $T - 1 - r$ candidate items remain, of which at least $T - 1 - (n_j - 1) - r$ are outside cell $j$ or equal to item $i$, so the probability that all $K_\mathrm{s}$ draws avoid the $n_j - 1$ other items of cell $j$ is at most
    \begin{align*}
        &\prod_{r=0}^{K_\mathrm{s}-1} \frac{T\!-\!1\!-\!(n_j\!-\!1)\!-\!r}{T\!-\!1\!-\!r} = \prod_{r=0}^{K_\mathrm{s}-1} \left(1 - \frac{n_j - 1}{T\!-\!1\!-\!r}\right) \\
        &\leq \left(1 - \frac{n_j - 1}{T\!-\!1}\right)^{K_\mathrm{s}} \leq e^{-\frac{K_\mathrm{s} (n_j-1)}{T}} ,
    \end{align*}
    where the first inequality replaces each denominator $T - 1 - r$ by the larger value $T - 1$, and the second inequality uses $1 - u \leq e^{-u}$ for all real $u$, together with $\frac{n_j - 1}{T-1} \geq \frac{n_j - 1}{T}$. If $K_\mathrm{s} > T - n_j$, some factor of the product is non-positive, i.e., this case has probability $0$, and the bound holds trivially.

    We now average over $i$, which is uniform over the $T$ items because $\sigma$ is a uniformly random permutation. Combining the two cases and upper bounding the probability of Case~1 by $1$ in front of the two Case-1 distance terms,
    \begin{align*}
        \Expectbracket{f(\mathbf{p}_t, \mathcal{C}_t)} &\leq \frac{1}{T}\sum_{i=1}^T f(\tilde{\mathbf{p}}_i, \mathcal{S}) + D \sum_{j} \frac{n_j}{T}\, e^{-\frac{K_\mathrm{s}(n_j - 1)}{T}} \\
        &\quad + \sum_{j: n_j \geq 2} \frac{1}{T}\!\sum_{i \in \mathrm{cell}\, j}\! \frac{n_j m_j \!-\! f(\tilde{\mathbf{p}}_i, \mathcal{S})}{n_j - 1} .
    \end{align*}
    The first term equals $\hat{q}(K')$ as computed above. For the Case-1 term, i.e., the last term above, within each cell $j$ with $n_j \geq 2$,
    \begin{align*}
        \frac{1}{T}\!\!\sum_{i \in \mathrm{cell}\, j}\!\! \frac{n_j m_j - f(\tilde{\mathbf{p}}_i, \mathcal{S})}{n_j-1} = \frac{n_j \cdot n_j m_j - n_j m_j}{T(n_j - 1)} = \frac{n_j m_j}{T},
    \end{align*}
    again using $\sum_{i \in \mathrm{cell}\, j} f(\tilde{\mathbf{p}}_i, \mathcal{S}) = n_j m_j$, so the Case-1 term sums to at most $\sum_j \frac{n_j m_j}{T} = \hat{q}(K')$ in total (cells with $n_j = 1$ contribute nothing to Case~1, since they contain no other item). The Case-2 term is bounded by
    \begin{align*}
        D \sum_{j} \frac{n_j}{T} e^{-\frac{K_\mathrm{s}(n_j-1)}{T}}
        &\leq D \sum_{j: n_j \geq 2} \frac{n_j}{T} e^{-\frac{K_\mathrm{s} n_j}{2T}} + D \sum_{j: n_j = 1} \frac{1}{T} \\
        &\leq \frac{2DK'}{\mathrm{e}K_\mathrm{s}} + \frac{DK'}{T},
    \end{align*}
    where the first inequality uses $n_j - 1 \geq n_j/2$ for $n_j \geq 2$, and the second inequality uses $u e^{-K_\mathrm{s}u/2} \leq \frac{2}{\mathrm{e}K_\mathrm{s}}$ for all $u \geq 0$ (applied with $u = n_j/T$) and the fact that there are at most $K'$ cells. Putting everything together,
    \begin{align*}
        \Expectbracket{f(\mathbf{p}_t, \mathcal{C}_t)} \leq 2\hat{q}(K') + \frac{2DK'}{\mathrm{e}K_\mathrm{s}} + \frac{DK'}{T},
    \end{align*}
    which, combined with the positive-part bound at the beginning of the proof, completes the proof. Since the argument holds for every $K' \in \{1, \ldots, K_\mathrm{s}\}$, it yields the general bound $\mathcal{O}(\hat{q}(K') + DK'/K_\mathrm{s})$ stated in Lemma~\ref{lemma:bound_cache_error}, where $\frac{DK'}{T} \leq \frac{DK'}{K_\mathrm{s}}$ because $T \geq t > K_\mathrm{s}$. The parameter $K'$ is used in the analysis only and does not appear in the algorithm. The inequality in \eqref{eq:lemma_cache_bound} is the representative choice $K' = \lfloor\sqrt{K}\rfloor$, which satisfies $\lfloor\sqrt{K}\rfloor \leq K_\mathrm{s}$. We remark that the proof holds for any distance $\rho$ satisfying the triangle inequality. The proof also requires no assumption on the input contents, because the bound is expressed entirely in terms of the empirical quantization error of the actual (possibly adversarially chosen) input multiset.
\qed

\subsection{Impossibility Under Adversarial Input Order}
\label{appendix:proof_thm:mismatch_impossibility}
The following theorem is the formal version of the impossibility result discussed in Section~\ref{sec:analysis:optimality_gap}.
\begin{theorem}[Impossibility of a vanishing cache mismatch under adversarial input order]
\label{thm:mismatch_impossibility}
Let $K \geq 1$, and recall that $D$ from Assumption~\ref{assumption:bounded_quantities} is the largest possible value of the per-slot objective $f(\mathbf{p}_t, \mathcal{C}_t)$, i.e., the worst-case embedding distance between an input and the cache. Suppose that the embedding space contains $K+1$ points that are pairwise at this maximal distance $D$. Then, for every deterministic online policy whose cache evolves according to \eqref{eq:cache_dynamics}, there exist an input sequence and a reference cache trajectory $\{\mathcal{C}_t^*\}$ that also obeys \eqref{eq:cache_dynamics} such that
\begin{align}
    \frac{1}{T}\sum_{t=1}^T \big(f(\mathbf{p}_t, \mathcal{C}_t) \!-\! f(\mathbf{p}_t, \mathcal{C}_{t}^*)\big)_+ \!\geq D\left(1 \!-\! \frac{1}{K\!+\!1} \!-\! \frac{K\!+\!1}{T}\right)\!,
    \label{eq:mismatch_lower_bound}
\end{align}
i.e., the time-averaged cache mismatch of every online policy is $\Omega(D)$ for large $K$ and $T$.
\end{theorem}
\begin{proof}
Let $\tilde{\mathbf{p}}_1, \ldots, \tilde{\mathbf{p}}_{K+1}$ denote the $K+1$ embeddings. In every slot $t$, the input sequence requests an embedding that is not in the online policy's cache $\mathcal{C}_t$. Such an embedding exists because $|\mathcal{C}_t| \leq K$, and the sequence can be computed in advance by simulating the deterministic policy. By \eqref{eq:cache_dynamics}, $\mathcal{C}_t$ contains only embeddings of previously served inputs. Every such embedding is at distance $D$ from $\mathbf{p}_t$, so $f(\mathbf{p}_t, \mathcal{C}_t) \geq D$ for all $t$. Construct $\{\mathcal{C}_t^*\}$ by B\'el\'ady's rule~\cite{belady1966study}, which is the optimal offline eviction rule in this uniform-cost instance~\cite{mattson1970evaluation}. That is, set $\Identity_t^* = 1$ exactly when $\mathbf{p}_t \notin \mathcal{C}_t^*$, which defines a \emph{miss}. Upon a miss with a full cache, evict the embedding in $\mathcal{C}_t^* \cup \{\mathbf{p}_t\}$ whose next request is farthest in the future (or an embedding that is never requested again, if any). We claim that, after the cache is full, consecutive misses are at least $K+1$ slots apart. Indeed, consider a miss at slot $t$ with a full cache, where the evicted embedding $\mathbf{q}$ has the latest next-request time $\tau_{\mathbf{q}} > t$ among $\mathcal{C}_t^* \cup \{\mathbf{p}_t\}$. After this slot, $\mathbf{q}$ is the only embedding absent from the cache, and the cache does not change until the next miss, which therefore occurs at slot $\tau_{\mathbf{q}}$ (if $\tau_{\mathbf{q}} = \infty$, there is no further miss). If $\tau_{\mathbf{q}} < \infty$, then, since $\mathbf{q}$ has the latest next-request time, each of the $K$ cached embeddings has a finite next-request time that is at most $\tau_{\mathbf{q}}$. These next-request times are pairwise distinct (each slot requests a single embedding), they exceed $t$, and none of these times equals $\tau_{\mathbf{q}}$ (slot $\tau_{\mathbf{q}}$ requests $\mathbf{q}$). Hence the $K$ next-request times are in distinct slots strictly between $t$ and $\tau_{\mathbf{q}}$, so $\tau_{\mathbf{q}} \geq t + K + 1$, which proves the claim. We now count the misses. Before the cache is full, each miss inserts an embedding without eviction, so there are at most $K$ such misses. After the cache is full, consecutive misses are at least $K + 1$ slots apart by the claim, so there are at most $1 + \frac{T-1}{K+1} \leq 1 + \frac{T}{K+1}$ such misses within the horizon. In total, there are at most $(K+1) + \frac{T}{K+1}$ misses. In every non-miss slot, $\mathbf{p}_t \in \mathcal{C}_t^*$ gives $f(\mathbf{p}_t, \mathcal{C}_t^*) = 0$, so the summand in \eqref{eq:mismatch_lower_bound} equals $\left(f(\mathbf{p}_t, \mathcal{C}_t)\right)_+ = f(\mathbf{p}_t, \mathcal{C}_t) \geq D$, and there are at least $T - \frac{T}{K+1} - (K+1)$ such slots. Summing over these slots and dividing by $T$ gives \eqref{eq:mismatch_lower_bound}.
\end{proof}

\begin{remark}[Objective gap under a binding budget]
\label{remark:objective_gap}
Suppose, in addition to the setting of Theorem~\ref{thm:mismatch_impossibility}, that $\overline{g} < G_0$ and $T \geq 2W$, with $K + 1 \geq \frac{2G_1}{\overline{g}}$ and $W \geq \frac{2G_1(K+2)}{\overline{g}}$. Then, on the input sequence constructed above, every deterministic online policy satisfying the budget constraint \eqref{eq:problem:constraint} has a time-averaged objective of at least $D\left(1 - \frac{\overline{g}}{G_0}\right)$, while some policy in $\Pi_W$ has a time-averaged objective of at most $\frac{DW}{T}$. Hence the optimality gap of every budget-feasible deterministic online policy is at least $D\left(1 - \frac{\overline{g}}{G_0}\right) - \frac{DW}{T}$.
\end{remark}
The condition $\overline{g} < G_0$ replaces the condition $\overline{g} \geq G_0$ of Assumption~\ref{assumption:bounded_quantities}, and it is what makes the budget bind, since a policy can then no longer query in every slot. The remaining bounds of Assumption~\ref{assumption:bounded_quantities} are kept. To justify the remark, first consider any deterministic online policy that satisfies \eqref{eq:problem:constraint}, and let the input sequence be the sequence constructed for this policy in the proof of Theorem~\ref{thm:mismatch_impossibility}. On this sequence, $f(\mathbf{p}_t, \mathcal{C}_t) \geq D$ in every slot, so the objective is at least $D \cdot \frac{1}{T}\sum_{t=1}^T \Expectbracket{1 - \Identity_t}$. Since every query costs at least $G_0$, the constraint \eqref{eq:problem:constraint} gives
\begin{align*}
    \frac{G_0}{T} \sum_{t=1}^T \Expectbracket{\Identity_t} \leq \frac{1}{T}\sum_{t=1}^T \Expectbracket{\Identity_t\, g(\ell_t)} \leq \overline{g},
\end{align*}
i.e., $\frac{1}{T}\sum_{t=1}^T \Expectbracket{\Identity_t} \leq \frac{\overline{g}}{G_0}$, and the lower bound $D\left(1 - \frac{\overline{g}}{G_0}\right)$ on the objective follows.

For the upper bound of the reference, use the B\'el\'ady policy from the proof above in every frame except the last frame, and set $\Identity_t^* = 0$ throughout the last frame. In any frame, there are at most $\frac{W}{K+1} + 1$ misses that occur after the reference cache is full, since such misses are at least $K+1$ slots apart (see the proof above), and at most $K+1$ misses that fill the cache. Each miss costs at most $G_1$. The conditions $K+1 \geq \frac{2G_1}{\overline{g}}$ and $W \geq \frac{2G_1(K+2)}{\overline{g}}$ give
\begin{align*}
    G_1\left(\frac{W}{K+1} + K + 2\right) \leq \frac{\overline{g}W}{2} + \frac{\overline{g}W}{2} = \overline{g}W,
\end{align*}
so the per-frame budget \eqref{eq:frame_budget} holds in every full frame, and it holds trivially in the query-free last frame. The per-slot objective is zero in every full frame (a hit gives $f = 0$, and a miss has $\Identity_t^* = 1$, so $(1 - \Identity_t^*)f(\mathbf{p}_t, \mathcal{C}_t^*) = 0$ either way), and it is at most $D$ in each of the at most $W$ slots of the last frame. The reference cache is nonempty in the last frame because $T \geq 2W$ guarantees that the horizon contains a full frame, whose first slot is a miss that inserts an item. For a nonempty cache, $f(\mathbf{p}_t, \mathcal{C}_t^*) \leq D$ holds since all pairwise distances equal $D$. This gives the objective bound $\frac{DW}{T}$.\qed

\subsection{Proofs of Theorem~\ref{thm:optimality_gap_final} and Corollary~\ref{cor:asymptotic_optimality}}
\label{appendix:proof_thm:optimality_gap_final}
Let $\pi^* \in \Pi_W$ be an optimal offline policy attaining $y_W^*$ in \eqref{eq:benchmark_value}, so that $y_{\pi^*} = y_W^*$ in Theorem~\ref{thm:optimality_gap_intermediate}. The minimum in \eqref{eq:benchmark_value} is attained, because for each realized input sequence the number of decision sequences is finite (at most $2$ query choices and at most $K+1$ eviction choices per slot). Hence a pathwise minimizer exists and defines a policy in $\Pi_W$. We bound each term of \eqref{eq:thm2_bound} in turn.

First, for the cost-estimation term, the prefactor satisfies $\frac{2\Phi}{V} \leq \frac{2D}{G_0} + 2G_1 = \mathcal{O}(1)$ for $V \geq 1$, so multiplying the bound of Lemma~\ref{lemma:bound_cost_estimation_error} by this prefactor gives
\begin{align*}
    \frac{2\Phi}{VT} \sum_{t=1}^{T}\Expectbracket{\mathds{1}\{0 \!<\! Q_t \!\leq\! \Phi\}\left|\hat{g}_t \!-\! g_t \right|} \leq \mathcal{O}\left(\sqrt{h^*} + \frac{V}{\sqrt{T}}\right).
\end{align*}

Second, for the cache-mismatch term, we assume that $T \geq K_\mathrm{s}$. Otherwise, $M_T = T$ (each of the first $K_\mathrm{s}$ slots is a sampling slot), and the term $\mathcal{O}(\frac{M_T}{T}) = \mathcal{O}(1)$ on the right absorbs the left side of \eqref{eq:optimality_gap_final}, whose value is at most $D$. For $T \geq K_\mathrm{s}$, we have $K_\mathrm{s} \leq M_T$, and we split the time average. Each of the first $K_\mathrm{s}$ slots (before the sample segment is full) has mismatch at most $D$, by Assumption~\ref{assumption:bounded_quantities} for $t \geq 2$ (the cache is then nonempty) and by the convention stated after Theorem~\ref{thm:optimality_gap_intermediate} for $t = 1$. These slots therefore contribute at most $\frac{DK_\mathrm{s}}{T} \leq \frac{DM_T}{T}$, which is absorbed in the $\mathcal{O}(\frac{M_T}{T})$ term. Every slot $t > K_\mathrm{s}$ has mismatch at most $\mathcal{O}(\hat{q}(\sqrt{K}) + D/\sqrt{K})$ by Lemma~\ref{lemma:bound_cache_error}.

Substituting these two bounds and the definition of $E_T$ into \eqref{eq:thm2_bound} and collecting $\frac{G_1^2}{2V} = \mathcal{O}(\frac{1}{V})$, $\frac{WG_1^2}{V} = \mathcal{O}(\frac{W}{V})$, and $E_T = \mathcal{O}(\frac{M_T}{T} + \frac{M_T^2 + W^2}{VT})$ yields \eqref{eq:optimality_gap_final}.
\qed

\medskip
\noindent\emph{Proof of Corollary~\ref{cor:asymptotic_optimality}.} We first verify that $M_T = \mathcal{O}(\sqrt{T})$ for the concrete schedule of Section~\ref{sec:online_algorithm:steps:cache_update} with any fixed $K$. After the warm-up, the $j$-th scheduled sampling slot is $\tau_j = K_\mathrm{s} + j\Delta + \frac{j(j-1)}{2}$ (summing the gaps $\Delta, \Delta+1, \ldots, \Delta+j-1$), so $\tau_j \geq \frac{j(j-1)}{2}$, and $\tau_j \leq T$ implies $j \leq 1 + \sqrt{2T}$. Hence $M_T \leq K_\mathrm{s} + 1 + \sqrt{2T} = \mathcal{O}(\sqrt{T})$.

Now substitute $V = T^{\sfrac{1}{4}}$ and $W = o(T^{\sfrac{1}{4}})$ into \eqref{eq:optimality_gap_final} term by term. We have $\frac{1}{V} = T^{-\sfrac{1}{4}}$, $\frac{V}{\sqrt{T}} = T^{\sfrac{1}{4} - \sfrac{1}{2}} = T^{-\sfrac{1}{4}}$, and $\frac{M_T^2}{VT} = \mathcal{O}\left(\frac{T}{T^{\sfrac{1}{4}}\, T}\right) = \mathcal{O}(T^{-\sfrac{1}{4}})$. The frame term is $\frac{W}{V} = \mathcal{O}(WT^{-\sfrac{1}{4}})$. The remaining terms are of lower order, since $\frac{M_T}{T} = \mathcal{O}(T^{-\sfrac{1}{2}})$ and $\frac{W^2}{VT} = W \cdot \frac{W}{T^{\sfrac{5}{4}}} = \mathcal{O}(WT^{-\sfrac{1}{4}})$ using $W = o(T^{\sfrac{1}{4}}) \leq \mathcal{O}(T)$. Summing all of these terms gives the $\mathcal{O}\big((1+W)T^{-\sfrac{1}{4}}\big)$ rate in \eqref{eq:asymptotic_gap}. The cache term $\mathcal{O}(\hat{q}(\sqrt{K}) + D/\sqrt{K})$ and the term $\sqrt{h^*}$ do not depend on $T$ and form the floor.
\qed

\section{Evaluation of the Cost Model}
\label{appendix:cost}
The cost model discussed after Assumption~\ref{assumption:cost_model} is evaluated in this appendix on the measured energy of each dataset.

\emph{Other factors of the cost.} On the generative tasks, the output length explains a large part of the cost that the input length does not explain, as shown in Table~\ref{tab:cost_factors}. For SAMSum and WMT14, a least-squares fit on both lengths has a smaller root-mean-square error than a fit on the input length alone. On Banking77, the output is a short label, so neither length explains the cost. The output length is unknown at decision time, so its effect remains in the prediction error of our predictor.

\begin{table}[H]
    \caption{Pearson correlation of the measured energy with the input and output lengths and root-mean-square error of least-squares fits of the energy on these lengths}
    \label{tab:cost_factors}
    \centering
    \footnotesize
    \setlength{\tabcolsep}{3pt}
    \renewcommand{\arraystretch}{1.1}
    \begin{tabular}{l|c|c|c}
        \thickhline
        \textbf{Quantity} & \textbf{Banking77} & \textbf{SAMSum} & \textbf{WMT14} \\
        \thickhline
        Correlation with input length & $0.03$ & $0.66$ & $0.93$ \\
        Correlation with output length & $-0.11$ & $0.95$ & $0.98$ \\
        Fit error on input length (J) & $91.1$ & $85.0$ & $68.8$ \\
        Fit error on both lengths (J) & $90.5$ & $36.5$ & $38.4$ \\
        \thickhline
    \end{tabular}
\end{table}

\emph{Other predictors.} Our linear predictor is compared in Table~\ref{tab:cost_predictors} with two variants of Algorithm~\ref{alg:mainAlg} that differ only in the predictor, over $5$ seeds. The length-agnostic predictor fixes $a_t = 0$ and learns only $b_t$. In contrast, the exact predictor uses the true cost $g(\ell_t)$ in the decision rule \eqref{eq:obj_online_solution}, which corresponds to $h^* = 0$. This predictor is not causal, since the output length and the serving conditions are unknown at decision time. The exact predictor therefore serves as a reference for the effect of the prediction error. All variants spend approximately the same energy, since the virtual queue uses the measured cost. We find that the exact predictor attains the lowest objective of \textbf{P1} on every dataset. The accuracy of the exact predictor is higher than that of our predictor on SAMSum and WMT14, and it is lower on Banking77. The length-agnostic predictor attains a lower accuracy than our predictor on SAMSum and WMT14, where the input length explains a part of the cost. On Banking77, where the input length does not explain the cost, the two predictors attain a similar accuracy.

\begin{table*}[t]
    \caption{Accuracy (\%) and objective of \textbf{P1} with different cost predictors (mean $\pm$ standard deviation over $5$ seeds)}
    \label{tab:cost_predictors}
    \centering
    \footnotesize
    \setlength{\tabcolsep}{4pt}
    \renewcommand{\arraystretch}{1.1}
    \begin{tabular}{c|c|c|c|c|c|c|c}
        \thickhline
        \multirow{2}{*}{\textbf{Data}} & \multirow{2}{*}{\!$\overline{g}$ (J)\!} & \multicolumn{2}{c|}{\textbf{Linear (ours)}} & \multicolumn{2}{c|}{\textbf{Length-agnostic}} & \multicolumn{2}{c}{\textbf{Exact cost}} \\
        \cline{3-8}
        & & Acc. & Obj. & Acc. & Obj. & Acc. & Obj. \\
        \thickhline
        Banking77 & $50$ & $\mathbf{48.5}${\scriptsize $\pm 1.3$} & $1.89${\scriptsize $\pm 0.04$} & $48.3${\scriptsize $\pm 1.3$} & $1.90${\scriptsize $\pm 0.04$} & $45.8${\scriptsize $\pm 1.1$} & $\mathbf{1.74}${\scriptsize $\pm 0.03$} \\
         & $100$ & $\mathbf{57.2}${\scriptsize $\pm 1.3$} & $0.60${\scriptsize $\pm 0.04$} & $\mathbf{57.2}${\scriptsize $\pm 1.3$} & $0.61${\scriptsize $\pm 0.04$} & $56.1${\scriptsize $\pm 2.1$} & $\mathbf{0.51}${\scriptsize $\pm 0.01$} \\
        SAMSum & $100$ & $26.6${\scriptsize $\pm 0.1$} & $1.80${\scriptsize $\pm 0.04$} & $25.1${\scriptsize $\pm 0.2$} & $1.90${\scriptsize $\pm 0.02$} & $\mathbf{27.0}${\scriptsize $\pm 0.4$} & $\mathbf{1.69}${\scriptsize $\pm 0.02$} \\
         & $200$ & $34.0${\scriptsize $\pm 0.2$} & $0.74${\scriptsize $\pm 0.04$} & $33.1${\scriptsize $\pm 0.2$} & $0.83${\scriptsize $\pm 0.04$} & $\mathbf{34.5}${\scriptsize $\pm 0.2$} & $\mathbf{0.66}${\scriptsize $\pm 0.02$} \\
        WMT14 & $100$ & $29.7${\scriptsize $\pm 0.5$} & $2.28${\scriptsize $\pm 0.04$} & $27.9${\scriptsize $\pm 0.8$} & $2.53${\scriptsize $\pm 0.06$} & $\mathbf{30.5}${\scriptsize $\pm 0.5$} & $\mathbf{2.18}${\scriptsize $\pm 0.03$} \\
         & $200$ & $38.9${\scriptsize $\pm 0.5$} & $1.01${\scriptsize $\pm 0.04$} & $37.0${\scriptsize $\pm 0.5$} & $1.27${\scriptsize $\pm 0.04$} & $\mathbf{39.4}${\scriptsize $\pm 0.6$} & $\mathbf{0.95}${\scriptsize $\pm 0.04$} \\
        \thickhline
    \end{tabular}
\end{table*}

\emph{Load-dependent cost.} Batching, concurrency, and the GPU frequency change the cost of the same request over time. These effects are modeled by multiplying the measured cost of the request at slot $t$ by $m_t := \exp(\kappa z_t - \kappa^2/2)$, where $\kappa \geq 0$ is the strength of the load variation. The load $z_t$ follows $z_{t+1} = 0.99\, z_t + \sqrt{1 - 0.99^2}\, w_t$ with independent standard normal $w_t$ and a standard normal $z_1$. Hence $z_t$ has unit variance, $\mathbb{E}[m_t] = 1$, and the load varies on a time scale of approximately $100$ requests. The predictor of Algorithm~\ref{alg:mainAlg} does not observe $m_t$, so the noise is no longer a martingale-difference sequence, and Assumption~\ref{assumption:cost_model} does not hold. The results over $10$ seeds are reported in Table~\ref{tab:load}. We find that our method attains the highest accuracy for every $\kappa$, with an average energy of at most $101.1$~J at the budget of $100$~J. The energy of the adaptive baseline has a larger standard deviation across seeds, which reaches $12.5$~J. For a large $\kappa$ on Banking77, our method spends less than the budget, since large values of the measured cost increase the virtual queue. The longer queue then reduces the number of queries until the queue decreases again.

\begin{table}[H]
    \caption{Accuracy (\%) and energy (J) with a load-dependent cost multiplier of strength $\kappa$ at $\overline{g}=100$~J (mean $\pm$ standard deviation over $10$ seeds)}
    \label{tab:load}
    \centering
    \footnotesize
    \setlength{\tabcolsep}{2pt}
    \renewcommand{\arraystretch}{1.1}
    \begin{tabular}{c|c|c|c|c|c}
        \thickhline
        \multirow{2}{*}{\textbf{Data}} & \multirow{2}{*}{$\kappa$} & \multicolumn{2}{c|}{\textbf{Proposed}} & \multicolumn{2}{c}{\textbf{Adaptive}} \\
        \cline{3-6}
        & & Acc. & Energy & Acc. & Energy \\
        \thickhline
        Bank.77 & $0$ & $\mathbf{57.0}${\scriptsize $\pm 1.4$} & $100.8${\scriptsize $\pm 0.1$} & $56.5${\scriptsize $\pm 1.3$} & $99.3${\scriptsize $\pm 1.4$} \\
         & $0.25$ & $\mathbf{56.6}${\scriptsize $\pm 1.1$} & $100.2${\scriptsize $\pm 0.4$} & $55.2${\scriptsize $\pm 1.5$} & $100.4${\scriptsize $\pm 3.6$} \\
         & $0.5$ & $\mathbf{56.0}${\scriptsize $\pm 1.1$} & $94.5${\scriptsize $\pm 3.8$} & $53.4${\scriptsize $\pm 2.7$} & $97.6${\scriptsize $\pm 6.3$} \\
         & $1$ & $\mathbf{55.6}${\scriptsize $\pm 1.1$} & $78.1${\scriptsize $\pm 8.1$} & $53.0${\scriptsize $\pm 1.8$} & $93.0${\scriptsize $\pm 10.5$} \\
        WMT14 & $0$ & $\mathbf{29.6}${\scriptsize $\pm 0.7$} & $101.0${\scriptsize $\pm 0.2$} & $26.9${\scriptsize $\pm 0.5$} & $99.9${\scriptsize $\pm 4.3$} \\
         & $0.25$ & $\mathbf{29.5}${\scriptsize $\pm 1.4$} & $101.0${\scriptsize $\pm 0.2$} & $26.4${\scriptsize $\pm 1.4$} & $98.1${\scriptsize $\pm 4.7$} \\
         & $0.5$ & $\mathbf{30.6}${\scriptsize $\pm 2.5$} & $101.1${\scriptsize $\pm 0.2$} & $26.4${\scriptsize $\pm 1.3$} & $100.6${\scriptsize $\pm 5.6$} \\
         & $1$ & $\mathbf{33.8}${\scriptsize $\pm 4.0$} & $96.4${\scriptsize $\pm 4.4$} & $27.1${\scriptsize $\pm 4.4$} & $101.6${\scriptsize $\pm 12.5$} \\
        \thickhline
    \end{tabular}
\end{table}

\section{Closed-Form Bound on the Cache-Mismatch Floor}
\label{appendix:closed_form}
The empirical quantization error \eqref{eq:quantization_error} admits a closed-form upper bound that uses only boundedness. Here we use the $\ell^2$ distance and the property that the embedding set itself has diameter at most $D$, which is slightly stronger than the bound $f(\mathbf{p}_t, \mathcal{C}_t) \leq D$ of Assumption~\ref{assumption:bounded_quantities} and equally natural. For example, both bounds hold with $D = 2$ for unit-normalized embeddings. Since the embeddings are in a set of diameter at most $D$, they fit in a cube of side $D$. Split each side of this cube into $n := \lfloor m^{1/d} \rfloor$ equal parts, which partitions the cube into $n^d \leq \lfloor m \rfloor$ congruent sub-cubes of side $D/n$, and place a reference point at the center of each sub-cube. Every embedding is then within half a sub-cube diagonal of some reference point, so
\begin{align}
    \hat{q}(m) \leq \frac{\sqrt{d}}{2}\cdot\frac{D}{\lfloor m^{1/d}\rfloor} = \mathcal{O}\left(D\, m^{-1/d}\right).
    \label{eq:covering_bound}
\end{align}
Substituting \eqref{eq:covering_bound} with $m = \sqrt{K}$ into Corollary~\ref{cor:asymptotic_optimality} and noting that $D/\sqrt{K} = \mathcal{O}(D\,K^{-1/(2d)})$ for $d \geq 1$ immediately gives the following assumption-free optimality gap. The worst-case rate $\mathcal{O}(D\,K^{-1/(2d)})$ degrades with the dimension $d$, which is why the main text retains the data-dependent floor $\hat{q}(\sqrt{K})$.
\begin{corollary}[Closed-form optimality gap]
\label{cor:closed_form_gap}
Under the parameter choice of Corollary~\ref{cor:asymptotic_optimality}, using, in place of the data-dependent $\hat{q}(\cdot)$, only the diameter bound on the embedding set stated above,
\begin{align*}
    &\frac{1}{T}\sum_{t=1}^T \Expectbracket{(1-\Identity_t) f(\mathbf{p}_t, \mathcal{C}_t)} \\
    &\quad \leq y_W^* + \mathcal{O}\!\left(\frac{1+W}{T^{\sfrac{1}{4}}}\right) + \mathcal{O}\!\left(\sqrt{h^*} + D\,K^{-1/(2d)}\right).
\end{align*}
\end{corollary}

\section{Overhead Under Short Horizons}
\label{appendix:short}
The overhead of the sampling phase discussed in Section~\ref{sec:analysis:discussion} is measured in this appendix for short horizons. Every method is run on prefixes of the request stream of length $T$ over $10$ seeds, where each $T$ uses its own sampled multiset of requests. The share of the energy that Algorithm~\ref{alg:mainAlg} spends on the forced queries at the sampling slots is given in Table~\ref{tab:short}. The average energy per request and the accuracy are also reported in the table. For comparison, the adaptive baseline is included together with a single-segment variant, which uses the same decision rule with an LRU cache of capacity $K$ and has no sample segment.

\begin{table*}[t]
    \caption{Overhead of the sampling phase and accuracy for short horizons $T$ (mean $\pm$ standard deviation over $10$ seeds)}
    \label{tab:short}
    \centering
    \footnotesize
    \setlength{\tabcolsep}{4pt}
    \renewcommand{\arraystretch}{1.1}
    \begin{tabular}{l|c|c|c|c|c|c|c}
        \thickhline
        \multirow{2}{*}{\textbf{Data and budget}} & \multirow{2}{*}{$T$} & \textbf{Sampling energy} & \multicolumn{2}{c|}{\textbf{Energy} (J)} & \multicolumn{3}{c}{\textbf{Accuracy} (\%)} \\
        \cline{4-8}
        & & \textbf{share} (\%) & Proposed & Adaptive & Proposed & Single segment & Adaptive \\
        \thickhline
        Banking77, $50$~J & $250$ & $43.8${\scriptsize $\pm 2.9$} & $52.5${\scriptsize $\pm 2.0$} & $46.0${\scriptsize $\pm 2.5$} & $54.7${\scriptsize $\pm 6.5$} & $\mathbf{55.3}${\scriptsize $\pm 6.0$} & $46.2${\scriptsize $\pm 5.4$} \\
         & $500$ & $23.2${\scriptsize $\pm 1.4$} & $53.7${\scriptsize $\pm 0.5$} & $48.6${\scriptsize $\pm 3.5$} & $51.3${\scriptsize $\pm 4.0$} & $\mathbf{52.7}${\scriptsize $\pm 4.8$} & $47.5${\scriptsize $\pm 4.7$} \\
         & $1{,}000$ & $12.8${\scriptsize $\pm 0.5$} & $52.1${\scriptsize $\pm 0.2$} & $50.3${\scriptsize $\pm 4.1$} & $48.5${\scriptsize $\pm 2.7$} & $\mathbf{50.4}${\scriptsize $\pm 2.4$} & $47.1${\scriptsize $\pm 2.7$} \\
         & $2{,}000$ & $6.7${\scriptsize $\pm 0.2$} & $51.3${\scriptsize $\pm 0.1$} & $50.0${\scriptsize $\pm 2.1$} & $48.4${\scriptsize $\pm 2.8$} & $\mathbf{49.3}${\scriptsize $\pm 2.6$} & $47.7${\scriptsize $\pm 2.1$} \\
         & $3{,}000$ & $4.5${\scriptsize $\pm 0.2$} & $50.9${\scriptsize $\pm 0.1$} & $49.8${\scriptsize $\pm 1.7$} & $48.4${\scriptsize $\pm 1.9$} & $\mathbf{49.4}${\scriptsize $\pm 1.9$} & $47.7${\scriptsize $\pm 1.7$} \\
        \hline
        WMT14, $100$~J & $250$ & $60.6${\scriptsize $\pm 6.2$} & $104.1${\scriptsize $\pm 1.0$} & $90.7${\scriptsize $\pm 9.1$} & $35.7${\scriptsize $\pm 1.6$} & $\mathbf{35.9}${\scriptsize $\pm 1.5$} & $29.6${\scriptsize $\pm 2.0$} \\
         & $500$ & $32.3${\scriptsize $\pm 2.2$} & $102.4${\scriptsize $\pm 0.6$} & $102.4${\scriptsize $\pm 6.6$} & $33.1${\scriptsize $\pm 1.2$} & $\mathbf{33.9}${\scriptsize $\pm 1.4$} & $30.2${\scriptsize $\pm 1.6$} \\
         & $1{,}000$ & $17.6${\scriptsize $\pm 0.9$} & $101.4${\scriptsize $\pm 0.1$} & $99.3${\scriptsize $\pm 5.0$} & $\mathbf{30.9}${\scriptsize $\pm 1.0$} & $30.8${\scriptsize $\pm 1.2$} & $28.2${\scriptsize $\pm 1.2$} \\
         & $1{,}500$ & $11.6${\scriptsize $\pm 0.6$} & $101.0${\scriptsize $\pm 0.2$} & $99.9${\scriptsize $\pm 4.3$} & $\mathbf{29.6}${\scriptsize $\pm 0.7$} & $29.5${\scriptsize $\pm 0.7$} & $26.9${\scriptsize $\pm 0.5$} \\
        \thickhline
    \end{tabular}
\end{table*}

We find that the forced queries take a large share of the energy for the shortest horizons. The share decreases approximately as $1/T$, because $M_T \leq K_\mathrm{s} + 1$ for these horizons, while the total energy grows with $T$. These queries are not wasted, because each forced query serves its own request with the LLM output and inserts the response into the cache. Accordingly, the accuracy of Algorithm~\ref{alg:mainAlg} is within a standard deviation of that of the single-segment variant at every horizon, and it is higher than that of the adaptive baseline. Algorithm~\ref{alg:mainAlg} spends more energy than the adaptive baseline at the shortest horizons, e.g., $52.5 \pm 2.0$~J against $46.0 \pm 2.5$~J at $T = 250$ on Banking77. The average energy of Algorithm~\ref{alg:mainAlg} is at most $53.7 \pm 0.5$~J at the budget of $50$~J and at most $104.1 \pm 1.0$~J at the budget of $100$~J. The excess over the budget decreases as $T$ grows from $500$, which is consistent with the term $\frac{K(G_1 - G_0)}{T}$ of Corollary~\ref{cor:constraint_violation_bound}. For a deployment with a short horizon, the cache size can be reduced so that the warm-up uses a smaller share of the budget, as discussed in Section~\ref{sec:analysis:discussion}.

\section{Results Without Synthetic Duplication}
\label{appendix:unmodified}
To complement the main experiments, which use the controlled near-duplicate construction of Section~\ref{subsec:experiment_setup}, results with the synthetic exact-duplication step removed are reported in Table~\ref{tab:unmodified}. For Banking77, which uses no rephrasing, this is the fully raw benchmark. In WMT14 and SAMSum the synthetically added rephrasings remain and only the exact duplicates are removed, so exact repetition is absent while semantic similarity is still present. Once exact duplicates are removed, exact caching decreases to approximately the accuracy of no caching, whereas our \emph{similarity}-based method remains the best at every binding budget by exploiting the naturally occurring semantic similarity among queries. At the highest budgets the gaps narrow, and on Banking77 at $\overline{g}=150$~J all methods coincide. All methods stay within the budget according to the measured per-input energy, which is omitted for brevity.

\begin{table}[H]
    \caption{Inference accuracy with the synthetic exact-duplication step removed.}
    \label{tab:unmodified}
    \centering
    \footnotesize
    \setlength{\tabcolsep}{2pt}
    \renewcommand{\arraystretch}{1.1}
    \begin{tabular}{c|c|c|c|c|c|c}
        \thickhline
        \textbf{Data} & \!\!$\overline{g}$ \textbf{(J)}\!\! & \textbf{Proposed} & \!\!\textbf{Adaptive}\!\! & \textbf{Simil.} & \textbf{Exact} & \!\!\textbf{No cache}\!\! \\
        \thickhline
        \multirow{4}{*}{\!\!WMT14\!\!} & $50$  & $\mathbf{19.5}${\scriptsize $\pm0.5$} & $17.5${\scriptsize $\pm0.9$} & $16.5${\scriptsize $\pm0.3$} & $6.1${\scriptsize $\pm0.3$} & $6.8${\scriptsize $\pm0.3$} \\
        & $100$ & $\mathbf{26.1}${\scriptsize $\pm0.4$} & $22.8${\scriptsize $\pm1.0$} & $21.6${\scriptsize $\pm0.2$} & $12.5${\scriptsize $\pm0.5$} & $13.1${\scriptsize $\pm0.2$} \\
        & $200$ & $\mathbf{35.9}${\scriptsize $\pm0.4$} & $33.0${\scriptsize $\pm1.1$} & $30.0${\scriptsize $\pm0.5$} & $25.1${\scriptsize $\pm0.6$} & $24.9${\scriptsize $\pm0.5$} \\
        & $300$ & $\mathbf{42.8}${\scriptsize $\pm0.4$} & $41.4${\scriptsize $\pm1.2$} & $39.8${\scriptsize $\pm0.4$} & $38.3${\scriptsize $\pm0.6$} & $37.2${\scriptsize $\pm0.6$} \\
        \thickhline
        \multirow{4}{*}{\!\!SAMSum\!\!} & $50$  & $\mathbf{19.1}${\scriptsize $\pm0.4$} & $16.9${\scriptsize $\pm0.4$} & $16.4${\scriptsize $\pm0.5$} & $5.7${\scriptsize $\pm0.3$} & $6.3${\scriptsize $\pm0.2$} \\
        & $100$ & $\mathbf{23.7}${\scriptsize $\pm0.5$} & $21.8${\scriptsize $\pm0.3$} & $20.9${\scriptsize $\pm0.3$} & $11.8${\scriptsize $\pm0.4$} & $12.2${\scriptsize $\pm0.2$} \\
        & $200$ & $\mathbf{31.3}${\scriptsize $\pm0.1$} & $29.7${\scriptsize $\pm0.3$} & $28.3${\scriptsize $\pm0.3$} & $23.3${\scriptsize $\pm0.4$} & $23.1${\scriptsize $\pm0.2$} \\
        & $300$ & $37.3${\scriptsize $\pm0.1$} & $\mathbf{37.4}${\scriptsize $\pm0.1$} & $36.3${\scriptsize $\pm0.3$} & $35.3${\scriptsize $\pm0.3$} & $35.0${\scriptsize $\pm0.2$} \\
        \thickhline
        \multirow{4}{*}{\!\!Bank.77\!\!} & $25$  & $\mathbf{41.5}${\scriptsize $\pm1.1$} & $40.1${\scriptsize $\pm0.9$} & $36.1${\scriptsize $\pm0.7$} & $10.2${\scriptsize $\pm0.4$} & $10.7${\scriptsize $\pm0.6$} \\
        & $50$  & $\mathbf{47.2}${\scriptsize $\pm1.1$} & $46.9${\scriptsize $\pm1.4$} & $41.7${\scriptsize $\pm0.6$} & $21.1${\scriptsize $\pm0.8$} & $21.1${\scriptsize $\pm0.6$} \\
        & $100$ & $\mathbf{56.0}${\scriptsize $\pm0.8$} & $54.5${\scriptsize $\pm0.8$} & $50.5${\scriptsize $\pm0.4$} & $41.5${\scriptsize $\pm0.9$} & $41.2${\scriptsize $\pm0.6$} \\
        & $150$ & $58.5${\scriptsize $\pm0.1$} & $\mathbf{58.6}${\scriptsize $\pm0.1$} & $\mathbf{58.6}${\scriptsize $\pm0.1$} & $\mathbf{58.6}${\scriptsize $\pm0.1$} & $\mathbf{58.6}${\scriptsize $\pm0.1$} \\
        \thickhline
    \end{tabular}
\end{table}

\emph{Fully natural workloads.} The WMT14 and SAMSum workloads above still contain the synthetic rephrasings. Results on the original test inputs only, without any duplication or rephrasing, are reported in Table~\ref{tab:raw}. The horizon is $T = 1{,}500$ for WMT14 and $T = 800$ for SAMSum, which has $819$ original test inputs. We find that exact caching attains an accuracy similar to that of no caching, since the inputs do not repeat. At the same budget, our method attains the highest accuracy, since it exploits the semantic similarity among the original inputs.

\begin{table}[H]
    \caption{Inference accuracy on the original test inputs without any duplication or rephrasing (mean $\pm$ standard deviation over $5$ seeds)}
    \label{tab:raw}
    \centering
    \footnotesize
    \setlength{\tabcolsep}{2pt}
    \renewcommand{\arraystretch}{1.1}
    \begin{tabular}{c|c|c|c|c|c|c}
        \thickhline
        \textbf{Data} & \!\!$\overline{g}$ \textbf{(J)}\!\! & \textbf{Proposed} & \!\!\textbf{Adaptive}\!\! & \textbf{Simil.} & \textbf{Exact} & \!\!\textbf{No cache}\!\! \\
        \thickhline
        WMT14 & $50$ & $\mathbf{20.7}${\scriptsize $\pm 0.2$} & $18.6${\scriptsize $\pm 0.5$} & $17.4${\scriptsize $\pm 0.3$} & $7.5${\scriptsize $\pm 0.4$} & $8.4${\scriptsize $\pm 0.4$} \\
         & $100$ & $\mathbf{29.2}${\scriptsize $\pm 0.2$} & $25.1${\scriptsize $\pm 1.2$} & $24.1${\scriptsize $\pm 0.4$} & $15.8${\scriptsize $\pm 0.6$} & $16.3${\scriptsize $\pm 0.5$} \\
         & $200$ & $\mathbf{42.1}${\scriptsize $\pm 0.4$} & $38.7${\scriptsize $\pm 1.7$} & $35.5${\scriptsize $\pm 0.3$} & $31.3${\scriptsize $\pm 0.5$} & $31.0${\scriptsize $\pm 0.4$} \\
         & $300$ & $\mathbf{51.3}${\scriptsize $\pm 0.4$} & $50.0${\scriptsize $\pm 0.6$} & $48.4${\scriptsize $\pm 0.4$} & $47.4${\scriptsize $\pm 0.5$} & $46.5${\scriptsize $\pm 0.3$} \\
        SAMSum & $50$ & $\mathbf{18.0}${\scriptsize $\pm 0.5$} & $16.6${\scriptsize $\pm 0.2$} & $16.0${\scriptsize $\pm 0.6$} & $5.8${\scriptsize $\pm 0.2$} & $6.6${\scriptsize $\pm 0.5$} \\
         & $100$ & $\mathbf{24.0}${\scriptsize $\pm 0.4$} & $20.9${\scriptsize $\pm 0.6$} & $21.0${\scriptsize $\pm 0.4$} & $12.1${\scriptsize $\pm 0.4$} & $12.9${\scriptsize $\pm 0.5$} \\
         & $200$ & $\mathbf{33.3}${\scriptsize $\pm 0.3$} & $30.2${\scriptsize $\pm 0.6$} & $29.5${\scriptsize $\pm 0.2$} & $24.9${\scriptsize $\pm 0.4$} & $24.7${\scriptsize $\pm 0.6$} \\
         & $300$ & $\mathbf{40.3}${\scriptsize $\pm 0.2$} & $39.4${\scriptsize $\pm 0.5$} & $38.8${\scriptsize $\pm 0.4$} & $37.8${\scriptsize $\pm 0.3$} & $36.9${\scriptsize $\pm 0.4$} \\
        \thickhline
    \end{tabular}
\end{table}

\section{Experimental Setup Details}
\label{appendix:setup}
This appendix expands on the core setup of Section~\ref{subsec:experiment_setup}.

\emph{Hardware and energy measurement.} The \mbox{Phi-3-mini} model and the embedding model run on a machine with an Intel Core i9-10900X CPU @ 3.70\,GHz and an NVIDIA RTX 3090 GPU, which represents an edge server. Per-request energy is measured by programmatically calling \texttt{nvidia-smi} for GPU power and the \texttt{psutil} library for CPU power, which is estimated from the utilization percentage. The power is then multiplied by the measurement interval. We use a general-purpose LLM with only light prompting so that it understands each task, which reflects the common practice of calling a standard model through a shared API. The accuracy of this LLM is therefore not comparable to that of task-specific fine-tuned models and could be improved with a larger LLM, which our edge hardware cannot support because of its limited resources.

\emph{Dataset construction.} For WMT14 and SAMSum we simulate recurring similar inputs by duplicating each original input/output pair and supplementing it with a rephrased version of the pair. The larger Banking77 dataset already contains many similar queries, so we only duplicate its originals and add no rephrased points. This duplication mainly avoids the degenerate case where the exact-caching baseline is completely useless. As noted in Section~\ref{subsec:experiment_setup}, the construction is conservative for our method. The exact duplicates benefit the exact-caching baseline the most, whereas only the rephrased non-identical queries can be served by similarity caching. Banking77 also contains paraphrased queries across its $77$ intents. The inputs are then randomly sampled from each dataset, and the number of processed inputs $T$ is set by each dataset's size. Results without the duplication step are reported in Appendix~\ref{appendix:unmodified}.

\emph{Hyperparameters.} We use the cache size $K=100$ and the projection-set parameters $A_0 = B_0 = 0$, $A_1 = 3$, and $B_1 = 500$. The initial values are $a_1 = 0.5$ and $b_1 = 200$. For the cost-estimation gradient descent we use separate step sizes for the two parameters, namely $\eta_{t,a} = 10^{-6}$ and $\eta_{t,b} = 10^{-3}$ for all $t$, because the sensitivities of $a$ and $b$ in the squared-error loss $h(\ell_t, a, b)$ differ greatly. These constant step sizes are an empirical choice that differs from the decreasing step size in the proof of Lemma~\ref{lemma:bound_cost_estimation_error}, and results with the step size of the proof are given in Appendix~\ref{appendix:alignment}. The control parameter is $V = 10^5$ and the main cache segment uses LRU eviction. All hyperparameters were chosen by only coarse tuning, and the same values are used across all datasets and budgets.

\section{Alignment Between the Theory and the Experiments}
\label{appendix:alignment}
The quantities of our analysis are related to the experimental workloads in this appendix. The experiments run Algorithm~\ref{alg:mainAlg} exactly as analyzed, including the two-segment cache with the sampling schedule \eqref{eq:sampling_schedule}. The decision rule \eqref{eq:obj_online_solution} and the projected gradient update \eqref{eq:cost_estimate_gradient_descent} are also those of the analysis. The arrival order in these experiments is a uniformly random permutation of the request multiset, which is the random-order model of Assumption~\ref{assumption:random_order}. The constants of the analysis measured on each dataset are listed in Table~\ref{tab:alignment}. The range of the true cost is used for $G_0$ and $G_1$ in the gap $\Delta$ of the sampling schedule. Assumption~\ref{assumption:bounded_quantities} is not met in every experiment, since some budgets are below the smallest true cost and the projection set of Appendix~\ref{appendix:setup} does not keep the predicted cost within this range.

\begin{table*}[t]
    \caption{Constants of the analysis measured on each dataset, where $c$ denotes the mean query cost}
    \label{tab:alignment}
    \centering
    \footnotesize
    \setlength{\tabcolsep}{6pt}
    \renewcommand{\arraystretch}{1.1}
    \begin{tabular}{l|c|c|c}
        \thickhline
        \textbf{Quantity} & \textbf{Banking77} & \textbf{SAMSum} & \textbf{WMT14} \\
        \thickhline
        Horizon $T$ & $3{,}000$ & $1{,}500$ & $1{,}500$ \\
        Mean query cost $c$ (J) & $141.0$ & $330.8$ & $368.1$ \\
        Range of the true cost (J) & $[80.2, 4802.1]$ & $[125.8, 961.6]$ & $[34.1, 1527.7]$ \\
        Maximum input length $\ell_\mathrm{max}$ & $368$ & $2{,}769$ & $506$ \\
        Embedding diameter $D$ & $8.82$ & $6.58$ & $8.99$ \\
        Pearson coefficient of $\ell_t$ and $g(\ell_t)$ & $0.03$ & $0.66$ & $0.93$ \\
        Linear-fit error $\sqrt{h^*}/c$ & $0.65$ & $0.26$ & $0.19$ \\
        Excitation constant $\lambda$ for $[\ell_t/\ell_\mathrm{max}, 1]^{\rm T}$ & $0.0087$ & $0.0121$ & $0.0148$ \\
        Coverage error $\hat{q}(\sqrt{K})/D$ (upper estimate) & $0.40$ & $0.45$ & $0.45$ \\
        Normalized control parameter $VD/c^2$ for $V = 10^5$ & $44.4$ & $6.0$ & $6.6$ \\
        $T^{\sfrac{1}{4}}$ (Corollary~\ref{cor:asymptotic_optimality}) & $7.40$ & $6.22$ & $6.22$ \\
        \thickhline
    \end{tabular}
\end{table*}

The linear-fit error is the root-mean-square residual of the least-squares fit of $g(\ell_t)$ on $[\ell_t, 1]$ over the dataset, which estimates $\sqrt{h^*}$ for stationary noise. The average distance to the nearest of the $10 = \sqrt{K}$ centers found by $k$-means over the dataset gives the coverage error, which upper-bounds $\hat{q}(\sqrt{K})$ in \eqref{eq:quantization_error}. On Banking77, the energy is nearly independent of the input length, because the output is a short label. The cost model of Assumption~\ref{assumption:cost_model} then holds with $a^\circ \approx 0$, and the variability of the cost enters $h^*$.

\emph{Control parameter.} Corollary~\ref{cor:asymptotic_optimality} prescribes $V = T^{\sfrac{1}{4}}$ for costs and distances measured in normalized units. The scale invariance shown in Appendix~\ref{appendix:edge} implies that a value $V$ in Joules and distance units corresponds to the normalized value $VD/c^2$. Here, costs are measured in units of $c$, and distances are measured in units of $D$. In these units, $V = 10^5$ corresponds to $6.0$ on SAMSum and $6.6$ on WMT14, which are close to $T^{\sfrac{1}{4}} = 6.22$ (Table~\ref{tab:alignment}). The normalized value on Banking77 is $44.4$ against $T^{\sfrac{1}{4}} = 7.40$, which is a constant multiple that the $\mathcal{O}(\cdot)$ analysis allows.

\emph{Parameter values from the analysis.} We also ran Algorithm~\ref{alg:mainAlg} with the parameter values from the analysis instead of our default values. The control parameter is $V = T^{\sfrac{1}{4}} c^2/D$, which equals $T^{\sfrac{1}{4}}$ in normalized units as in Corollary~\ref{cor:asymptotic_optimality}. For the step size, $\eta_{u_k} = \frac{1}{2\lambda k}$ is used at the $k$-th update as in the proof of Lemma~\ref{lemma:bound_cost_estimation_error}. This step size is applied to the normalized feature $[\ell_t/\ell_\mathrm{max}, 1]^{\rm T}$ with the constant $\lambda$ of Table~\ref{tab:alignment}. The two settings are compared in Table~\ref{tab:theory_params} over $5$ seeds. We find that the accuracy with the values from the analysis is close to that with the default values on SAMSum and WMT14. The largest difference is $22.1 \pm 0.4\%$ against $21.5 \pm 0.4\%$ on SAMSum at $\overline{g} = 50$~J. On Banking77, the value of $V$ from the analysis is smaller than the default value, and the accuracy is lower, e.g., $55.4 \pm 1.3\%$ against $57.2 \pm 1.3\%$ at $\overline{g} = 100$~J. The energy satisfies the budget up to the small excess of Corollary~\ref{cor:constraint_violation_bound} in both settings.

\begin{table}[H]
    \caption{Accuracy (\%) and energy (J) with the default parameter values and the values from the analysis (mean $\pm$ standard deviation over $5$ seeds)}
    \label{tab:theory_params}
    \centering
    \footnotesize
    \setlength{\tabcolsep}{3pt}
    \renewcommand{\arraystretch}{1.1}
    \begin{tabular}{c|c|c|c|c|c}
        \thickhline
        \multirow{2}{*}{\textbf{Data}} & \multirow{2}{*}{$\overline{g}$ (J)} & \multicolumn{2}{c|}{\textbf{Default}} & \multicolumn{2}{c}{\textbf{From the analysis}} \\
        \cline{3-6}
        & & Acc. & Energy & Acc. & Energy \\
        \thickhline
        Banking77 & $25$ & $\mathbf{42.4}${\scriptsize $\pm 1.4$} & $25.9${\scriptsize $\pm 0.1$} & $41.2${\scriptsize $\pm 1.0$} & $25.2${\scriptsize $\pm 0.0$} \\
         & $50$ & $\mathbf{48.5}${\scriptsize $\pm 1.3$} & $50.9${\scriptsize $\pm 0.1$} & $47.4${\scriptsize $\pm 0.9$} & $50.2${\scriptsize $\pm 0.0$} \\
         & $100$ & $\mathbf{57.2}${\scriptsize $\pm 1.3$} & $100.7${\scriptsize $\pm 0.1$} & $55.4${\scriptsize $\pm 1.3$} & $100.1${\scriptsize $\pm 0.0$} \\
         & $150$ & $\mathbf{59.2}${\scriptsize $\pm 1.6$} & $131.1${\scriptsize $\pm 0.8$} & $59.1${\scriptsize $\pm 1.6$} & $130.3${\scriptsize $\pm 0.6$} \\
        SAMSum & $50$ & $\mathbf{22.1}${\scriptsize $\pm 0.4$} & $50.9${\scriptsize $\pm 0.1$} & $21.5${\scriptsize $\pm 0.4$} & $50.8${\scriptsize $\pm 0.1$} \\
         & $100$ & $\mathbf{26.6}${\scriptsize $\pm 0.1$} & $100.7${\scriptsize $\pm 0.1$} & $26.3${\scriptsize $\pm 0.3$} & $100.8${\scriptsize $\pm 0.1$} \\
         & $200$ & $34.0${\scriptsize $\pm 0.2$} & $200.4${\scriptsize $\pm 0.1$} & $\mathbf{34.1}${\scriptsize $\pm 0.2$} & $200.6${\scriptsize $\pm 0.1$} \\
         & $300$ & $38.4${\scriptsize $\pm 0.2$} & $278.1${\scriptsize $\pm 4.5$} & $\mathbf{38.5}${\scriptsize $\pm 0.2$} & $279.9${\scriptsize $\pm 4.6$} \\
        WMT14 & $50$ & $\mathbf{23.3}${\scriptsize $\pm 0.6$} & $51.3${\scriptsize $\pm 0.1$} & $23.2${\scriptsize $\pm 0.5$} & $51.2${\scriptsize $\pm 0.1$} \\
         & $100$ & $\mathbf{29.7}${\scriptsize $\pm 0.5$} & $101.1${\scriptsize $\pm 0.1$} & $\mathbf{29.7}${\scriptsize $\pm 0.5$} & $101.1${\scriptsize $\pm 0.1$} \\
         & $200$ & $38.9${\scriptsize $\pm 0.5$} & $200.6${\scriptsize $\pm 0.2$} & $\mathbf{39.1}${\scriptsize $\pm 0.6$} & $200.5${\scriptsize $\pm 0.1$} \\
         & $300$ & $\mathbf{44.9}${\scriptsize $\pm 0.7$} & $288.5${\scriptsize $\pm 2.2$} & $44.7${\scriptsize $\pm 0.7$} & $286.0${\scriptsize $\pm 2.5$} \\
        \thickhline
    \end{tabular}
\end{table}

\section{Details of the Adaptive-Threshold Baseline}
\label{appendix:adaptive}
This appendix details the budget-aware adaptive-threshold baseline compared against in Section~\ref{sec:exp_adaptive} (Table~\ref{tab:adaptive}). This baseline is the strongest heuristic baseline in our experiments. As in a fixed-threshold policy, a request is served from the cache if a sufficiently close neighbor exists. The threshold is \emph{adapted} online to track the average resource budget, which removes the need to pre-compute it from offline statistics (as the fixed-threshold policy of Section~\ref{sec:exp_thresh} requires).

\emph{Decision rule.} Let $\theta_t \geq 0$ be the distance threshold at slot $t$, and let $d_t := f(\mathbf{p}_t, \mathcal{C}_t)$ denote the nearest-neighbor embedding distance. The baseline serves the cached output when a close neighbor exists and queries the LLM otherwise:
\begin{align*}
    \Identity_t = \begin{cases} 0, & \text{if } d_t \leq \theta_t \ \text{(serve from cache)},\\ 1, & \text{if } d_t > \theta_t \ \text{(query the LLM)},\end{cases}
\end{align*}
with an exact match ($d_t \approx 0$) always served from the cache. The cache is updated with the same eviction policy (LRU by default) as the other methods.

\emph{Integral (token-bucket) control of the threshold.} After each slot, the threshold is adjusted in proportion to the gap between the running average spend and the budget $\overline{g}$:
\begin{align*}
    \theta_{t+1} = \mathrm{clip}_{[0,\, \theta_{\max}]}\!\left(\theta_t + \eta\Big(\tfrac{1}{t}\textstyle\sum_{\tau=1}^{t}\Identity_\tau\, g(\ell_\tau) - \overline{g}\Big)\right),
\end{align*}
where $\frac{1}{t}\sum_{\tau\leq t}\Identity_\tau g(\ell_\tau)$ is the average per-input energy spent so far. A running spend above the budget increases the threshold, so that fewer requests trigger an LLM query, whereas a running spend below the budget decreases the threshold and thus increases the query rate and the accuracy. This negative feedback drives the average spend toward $\overline{g}$ without prior knowledge of the cost or distance statistics.

\emph{Hyperparameters.} We use a control step $\eta = 2\times10^{-3}$, which converts the cost-unit deficit into a distance-unit threshold adjustment. The initial threshold is $\theta_1 = 1.0$, and the cap is $\theta_{\max} = 10$, which is larger than the observed embedding distances, so the cap is inactive except as a safeguard. These values were set by coarse tuning so that the average spend tracks the budget across all datasets and budgets, and the same values are used in every reported experiment run. The per-request overhead is that of the other caching baselines, namely a nearest-neighbor lookup, along with a scalar threshold update.

\emph{Relation to our method.} The adaptive threshold can be viewed as a hand-tuned single-parameter analog of our decision rule \eqref{eq:obj_online_solution}, in that both rules decide whether to query the LLM by comparing the embedding distance with a budget-driven quantity. Unlike the baseline threshold, our threshold $Q_t\hat{g}(\ell_t,a_t,b_t)/V$ is derived from the Lyapunov drift-plus-penalty analysis and additionally accounts for the \emph{per-request} estimated cost $\hat{g}$. Moreover, our method comes with the constraint-satisfaction and optimality-gap guarantees of Section~\ref{sec:analysis}, which this baseline lacks. As shown in Table~\ref{tab:adaptive}, our method performs at least as well as this baseline at every binding budget while requiring no such tuning.

\section{Details of the Arrival Patterns}
\label{appendix:patterns}
The arrival patterns of Section~\ref{sec:exp_patterns} are specified in this appendix, together with the complete results. All patterns use Banking77, Algorithm~\ref{alg:mainAlg} with the settings of Section~\ref{subsec:experiment_setup}, and $10$ seeds. For a given seed, every method receives the same request sequence.

\emph{Bursts.} The requests are first sampled and duplicated as in the main experiments, in a uniformly random order. Then, the requests of each topic are cut into consecutive chunks of at most $L$ requests. Chunks drawn in a uniformly random order become bursts until the bursts hold a share $\phi$ of all requests. The remaining requests keep their shuffled order, and each burst is inserted as a contiguous block at a uniformly random position. Hence $\phi = 0$ is the shuffled control, and every value of $\phi$ and $L$ permutes the same multiset of requests.

\emph{Popularity skew.} Every sampled request first draws a topic with a probability proportional to $k^{-s}$, where $k$ is the rank of the topic in a uniformly random ranking. The request then takes a uniformly random item of that topic, and $(T+1)/2$ requests are sampled in this way. These requests are duplicated afterwards as in the main experiments. The value $s = 0$ gives uniform popularity. Each skew is evaluated both in the shuffled order and with bursts of $\phi = 0.5$ and $L = 16$.

\emph{Distribution drift.} Each topic $k$ receives a uniformly random peak time $c_k \in [0, 1]$. A request of topic $k$ is placed at time $(1 - \delta) U + \delta (c_k + 0.05 Z)$, where $U$ is uniform on $[0,1]$ and $Z$ is standard normal. The requests are sorted by this time. The value $\delta = 0$ gives the shuffled control, and $\delta = 1$ makes each topic popular only around its peak time, so that the popular topics change gradually over the horizon.

\emph{Offline reference policy.} The offline reference policy obeys the cache dynamics \eqref{eq:cache_dynamics} with the same capacity $K$, so it belongs to the class $\Pi_T$ of Definition~\ref{def:benchmark_class}. The objective of this policy is therefore an upper bound on $y_T^*$. The policy queries the LLM at slot $t$ if and only if $f(\mathbf{p}_t, \mathcal{C}_t) > \theta g(\ell_t)$ with the exact cost $g(\ell_t)$, and it queries the LLM whenever the cache is empty. If the cache is full, the policy evicts the cached item whose next reuse is farthest in the future. The next reuse of an item is the next future request within distance $r$ of the item. The threshold $\theta$ is found in hindsight by bisection, which returns a threshold whose total cost is at most $T\overline{g}$, and the radius $r \in \{10^{-6}, 1, 2, 3\}$ is chosen in hindsight to minimize the objective. The reported gap is the objective of Algorithm~\ref{alg:mainAlg} minus that of this policy. Since the objective of this policy is at least $y_T^*$, the optimality gap of Algorithm~\ref{alg:mainAlg} with respect to $y_T^*$ is at least the reported gap.

The complete results are given in Tables~\ref{tab:patterns50} and~\ref{tab:patterns100}, where the cache distance is the average of $f(\mathbf{p}_t, \mathcal{C}_t)$ over the slots $t > K_\mathrm{s}$. At $\overline{g}=100$~J, the offline reference policy attains a zero objective for every pattern, so the gap of our method equals its objective, and Table~\ref{tab:patterns100} reports only the objective. For the skew $s=1$ with bursts and for the skew $s=1.5$, the objective of our method is below $0.04$ for at least $8$ of the $10$ seeds and between $0.11$ and $0.23$ for the remaining seeds, so its standard deviation exceeds its mean. Our method exceeds the budget slightly at these horizons, as Corollary~\ref{cor:constraint_violation_bound} permits, whereas the offline reference policy satisfies the budget. The comparison therefore slightly favors our method. Under drift, we find that our method attains the highest accuracy for $\delta = 0.1$ at $\overline{g}=50$~J and for $\delta \leq 0.3$ at $\overline{g}=100$~J. For a larger $\delta$, the adaptive baseline attains a higher accuracy, by less than a standard deviation at $\overline{g}=100$~J.

\begin{table*}[t]
    \caption{Complete results under the arrival patterns on Banking77 with $\overline{g}=50$~J (mean $\pm$ standard deviation over $10$ seeds)}
    \label{tab:patterns50}
    \centering
    \footnotesize
    \setlength{\tabcolsep}{3pt}
    \renewcommand{\arraystretch}{1.1}
    \begin{tabular}{l|c|c|c|c|c|c|c|c}
        \thickhline
        \multirow{2}{*}{\textbf{Arrival pattern}} & \multicolumn{3}{c|}{\textbf{Accuracy} (\%)} & \multicolumn{4}{c|}{\textbf{Proposed}} & \textbf{Offline policy} \\
        \cline{2-9}
        & Proposed & Adaptive & Similarity & Energy (J) & Objective & Cache distance & Gap & Objective \\
        \thickhline
        Shuffled (control) & $\mathbf{48.4}${\scriptsize $\pm 1.9$} & $47.7${\scriptsize $\pm 1.7$} & $42.6${\scriptsize $\pm 1.4$} & $50.9${\scriptsize $\pm 0.1$} & $1.87${\scriptsize $\pm 0.04$} & $3.44${\scriptsize $\pm 0.03$} & $0.67${\scriptsize $\pm 0.04$} & $1.21${\scriptsize $\pm 0.02$} \\
        Bursts, $\phi=0.25$, $L=16$ & $\mathbf{50.5}${\scriptsize $\pm 2.0$} & $49.0${\scriptsize $\pm 2.2$} & $44.9${\scriptsize $\pm 1.4$} & $50.8${\scriptsize $\pm 0.0$} & $1.72${\scriptsize $\pm 0.04$} & $3.25${\scriptsize $\pm 0.05$} & $0.68${\scriptsize $\pm 0.04$} & $1.04${\scriptsize $\pm 0.02$} \\
        Bursts, $\phi=0.5$, $L=16$ & $\mathbf{52.8}${\scriptsize $\pm 1.9$} & $51.9${\scriptsize $\pm 3.2$} & $46.6${\scriptsize $\pm 1.5$} & $50.8${\scriptsize $\pm 0.1$} & $1.60${\scriptsize $\pm 0.04$} & $3.11${\scriptsize $\pm 0.03$} & $0.69${\scriptsize $\pm 0.04$} & $0.91${\scriptsize $\pm 0.02$} \\
        Bursts, $\phi=0.75$, $L=16$ & $\mathbf{54.4}${\scriptsize $\pm 1.1$} & $54.0${\scriptsize $\pm 1.9$} & $49.0${\scriptsize $\pm 1.0$} & $51.0${\scriptsize $\pm 0.4$} & $1.44${\scriptsize $\pm 0.04$} & $2.93${\scriptsize $\pm 0.04$} & $0.66${\scriptsize $\pm 0.05$} & $0.78${\scriptsize $\pm 0.03$} \\
        Bursts, $\phi=1$, $L=16$ & $\mathbf{56.3}${\scriptsize $\pm 1.6$} & $53.9${\scriptsize $\pm 2.3$} & $48.2${\scriptsize $\pm 1.2$} & $50.8${\scriptsize $\pm 0.1$} & $1.25${\scriptsize $\pm 0.03$} & $2.70${\scriptsize $\pm 0.03$} & $0.53${\scriptsize $\pm 0.04$} & $0.72${\scriptsize $\pm 0.03$} \\
        Bursts, $\phi=0.5$, $L=4$ & $\mathbf{50.0}${\scriptsize $\pm 1.4$} & $48.9${\scriptsize $\pm 2.9$} & $42.9${\scriptsize $\pm 1.0$} & $50.9${\scriptsize $\pm 0.1$} & $1.79${\scriptsize $\pm 0.02$} & $3.36${\scriptsize $\pm 0.03$} & $0.67${\scriptsize $\pm 0.02$} & $1.13${\scriptsize $\pm 0.02$} \\
        Bursts, $\phi=0.5$, $L=8$ & $\mathbf{50.5}${\scriptsize $\pm 1.6$} & $49.6${\scriptsize $\pm 2.5$} & $45.2${\scriptsize $\pm 1.5$} & $50.9${\scriptsize $\pm 0.1$} & $1.71${\scriptsize $\pm 0.03$} & $3.25${\scriptsize $\pm 0.03$} & $0.70${\scriptsize $\pm 0.02$} & $1.02${\scriptsize $\pm 0.02$} \\
        Bursts, $\phi=0.5$, $L=32$ & $\mathbf{53.7}${\scriptsize $\pm 2.2$} & $51.3${\scriptsize $\pm 2.6$} & $48.2${\scriptsize $\pm 1.2$} & $50.8${\scriptsize $\pm 0.1$} & $1.47${\scriptsize $\pm 0.10$} & $2.94${\scriptsize $\pm 0.13$} & $0.72${\scriptsize $\pm 0.10$} & $0.75${\scriptsize $\pm 0.03$} \\
        Drift, $\delta=0.1$ & $\mathbf{48.5}${\scriptsize $\pm 2.1$} & $48.1${\scriptsize $\pm 1.4$} & $42.8${\scriptsize $\pm 1.5$} & $50.9${\scriptsize $\pm 0.1$} & $1.89${\scriptsize $\pm 0.04$} & $3.47${\scriptsize $\pm 0.02$} & $0.68${\scriptsize $\pm 0.04$} & $1.20${\scriptsize $\pm 0.03$} \\
        Drift, $\delta=0.2$ & $47.6${\scriptsize $\pm 1.8$} & $\mathbf{48.1}${\scriptsize $\pm 1.6$} & $43.0${\scriptsize $\pm 1.2$} & $50.9${\scriptsize $\pm 0.1$} & $1.90${\scriptsize $\pm 0.03$} & $3.49${\scriptsize $\pm 0.01$} & $0.72${\scriptsize $\pm 0.04$} & $1.19${\scriptsize $\pm 0.03$} \\
        Drift, $\delta=0.3$ & $47.9${\scriptsize $\pm 1.6$} & $\mathbf{48.8}${\scriptsize $\pm 2.4$} & $43.1${\scriptsize $\pm 1.3$} & $50.9${\scriptsize $\pm 0.0$} & $1.90${\scriptsize $\pm 0.03$} & $3.48${\scriptsize $\pm 0.02$} & $0.76${\scriptsize $\pm 0.03$} & $1.14${\scriptsize $\pm 0.02$} \\
        Drift, $\delta=0.4$ & $47.9${\scriptsize $\pm 1.4$} & $\mathbf{50.4}${\scriptsize $\pm 2.2$} & $44.5${\scriptsize $\pm 1.5$} & $50.8${\scriptsize $\pm 0.1$} & $1.89${\scriptsize $\pm 0.04$} & $3.47${\scriptsize $\pm 0.03$} & $0.80${\scriptsize $\pm 0.03$} & $1.09${\scriptsize $\pm 0.02$} \\
        Drift, $\delta=0.5$ & $48.5${\scriptsize $\pm 2.1$} & $\mathbf{51.8}${\scriptsize $\pm 2.0$} & $46.2${\scriptsize $\pm 1.8$} & $50.8${\scriptsize $\pm 0.1$} & $1.85${\scriptsize $\pm 0.05$} & $3.42${\scriptsize $\pm 0.04$} & $0.86${\scriptsize $\pm 0.05$} & $0.99${\scriptsize $\pm 0.04$} \\
        Drift, $\delta=0.8$ & $54.3${\scriptsize $\pm 1.6$} & $\mathbf{57.2}${\scriptsize $\pm 1.4$} & $52.4${\scriptsize $\pm 0.9$} & $50.7${\scriptsize $\pm 0.1$} & $1.55${\scriptsize $\pm 0.05$} & $3.04${\scriptsize $\pm 0.05$} & $1.09${\scriptsize $\pm 0.05$} & $0.46${\scriptsize $\pm 0.03$} \\
        Drift, $\delta=1$ & $57.2${\scriptsize $\pm 1.6$} & $\mathbf{58.2}${\scriptsize $\pm 1.6$} & $53.8${\scriptsize $\pm 1.7$} & $50.6${\scriptsize $\pm 0.1$} & $1.26${\scriptsize $\pm 0.05$} & $2.67${\scriptsize $\pm 0.07$} & $0.97${\scriptsize $\pm 0.05$} & $0.29${\scriptsize $\pm 0.03$} \\
        Skew $s=0$, shuffled & $\mathbf{48.5}${\scriptsize $\pm 2.3$} & $47.6${\scriptsize $\pm 1.9$} & $43.0${\scriptsize $\pm 1.4$} & $50.8${\scriptsize $\pm 0.1$} & $1.82${\scriptsize $\pm 0.10$} & $3.32${\scriptsize $\pm 0.04$} & $0.79${\scriptsize $\pm 0.10$} & $1.02${\scriptsize $\pm 0.02$} \\
        Skew $s=0$, bursts & $\mathbf{51.9}${\scriptsize $\pm 1.5$} & $50.7${\scriptsize $\pm 3.6$} & $46.6${\scriptsize $\pm 1.2$} & $50.8${\scriptsize $\pm 0.1$} & $1.50${\scriptsize $\pm 0.11$} & $2.97${\scriptsize $\pm 0.04$} & $0.86${\scriptsize $\pm 0.11$} & $0.64${\scriptsize $\pm 0.03$} \\
        Skew $s=0.5$, shuffled & $\mathbf{50.4}${\scriptsize $\pm 3.4$} & $48.9${\scriptsize $\pm 3.5$} & $43.4${\scriptsize $\pm 3.2$} & $50.8${\scriptsize $\pm 0.1$} & $1.68${\scriptsize $\pm 0.05$} & $3.20${\scriptsize $\pm 0.04$} & $0.75${\scriptsize $\pm 0.07$} & $0.93${\scriptsize $\pm 0.04$} \\
        Skew $s=0.5$, bursts & $\mathbf{53.2}${\scriptsize $\pm 3.4$} & $51.2${\scriptsize $\pm 4.4$} & $47.0${\scriptsize $\pm 3.6$} & $50.8${\scriptsize $\pm 0.1$} & $1.39${\scriptsize $\pm 0.09$} & $2.87${\scriptsize $\pm 0.07$} & $0.81${\scriptsize $\pm 0.10$} & $0.58${\scriptsize $\pm 0.02$} \\
        Skew $s=1$, shuffled & $\mathbf{55.3}${\scriptsize $\pm 8.7$} & $53.9${\scriptsize $\pm 9.3$} & $48.8${\scriptsize $\pm 8.8$} & $50.8${\scriptsize $\pm 0.0$} & $1.29${\scriptsize $\pm 0.11$} & $2.73${\scriptsize $\pm 0.07$} & $0.77${\scriptsize $\pm 0.11$} & $0.52${\scriptsize $\pm 0.07$} \\
        Skew $s=1$, bursts & $\mathbf{56.7}${\scriptsize $\pm 8.8$} & $56.0${\scriptsize $\pm 8.6$} & $50.7${\scriptsize $\pm 8.9$} & $50.7${\scriptsize $\pm 0.1$} & $1.04${\scriptsize $\pm 0.18$} & $2.41${\scriptsize $\pm 0.13$} & $0.85${\scriptsize $\pm 0.18$} & $0.19${\scriptsize $\pm 0.07$} \\
        Skew $s=1.5$, shuffled & $\mathbf{59.5}${\scriptsize $\pm 16.8$} & $58.5${\scriptsize $\pm 16.7$} & $54.9${\scriptsize $\pm 16.8$} & $50.6${\scriptsize $\pm 0.1$} & $0.55${\scriptsize $\pm 0.09$} & $1.84${\scriptsize $\pm 0.05$} & $0.55${\scriptsize $\pm 0.09$} & $0.00${\scriptsize $\pm 0.00$} \\
        Skew $s=1.5$, bursts & $\mathbf{59.5}${\scriptsize $\pm 16.7$} & $\mathbf{59.5}${\scriptsize $\pm 16.6$} & $54.7${\scriptsize $\pm 16.8$} & $49.7${\scriptsize $\pm 0.6$} & $0.36${\scriptsize $\pm 0.14$} & $1.55${\scriptsize $\pm 0.10$} & $0.36${\scriptsize $\pm 0.14$} & $0.00${\scriptsize $\pm 0.00$} \\
        \thickhline
    \end{tabular}
\end{table*}

\begin{table*}[t]
    \caption{Complete results under the arrival patterns on Banking77 with $\overline{g}=100$~J (mean $\pm$ standard deviation over $10$ seeds)}
    \label{tab:patterns100}
    \centering
    \footnotesize
    \setlength{\tabcolsep}{3pt}
    \renewcommand{\arraystretch}{1.1}
    \begin{tabular}{l|c|c|c|c|c|c}
        \thickhline
        \multirow{2}{*}{\textbf{Arrival pattern}} & \multicolumn{3}{c|}{\textbf{Accuracy} (\%)} & \multicolumn{3}{c}{\textbf{Proposed}} \\
        \cline{2-7}
        & Proposed & Adaptive & Similarity & Energy (J) & Objective & Cache distance \\
        \thickhline
        Shuffled (control) & $\mathbf{57.0}${\scriptsize $\pm 1.4$} & $56.5${\scriptsize $\pm 1.3$} & $51.5${\scriptsize $\pm 1.3$} & $100.8${\scriptsize $\pm 0.1$} & $0.59${\scriptsize $\pm 0.03$} & $3.44${\scriptsize $\pm 0.03$} \\
        Bursts, $\phi=0.25$, $L=16$ & $\mathbf{58.0}${\scriptsize $\pm 1.5$} & $57.6${\scriptsize $\pm 1.7$} & $52.8${\scriptsize $\pm 1.4$} & $100.6${\scriptsize $\pm 0.1$} & $0.41${\scriptsize $\pm 0.03$} & $3.15${\scriptsize $\pm 0.05$} \\
        Bursts, $\phi=0.5$, $L=16$ & $\mathbf{58.6}${\scriptsize $\pm 1.5$} & $\mathbf{58.5}${\scriptsize $\pm 1.5$} & $53.9${\scriptsize $\pm 1.4$} & $100.4${\scriptsize $\pm 0.2$} & $0.24${\scriptsize $\pm 0.03$} & $2.87${\scriptsize $\pm 0.04$} \\
        Bursts, $\phi=0.75$, $L=16$ & $58.7${\scriptsize $\pm 1.4$} & $\mathbf{58.9}${\scriptsize $\pm 1.3$} & $54.9${\scriptsize $\pm 1.3$} & $99.4${\scriptsize $\pm 0.5$} & $0.09${\scriptsize $\pm 0.02$} & $2.56${\scriptsize $\pm 0.05$} \\
        Bursts, $\phi=1$, $L=16$ & $58.8${\scriptsize $\pm 1.4$} & $\mathbf{58.9}${\scriptsize $\pm 1.4$} & $56.5${\scriptsize $\pm 1.5$} & $95.3${\scriptsize $\pm 0.9$} & $0.04${\scriptsize $\pm 0.02$} & $2.29${\scriptsize $\pm 0.03$} \\
        Bursts, $\phi=0.5$, $L=4$ & $\mathbf{57.8}${\scriptsize $\pm 1.6$} & $57.2${\scriptsize $\pm 2.2$} & $52.4${\scriptsize $\pm 1.3$} & $100.7${\scriptsize $\pm 0.0$} & $0.49${\scriptsize $\pm 0.03$} & $3.29${\scriptsize $\pm 0.02$} \\
        Bursts, $\phi=0.5$, $L=8$ & $\mathbf{58.2}${\scriptsize $\pm 1.4$} & $58.0${\scriptsize $\pm 1.4$} & $53.2${\scriptsize $\pm 1.2$} & $100.7${\scriptsize $\pm 0.1$} & $0.38${\scriptsize $\pm 0.04$} & $3.11${\scriptsize $\pm 0.03$} \\
        Bursts, $\phi=0.5$, $L=32$ & $\mathbf{58.7}${\scriptsize $\pm 1.3$} & $\mathbf{58.7}${\scriptsize $\pm 1.4$} & $54.7${\scriptsize $\pm 1.0$} & $96.6${\scriptsize $\pm 0.7$} & $0.14${\scriptsize $\pm 0.05$} & $2.59${\scriptsize $\pm 0.12$} \\
        Drift, $\delta=0.1$ & $\mathbf{56.9}${\scriptsize $\pm 1.6$} & $56.2${\scriptsize $\pm 1.5$} & $51.4${\scriptsize $\pm 1.2$} & $100.7${\scriptsize $\pm 0.0$} & $0.60${\scriptsize $\pm 0.03$} & $3.48${\scriptsize $\pm 0.03$} \\
        Drift, $\delta=0.2$ & $\mathbf{56.9}${\scriptsize $\pm 1.4$} & $56.3${\scriptsize $\pm 1.9$} & $51.7${\scriptsize $\pm 1.1$} & $100.6${\scriptsize $\pm 0.0$} & $0.60${\scriptsize $\pm 0.03$} & $3.50${\scriptsize $\pm 0.01$} \\
        Drift, $\delta=0.3$ & $\mathbf{56.8}${\scriptsize $\pm 1.2$} & $56.7${\scriptsize $\pm 1.5$} & $52.3${\scriptsize $\pm 1.2$} & $100.6${\scriptsize $\pm 0.1$} & $0.59${\scriptsize $\pm 0.03$} & $3.48${\scriptsize $\pm 0.02$} \\
        Drift, $\delta=0.4$ & $56.8${\scriptsize $\pm 1.2$} & $\mathbf{57.0}${\scriptsize $\pm 1.6$} & $52.4${\scriptsize $\pm 1.3$} & $100.6${\scriptsize $\pm 0.1$} & $0.57${\scriptsize $\pm 0.03$} & $3.46${\scriptsize $\pm 0.02$} \\
        Drift, $\delta=0.5$ & $56.8${\scriptsize $\pm 1.2$} & $\mathbf{57.3}${\scriptsize $\pm 1.8$} & $53.5${\scriptsize $\pm 1.6$} & $100.6${\scriptsize $\pm 0.1$} & $0.56${\scriptsize $\pm 0.03$} & $3.42${\scriptsize $\pm 0.03$} \\
        Drift, $\delta=0.8$ & $58.3${\scriptsize $\pm 1.0$} & $\mathbf{58.8}${\scriptsize $\pm 1.4$} & $56.5${\scriptsize $\pm 1.6$} & $99.7${\scriptsize $\pm 0.5$} & $0.37${\scriptsize $\pm 0.04$} & $3.04${\scriptsize $\pm 0.06$} \\
        Drift, $\delta=1$ & $58.8${\scriptsize $\pm 1.5$} & $\mathbf{59.0}${\scriptsize $\pm 1.4$} & $57.5${\scriptsize $\pm 1.2$} & $98.2${\scriptsize $\pm 0.6$} & $0.21${\scriptsize $\pm 0.04$} & $2.68${\scriptsize $\pm 0.06$} \\
        Skew $s=0$, shuffled & $\mathbf{56.7}${\scriptsize $\pm 1.4$} & $56.0${\scriptsize $\pm 1.4$} & $51.0${\scriptsize $\pm 1.0$} & $100.7${\scriptsize $\pm 0.1$} & $0.54${\scriptsize $\pm 0.09$} & $3.32${\scriptsize $\pm 0.04$} \\
        Skew $s=0$, bursts & $58.2${\scriptsize $\pm 1.1$} & $\mathbf{58.5}${\scriptsize $\pm 0.8$} & $53.9${\scriptsize $\pm 0.9$} & $99.3${\scriptsize $\pm 0.4$} & $0.12${\scriptsize $\pm 0.09$} & $2.67${\scriptsize $\pm 0.05$} \\
        Skew $s=0.5$, shuffled & $\mathbf{57.2}${\scriptsize $\pm 3.3$} & $56.2${\scriptsize $\pm 3.6$} & $51.1${\scriptsize $\pm 3.7$} & $100.7${\scriptsize $\pm 0.1$} & $0.45${\scriptsize $\pm 0.05$} & $3.21${\scriptsize $\pm 0.04$} \\
        Skew $s=0.5$, bursts & $57.6${\scriptsize $\pm 3.4$} & $\mathbf{57.7}${\scriptsize $\pm 3.4$} & $53.2${\scriptsize $\pm 3.0$} & $99.0${\scriptsize $\pm 0.5$} & $0.11${\scriptsize $\pm 0.07$} & $2.61${\scriptsize $\pm 0.07$} \\
        Skew $s=1$, shuffled & $\mathbf{57.9}${\scriptsize $\pm 8.5$} & $\mathbf{57.9}${\scriptsize $\pm 8.6$} & $53.6${\scriptsize $\pm 8.7$} & $100.2${\scriptsize $\pm 0.3$} & $0.17${\scriptsize $\pm 0.10$} & $2.70${\scriptsize $\pm 0.06$} \\
        Skew $s=1$, bursts & $58.0${\scriptsize $\pm 8.6$} & $\mathbf{58.1}${\scriptsize $\pm 8.6$} & $55.0${\scriptsize $\pm 8.8$} & $91.4${\scriptsize $\pm 3.0$} & $0.05${\scriptsize $\pm 0.08$} & $2.22${\scriptsize $\pm 0.11$} \\
        Skew $s=1.5$, shuffled & $\mathbf{59.5}${\scriptsize $\pm 16.4$} & $\mathbf{59.5}${\scriptsize $\pm 16.5$} & $57.1${\scriptsize $\pm 16.3$} & $78.4${\scriptsize $\pm 4.2$} & $0.02${\scriptsize $\pm 0.03$} & $1.79${\scriptsize $\pm 0.05$} \\
        Skew $s=1.5$, bursts & $\mathbf{59.5}${\scriptsize $\pm 16.4$} & $\mathbf{59.5}${\scriptsize $\pm 16.5$} & $58.1${\scriptsize $\pm 16.4$} & $67.5${\scriptsize $\pm 6.5$} & $0.02${\scriptsize $\pm 0.04$} & $1.49${\scriptsize $\pm 0.08$} \\
        \thickhline
    \end{tabular}
\end{table*}

\emph{Trending topics in bursts.}\label{sec:exp_streams} We test robustness to temporally correlated arrivals such as trending topics and bursts with a model in which the $10$ most frequent topics arrive in contiguous bursts while all other requests arrive randomly. The results in Table~\ref{tab:streams} show that \textit{our method remains the best at every binding budget and its accuracy closely matches the shuffled results of Table~\ref{tab:main_results}}, which confirms the robustness to this correlation. At $\overline{g}=150$~J the budget is not binding, so all methods coincide near the accuracy ceiling.

\begin{table}[H]
    \caption{Accuracy (\%) on a Banking77 stream where the $10$ most frequent topics arrive in bursts (mean $\pm$ standard deviation over $25$ seeds)}
    \label{tab:streams}
    \centering
    \footnotesize
    \setlength{\tabcolsep}{3pt}
    \renewcommand{\arraystretch}{1.1}
    \begin{tabular}{l|c|c|c|c}
        \thickhline
        \textbf{Method} & $\overline{g}=25$~J & $\overline{g}=50$~J & $\overline{g}=100$~J & $\overline{g}=150$~J \\
        \thickhline
        Proposed & $\mathbf{43.7}${\scriptsize $\pm 2.3$} & $\mathbf{50.2}${\scriptsize $\pm 2.0$} & $\mathbf{57.7}${\scriptsize $\pm 1.4$} & $58.9${\scriptsize $\pm 1.3$} \\
        Adaptive baseline & $41.0${\scriptsize $\pm 2.9$} & $47.9${\scriptsize $\pm 3.1$} & $57.2${\scriptsize $\pm 1.7$} & $\mathbf{59.0}${\scriptsize $\pm 1.3$} \\
        Similarity caching & $39.6${\scriptsize $\pm 2.1$} & $44.5${\scriptsize $\pm 1.7$} & $52.4${\scriptsize $\pm 1.3$} & $\mathbf{59.0}${\scriptsize $\pm 1.3$} \\
        Exact caching & $14.5${\scriptsize $\pm 0.8$} & $25.2${\scriptsize $\pm 0.8$} & $44.3${\scriptsize $\pm 1.6$} & $\mathbf{59.0}${\scriptsize $\pm 1.3$} \\
        No caching & $10.4${\scriptsize $\pm 0.6$} & $21.0${\scriptsize $\pm 0.6$} & $41.8${\scriptsize $\pm 1.4$} & $\mathbf{59.0}${\scriptsize $\pm 1.3$} \\
        \thickhline
    \end{tabular}
\end{table}

\emph{Effect of the sample segment under drift.} Algorithm~\ref{alg:mainAlg} is compared in Table~\ref{tab:drift_ablation} with the single-segment variant of Appendix~\ref{appendix:short}, which uses an LRU cache of capacity $K$ without the sample segment. Lemma~\ref{lemma:bound_cache_error} does not apply to this variant. On Banking77, the gap $\Delta$ of the sampling schedule is larger than $T$ at $\overline{g}=50$~J and close to $T$ at $\overline{g}=100$~J. The sample segment thus keeps the inputs of the warm-up for almost the whole horizon, and these inputs become stale under drift. We find that the single-segment variant attains a higher accuracy under strong drift at $\overline{g}=50$~J, which confirms this cause. Under the shuffled order, the accuracy of the variant is within a standard deviation of that of Algorithm~\ref{alg:mainAlg}. The lower bound on $\Delta$ is needed in Theorem~\ref{thm:bounded_queue_length}, so that the virtual queue decreases to at most $\Phi$ between consecutive sampling slots. A fix is to restart the sampling schedule in windows of a fixed length. The analysis of this fix needs a random order within each window instead of Assumption~\ref{assumption:random_order}, and it is left for future work.

\begin{table}[t]
    \caption{Accuracy (\%) under drift for Algorithm~\ref{alg:mainAlg}, the single-segment variant, and the adaptive baseline on Banking77}
    \label{tab:drift_ablation}
    \centering
    \footnotesize
    \setlength{\tabcolsep}{3pt}
    \renewcommand{\arraystretch}{1.1}
    \begin{tabular}{c|c|c|c|c}
        \thickhline
        $\overline{g}$ (J) & $\delta$ & \textbf{Proposed} & \textbf{Single segment} & \textbf{Adaptive} \\
        \thickhline
        50 & $0$ & $48.4${\scriptsize $\pm 1.9$} & $\mathbf{49.4}${\scriptsize $\pm 1.9$} & $47.7${\scriptsize $\pm 1.7$} \\
        50 & $0.5$ & $48.5${\scriptsize $\pm 2.1$} & $\mathbf{52.9}${\scriptsize $\pm 1.9$} & $51.8${\scriptsize $\pm 2.0$} \\
        50 & $0.8$ & $54.3${\scriptsize $\pm 1.6$} & $\mathbf{57.7}${\scriptsize $\pm 1.4$} & $57.2${\scriptsize $\pm 1.4$} \\
        50 & $1$ & $57.2${\scriptsize $\pm 1.6$} & $\mathbf{58.7}${\scriptsize $\pm 1.2$} & $58.2${\scriptsize $\pm 1.6$} \\
        100 & $0$ & $57.0${\scriptsize $\pm 1.4$} & $\mathbf{57.1}${\scriptsize $\pm 1.4$} & $56.5${\scriptsize $\pm 1.3$} \\
        100 & $0.5$ & $56.8${\scriptsize $\pm 1.2$} & $\mathbf{58.0}${\scriptsize $\pm 1.4$} & $57.3${\scriptsize $\pm 1.8$} \\
        100 & $0.8$ & $58.3${\scriptsize $\pm 1.0$} & $\mathbf{58.8}${\scriptsize $\pm 1.4$} & $\mathbf{58.8}${\scriptsize $\pm 1.4$} \\
        100 & $1$ & $58.8${\scriptsize $\pm 1.5$} & $\mathbf{59.0}${\scriptsize $\pm 1.4$} & $\mathbf{59.0}${\scriptsize $\pm 1.4$} \\
        \thickhline
    \end{tabular}
\end{table}

\section{Edge Deployment Categories}
\label{appendix:edge}
The main categories of edge deployments discussed in Section~\ref{sec:edge_categories} are listed in Table~\ref{tab:edge_categories}, together with the quantities of our model in each category. In every category, Algorithm~\ref{alg:mainAlg} runs where the cache resides, and an LLM query is either a local inference or a request forwarded to a more capable server.

\begin{table*}[t]
    \caption{Application of our method to different categories of edge deployments}
    \label{tab:edge_categories}
    \centering
    \footnotesize
    \renewcommand{\arraystretch}{1.15}
    \begin{tabular}{>{\raggedright\arraybackslash}p{0.125\textwidth}|>{\raggedright\arraybackslash}p{0.165\textwidth}|>{\raggedright\arraybackslash}p{0.195\textwidth}|>{\raggedright\arraybackslash}p{0.195\textwidth}|>{\raggedright\arraybackslash}p{0.2\textwidth}}
        \thickhline
        \textbf{Category} & \textbf{Typical hardware and LLM} & \textbf{Resource $g$ and budget $\overline{g}$} & \textbf{Cache scope and size $K$} & \textbf{Remarks} \\
        \thickhline
        User device (e.g., a smartphone, a laptop, or a vehicle) & Mobile system-on-chip or small GPU with a quantized small LLM & Battery energy per request, with $\overline{g}$ given by a target battery drain rate or, for energy harvesting, the average harvested energy per request & Per user or device, with $K$ limited by the local memory & Redundancy comes from the user's own recurring requests. A query may also be offloaded to an edge server, in which case $g$ includes the transmission energy, which grows with the input length. \\
        \hline
        On-premise edge server (e.g., at an enterprise site, a factory, or a hospital) & Workstation-class GPUs, as in Section~\ref{sec:experiments} & Energy or GPU time, with $\overline{g}$ given by a power cap, an electricity budget, or a share of the GPU capacity & Shared by all users of the site, with $K$ up to many thousands of entries (Section~\ref{sec:storage}) & Requests of many users of the same service (e.g., customer support) are highly redundant, which favors caching. \\
        \hline
        Network-operator edge (i.e., servers at base stations or central offices) & Shared multi-tenant GPU servers & GPU time or monetary cost charged to a tenant, with $\overline{g}$ given by the tenant's quota & Per tenant or shared through a regional vector store (Section~\ref{sec:deployment}) & A separate virtual queue for each tenant enforces the budget of that tenant. User mobility affects only the user-to-server association, which is given in our model (Section~\ref{sec:system_model}). \\
        \hline
        Edge-cloud (i.e., the cache is at the edge and the LLM is in the cloud) & Edge gateway with an embedding model and a cloud LLM service & Monetary cost per request, which is typically proportional to the number of tokens, with $\overline{g}$ given by a spending budget & At the edge gateway & Each cache hit also saves the wide-area round trip. A per-token price makes the cost close to linear in the input and output lengths. \\
        \thickhline
    \end{tabular}
\end{table*}

\emph{Invariance to the scale of the cost.} The absolute cost of a query differs by orders of magnitude across the categories, and Algorithm~\ref{alg:mainAlg} is invariant to this scale in the following sense. Suppose that all true costs $g(\ell_t)$ and the budget $\overline{g}$ are multiplied by $c > 0$. Algorithm~\ref{alg:mainAlg} is then run with $c^2 V$ in place of $V$, with the projection set $\Omega$ and the initial values $a_1$ and $b_1$ multiplied by $c$, and with the same step sizes. By induction over $t$, the queue length $Q_t$ and the parameters $a_t$ and $b_t$ are multiplied by $c$. The reason is that \eqref{eq:queue_update} is positively homogeneous and that the gradient in \eqref{eq:cost_estimate_gradient_descent} is multiplied by $c$. Hence, both sides of the decision rule \eqref{eq:obj_online_solution} are multiplied by $c^2$, and the gap $\Delta$ of the sampling schedule is unchanged. Every decision $\Identity_t$ and $e_t$ is therefore the same as without scaling. Similarly, scaling all embedding distances by $\nu > 0$ is compensated by replacing $V$ with $V/\nu$. Consequently, the absolute scale of the per-request cost, which differs across hardware, affects our method only through two normalized quantities. These quantities are the budget relative to the mean query cost $c$ and the normalized control parameter $V D/c^2$ (Appendix~\ref{appendix:alignment}).

\end{document}